\documentclass[twocolumn]{aastex701}

\usepackage{graphicx}	
\usepackage{color}
\usepackage{amsmath}	% Advanced maths commands
\usepackage{amssymb}	% Extra maths symbols
\usepackage{mathrsfs}
\usepackage{mathrsfs}
\usepackage{multirow}

\usepackage{makecell}
\usepackage{booktabs}
\usepackage{array}

\usepackage{CJKutf8}
\newcommand{\cntext}[1]{\begin{CJK*}{UTF8}{gbsn}#1\end{CJK*}}

\newcommand{\msun}{M_\odot}

\newcommand{\HbOIII}{H$\beta+$[\ion{O}{3}] }

\shorttitle{The Red Cliff}
\shortauthors{Guo et al.}

\begin{document}

\title{Skyfire: An Extreme Balmer-break Little Red Dot at $z=3.72$ with 
Dense-gas Absorption and 
Near-infrared Dust Emission}
%Rest-frame Near-infrared Excess}

\author[0009-0002-6578-8110]{Jingsong Guo (\cntext{郭京松})}
\email[show]{jingsongguoastro@gmail.com}
\affiliation{David A. Dunlap Department of Astronomy and Astrophysics, University of Toronto, 50 St. George Street, Toronto, Ontario, M5S 3H4, Canada}
\affiliation{Kavli Institute for Astronomy and Astrophysics, Peking University, Beijing 100871, China}

\author[0000-0001-9840-4959]{Kohei Inayoshi}\email{inayoshi@pku.edu.cn}
\affiliation{Kavli Institute for Astronomy and Astrophysics, Peking University, Beijing 100871, China}

\author[0000-0003-2984-6803]{Masafusa Onoue}
\affiliation{Waseda Institute for Advanced Study (WIAS), Waseda University, 1-21-1, Nishi-Waseda, Shinjuku, Tokyo 169-0051, Japan}
\affiliation{Kavli Institute for the Physics and Mathematics of the Universe (WPI), The University of Tokyo Institutes for Advanced Study, The University of Tokyo, Kashiwa, Chiba 277-8583, Japan}
\email{masafusa.onoue@aoni.waseda.jp}

\author[0000-0002-8360-3880]{Dale D. Kocevski}
\affiliation{Department of Physics and Astronomy, Colby College, Waterville, ME 04901, USA}
\email{dkocevsk@colby.edu}

\author[0000-0001-7201-5066]{Seiji Fujimoto}
\affiliation{David A. Dunlap Department of Astronomy and Astrophysics, University of Toronto, 50 St. George Street, Toronto, Ontario, M5S 3H4, Canada}
\affiliation{Dunlap Institute for Astronomy and Astrophysics, 50 St. George Street, Toronto, Ontario, M5S 3H4, Canada}
\email[]{}

\author[0000-0003-1282-7454]{Anthony J. Taylor}
\affiliation{Department of Astronomy, The University of Texas at Austin, Austin, TX, USA}
\email{}

\author[0000-0001-8519-1130]{Steven L. Finkelstein}
\affiliation{Department of Astronomy, The University of Texas at Austin, Austin, TX, USA}
\affiliation{Cosmic Frontier Center, The University of Texas at Austin, Austin, TX, USA}
\email{stevenf@astro.as.utexas.edu}

\author[0000-0002-5537-8110]{Allison Kirkpatrick}
\affiliation{Department of Physics and Astronomy, University of Kansas, Lawrence, KS 66045, USA}
\email[]{}

\author[0000-0001-8534-7502]{Bren E. Backhaus}
\affiliation{Department of Physics and Astronomy, University of Kansas, Lawrence, KS 66045, USA}
\email[]{bren.backhaus@ku.edu}  

\author[0000-0001-6813-875X]{Guillermo Barro} \affiliation{University of the Pacific, Stockton, CA 90340, USA}
\email{}

\author[0000-0001-8047-8351]{Kelcey Davis}
\altaffiliation{NSF Graduate Research Fellow} 
\affiliation{Department of Physics, 196A Auditorium Road, Unit 3046, University of Connecticut, Storrs, CT 06269, USA}
\affil{Los Alamos National Laboratory, Los Alamos, NM 87545, USA}
\email{kelcey.davis@uconn.edu}

\author[0000-0001-9440-8872]{Norman A. Grogin}
\affiliation{Space Telescope Science Institute, 3700 San Martin Drive, Baltimore, MD 21218, USA}
\email{nagrogin@stsci.edu}

\author[0000-0001-6145-5090]{Nimish P. Hathi}
\affiliation{Astronomical Sciences Section, U.S. National Science Foundation (NSF), Alexandria, VA 22314, USA}
\email{nphathi@gmail.com}

\author[0000-0001-9187-3605]{Jeyhan S. Kartaltepe} 
\affiliation{Laboratory for Multiwavelength Astrophysics, School of Physics and Astronomy, Rochester Institute of Technology, 84 Lomb Memorial Drive, Rochester, NY 14623, USA} 
\email{jeyhan@astro.rit.edu}

\begin{abstract}

We present a panchromatic JWST study of the \textit{Red Cliff}, a little red dot (LRD) at $z_{\rm spec}=3.721$ in the CEERS field, using HST and JWST/NIRCam and MIRI photometry (rest-frame $0.1$--$4.5\ \mu$m) and JWST/NIRSpec G235M and G395M spectroscopy ($0.37$--$1.1\ \mu$m).
Its photometry shows a strong Balmer break characterized by $f_{\rm \nu,F200W}/f_{\rm \nu,F150W}=5.09\pm0.73$, and a rest-frame NIR excess detected by MIRI. 
We model the spectral energy distribution with a nearly flat UV component, a blackbody component at $T_{\rm opt}\simeq 4150\ $K modified by the Balmer break, and warm dust emission at $T_{\rm NIR}\simeq590\ $K. 
The NIR component carries a subdominant portion ($28\%$) of the observed luminosity integrated from rest-frame UV to NIR bands. 
%comparable to that of a local LRD analog.
Broad H$\alpha$, H$\beta$, and Pa$\gamma$ emission lines yield consistent single-epoch virial estimates of the black hole mass, $M_{\rm BH}\simeq10^{7.7\pm0.3}~\msun$.
The strong Balmer break and enhanced Balmer decrements of broad H$\alpha$/H$\beta$ constrain the column and volume densities of the broad-line region gas to $N_{\rm H}\simeq 10^{24}\ \mathrm{cm^{-2}}$ and $n_{\rm H}\simeq 10^{10}\ \mathrm{cm^{-3}}$.
Its H$\alpha$ line absorption with a modest width and redshifted absorption center further suggests the presence of dense absorbers kinematically decoupled from the nuclear region.
%, with $N_{\rm H,2}>1.8\times10^{14}\ \mathrm{cm^{-2}}$ .
%The H$\alpha$ absorption further implies dense-gas absorbers with $N_{\rm H,2}>1.8\times10^{14}\ \mathrm{cm^{-2}}$.
The {\it Red Cliff} thus offers a unique view of an LRD with typical rest-frame UV-to-optical spectral features but an additional NIR excess, potentially representing a transitional stage toward obscured active galactic nuclei with warm dust emission on $\sim 0.1\ \mathrm{pc}$ scales.

\end{abstract}

\section{Introduction} 
\label{sec:intro}

One of the most surprising results from the James Webb Space Telescope (JWST) is the discovery of the little red dots \cite[LRDs, e.g.][]{Kocevski_2023,Matthee_2024,Kokorev_2024,Akins_2024LRD}. This population is characterized by a ``V-shaped" continuum that has an extremely red rest-frame optical color and a blue UV color, with a turnover point at $\lambda_{\rm rest}\sim4000$~\AA\ \citep{Setton25_LRDTurnOver}. These sources also have compact morphologies in the rest-frame optical images, and 70--80\% of spectroscopically followed-up LRDs exhibit broad Balmer emission lines \citep[e.g.][]{Greene_2024,Kocevski25_LRDsurvey}, indicating the existence of accreting massive black holes (BHs) at their centers. These features make this new population unique and unexplored prior to JWST observations.

Since the discovery of LRDs, their physical nature remains under debate \citep[see][and references therein]{InayoshiHo26}. 
Early studies 
%argued that its red optical continuum is 
attributed their red continua to dust extinction with $A_{\rm V}\gtrsim3\ \mathrm{mag}$ on typical Type-1 active galactic nuclei \citep[AGNs, e.g.][]{Kocevski_2023,Barro_2023,Greene_2024,Labbe_2024}. However, continuous observational efforts have revealed several challenges to this picture. 
First, a majority of LRDs are undetected in the rest-frame infrared (IR) bands with JWST/MIRI, Spitzer, Herschel, and ALMA \cite[e.g.][]{Akins_2024LRD,Setton25_ALMA}. 
Second, these constraints on infrared emission imply a deficit of hot and cold dust, and recent studies have presented upper limits on the dust budget in LRDs with different attenuation laws and dust distributions \citep[e.g.][]{Chen25_DustCrisis,Li_LRD_2024,Casey24_DustinLRD}. 
%The severe extinction assumption also results in a very high LRD number density and black hole accretion density which can hardly be explained by the existing theories and simulations \citep[e.g.][]{Inayoshi_Ichikawa_2024,Matthee_2024,Akins_2024LRD}.
Third, the dust-reddened AGN scenario suggests that the cumulative mass accreted to AGNs over $5<z<9$ %(per comoving volume)
has reached $\gtrsim 20\%$ of the total BH mass density in the present-day universe \citep[e.g.][]{Inayoshi_Ichikawa_2024,Matthee_2024,Akins_2024LRD}, although independent X-ray AGNs over $0<z<5$ are known to contribute nearly 100\% of the local mass density \citep[e.g.,][]{Ueda_2014}.
This hypothetical estimate raises concerns about a potential violation of the BH mass conservation law.

Strong Balmer breaks and Balmer absorption lines have been widely observed in LRDs \citep[e.g.][]{Joudzbalis24_RosettaStone,Taylor25_CAPERSLRDz9,Naidu25_MoMBH1,Furtak25_QSO1,deGraaff25_Cliff,Lin26_TheEgg}, but are rarely seen in local Type-1 AGNs \citep{Shangguan26}.
Initially, these features were interpreted as the signature of massive quenched stellar components \citep[e.g.][]{WangB_2024,Kokorev24_LRDQuenching}. 
However, this assumption implies an excessively high stellar mass density in tension with the prediction from a flat $\Lambda$-cold dark matter universe \citep[e.g.,][]{WangB_2024,Akins_2024LRD}.
This has motivated an alternative non-stellar origin interpretation. 
\cite{Inayoshi25_absorption} proposed that LRDs host accreting BHs embedded in dense gas clouds with $n_{\rm H}\gtrsim 10^9\ \mathrm{cm^{-3}}$ and a high covering fraction.
%the black hole envelope model, in which an accreting black hole is embedded in a dense gaseous envelope with $n_{\rm H}\gtrsim10^9\ \mathrm{cm^{-3}}$. 
Such an environment naturally produces Balmer breaks and absorption lines, while radiation by the accretion disk heats the surrounding envelope that produces pseudo-thermal emission with $T_{\rm eff}\simeq 5000$~K, accounting for the rest-frame optical continuum shape successfully
\citep{Kido25_BHEnvelope,deGraaff25_Cliff,Naidu25_MoMBH1,Inayoshi26_LRDSpecUni,Sneppen26_LRDCocoon}.

In this paper, we present Skyfire-23082, an LRD at $z_{\rm spec}=3.721$ which we refer to hereafter as the \textit{Red Cliff}. % also known as CEERS-42696
The available data provide broad wavelength coverage from rest-frame $0.1$ to $4.5\ \mu$m in photometry and $0.37$ to $1.1\ \mu$m in medium-resolution spectroscopy.
The \textit{Red Cliff} shares several observational properties with previously reported LRDs exhibiting strong Balmer breaks \citep{deGraaff25_Cliff,Naidu25_MoMBH1,Torralba26_PANBH1}, including a V-shaped SED, compact morphology, broad H$\alpha$, H$\beta$, and Pa$\gamma$ lines, \ion{He}{1}$\lambda 10830$ emission, and prominent H$\alpha$ absorption features, as well as a comparably extreme Balmer break which is beyond what can be reproduced through stellar origin.
Most notably, the \textit{Red Cliff} has robust ($5\sigma$) MIRI detections extending to F2100W, corresponding to a rest-frame wavelength of $\sim4.5\ \mu$m, while the deepest previous MIR detection at $z>3$ was that of the \textit{Cliff} in F1800W, with $\mathrm{SNR}<4$.
Its NIR emission also shows a significant excess beyond the single-temperature blackbody component, suggesting the presence of warm dust. 
The \textit{Red Cliff} offers a rare view of warm dust in an LRD with an extreme Balmer break, possibly marking an early stage of dust formation, and it allows us to place new constraints on the competing models proposed to explain the physical nature of LRDs.

This paper is organized as follows. 
In Section \ref{sec:Obs}, we introduce the target selection method, imaging, and spectroscopic observations used in this research. Sections \ref{sec:SED} and \ref{sec:SEDFitting} characterize the properties of the UV-NIR SED, while Section \ref{sec:ELFitting} describes the fitting procedures and results of the emission lines. Then, in Section \ref{sec:Discussion} we examine the BH mass estimate and discuss the constraints on the dense gas envelope and dust attenuation. We finally summarize this work in Section \ref{sec:conclusion}.

Throughout the paper, we assume a flat $\Lambda$CDM universe with $H_0=70~\mathrm{km\ s^{-1}\ Mpc^{-1}}$ and $\Omega_\mathrm{m}=0.3$.
Magnitudes quoted in this paper are in the AB system \citep{Oke_Gunn_1983}.

\section{Observations and Data Reductions} \label{sec:Obs}

\subsection{Target Selection}\label{sec:TarSel}

The main focus of this research is the \textit{Red Cliff} (also known as Skyfire-23082)% and CEERS-42696)
, which is an LRD at $z=3.721$ located in the Extended Groth Strip (EGS) field %(R.A. $=214.949011$, Dec. $=52.851744$) 
and is covered by the Cosmic Evolution Early Release Science Survey (CEERS) program (ERS\#1345, PI: S. Finkelstein, \citealt{Bagley_CEERS_2023}). The basic information is summarized in Table \ref{tab:Photometry}.

The \textit{Red Cliff} was first identified as a photometrically selected LRD candidate by \citet{Kokorev_2024} with the ID CEERS-20897.  The source 
exhibits the so-called ``V-shaped" continuum, as its rest-frame UV color from the JWST/NIRCam imaging is ${\rm F115W-F150W}=0.10\pm0.18\ {\rm mag}$ and its rest-frame optical color is ${\rm F200W-F356W}=1.85\pm0.03\ \mathrm{mag}$.
This corresponds to rest-frame optical and UV continuum slopes of $\beta_{\rm opt} = 0.92\pm0.05$ and $\beta_{\rm UV}=-1.58\pm0.44$, which satisfy the LRD selection criteria of \citet{Kocevski25_LRDsurvey}.
This source is isolated and shows a compact morphology, as it is unresolved in all NIRCam images available in the CEERS field, according to the morphology analysis of \citet[][effective radius $r_e<0\farcs009$]{McGrath_CEERSGalfit}.
Additionally, this object was detected in MIRI imaging obtained by the MIRI EGS Galaxy and Active Galactic Nucleus (MEGA) survey (GO-3794, PI: A.~Kirkpatrick,  \citealt{Backhaus25}), which is different from multiple LRDs in early studies (e.g. \citealt{Akins_2024LRD}). For these reasons, this object was selected as one of the primary targets for spectroscopic follow-up observations with the Skyfire survey (GO-5718, PIs: D. Kocevski and J. Guo), and was reported as a broad-line emitter in \cite{Kocevski26_Skyfire}.

%%%%%%%%
%	Fig.1.     %
%%%%%%%%
\begin{figure*}
\centering
\includegraphics[width=150mm]{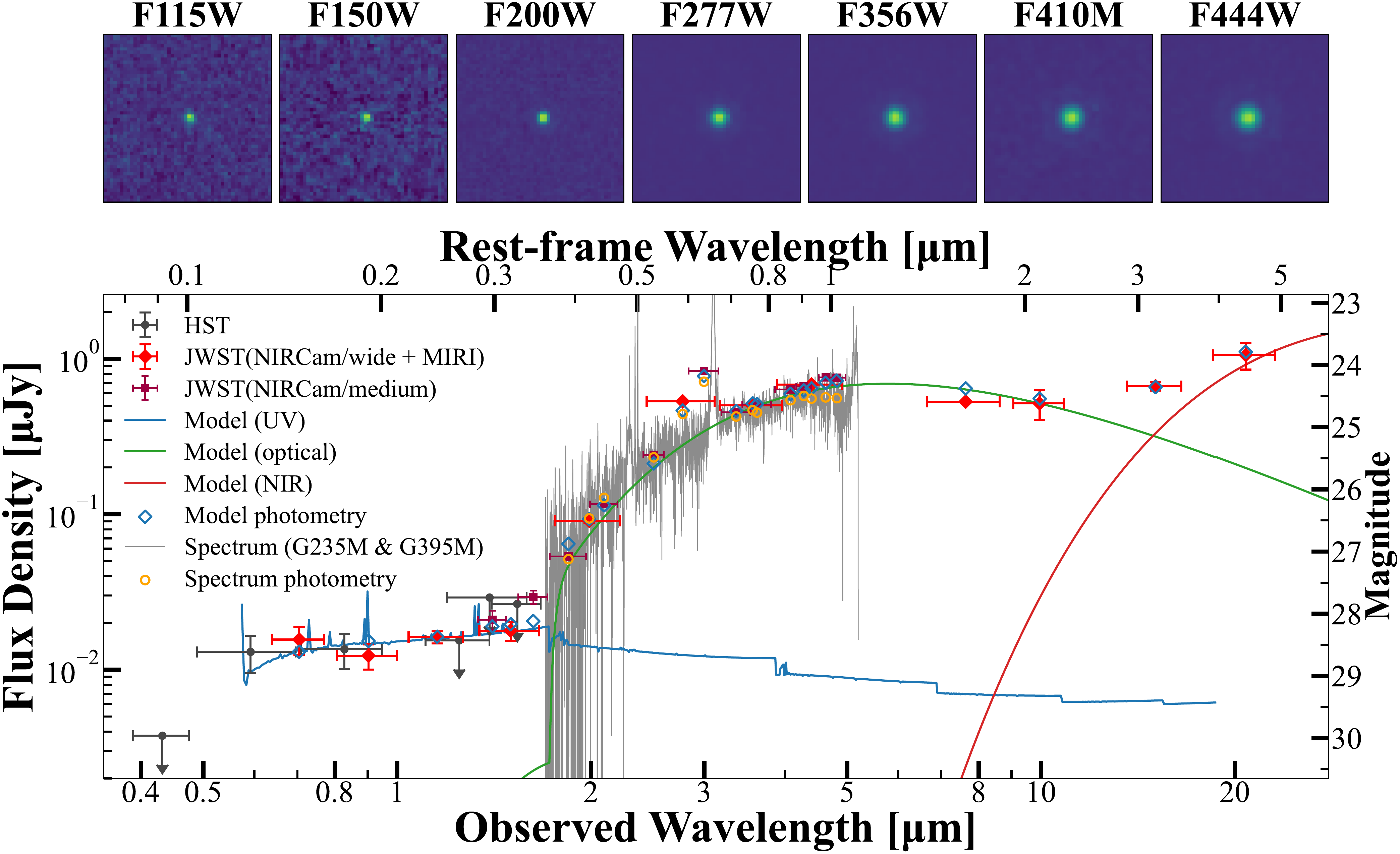}
\caption{Images and SED of the \textit{Red Cliff}.
(\textit{Top:}) The $1''.5 \times 1''.5$ postage stamps of the NIRCam images.
The filter name for each image is indicated at the top of each panel.
(\textit{Bottom:}) The rest-frame UV-to-NIR SED. 
%The JWST and HST photometry is shown in red and black, respectively.
The JWST wide-band (NIRCam+MIRI), JWST NIRCam medium-band, and HST photometry are shown as red diamonds, crimson squares, and dark
gray circles.
The wavelength coverage of each filter is indicated by the horizontal error bar. The upper limits show $1\sigma$ detection limits.
The NIRSpec G235M+G395M spectrum is shown in gray before the slit-loss correction. The average flux density in 14 covered filters (from F182M to F480M) calculated from the spectrum is shown in open yellow circles, 
demonstrating that the photometry and spectra match well on flux and only a modest slit-loss correction is required. 
The three components of the best-fit model we acquired in Section \ref{sec:SEDFitting} are shown in blue, green and red. The NIRCam and MIRI photometry synthesized by the model is shown as open blue diamonds.
}
\vspace{5mm}
\label{fig:confirmedAGN}
\end{figure*}

\subsection{Imaging} \label{sec:Image}

The \textit{Red Cliff} was observed in 6 filters of the Hubble Space Telescope,
20 broad and medium filters of JWST/NIRCam,  
and 4 MIRI filters, 
covering a wide wavelength range from rest-frame UV to NIR bands. 
For the HST and JWST/NIRCam photometry, we directly employ the data from the UNICORN v1.0 CEERS catalog (target ID 32982; Finkelstein et al. in preparation). 
We applied the aperture-corrected Kron photometry and the empirical errors (``EMP").
For the MIRI photometry, we use fluxes from the photometric catalog of \cite{Backhaus25}. The list of available bands and photometric results of our target are reported in Table \ref{tab:Photometry} and Figure~\ref{fig:confirmedAGN}. 

\begin{table*}[t]
\renewcommand\thetable{1} %! fix indexing
\caption{Basic information and photometry of the \textit{Red Cliff}}
\begin{center}
% \tablenum{1}
\begin{tabular}{lc@{\hspace{1.2cm}}lc}
\hline
\hline
Skyfire ID         & 23082 & R.A. (deg) & 214.949011 \\
UNICORN ID         & 32982 & Decl. (deg) & $+52.851744$ \\
         &  & $z_{\rm spec}$ & 3.721 \\
\hline
\hline
Filter  & $f_\nu$ ($\mathrm{\mu Jy}$) & Filter & $f_\nu$ ($\mathrm{\mu Jy}$) \\ 
\hline
HST/ACS F435W     & $<0.0038$             & JWST/NIRCam F250M & $0.2413\pm0.0060$ \\
HST/ACS F606W     & $0.0130\pm0.0035$     & JWST/NIRCam F277W & $0.5326\pm0.0039$ \\
HST/ACS F814W     & $0.0135\pm0.0034$     & JWST/NIRCam F300M & $0.8340\pm0.0068$ \\
HST/WFC3 F125W    & $<0.0154$             & JWST/NIRCam F335M & $0.4520\pm0.0051$ \\
HST/WFC3 F140W    & $<0.0291$             & JWST/NIRCam F356W & $0.5014\pm0.0026$ \\
HST/WFC3 F160W    & $<0.0265$             & JWST/NIRCam F360M & $0.5089\pm0.0049$ \\
JWST/NIRCam F070W & $0.0156\pm0.0032$     & JWST/NIRCam F410M & $0.6339\pm0.0052$ \\
JWST/NIRCam F090W & $0.0123\pm0.0023$     & JWST/NIRCam F430M & $0.6656\pm0.0082$ \\
JWST/NIRCam F115W & $0.0162\pm0.0015$     & JWST/NIRCam F444W & $0.6832\pm0.0027$ \\
JWST/NIRCam F140M & $0.0209\pm0.0030$     & JWST/NIRCam F460M & $0.7592\pm0.0094$ \\
JWST/NIRCam F150W & $0.0178\pm0.0025$     & JWST/NIRCam F480M & $0.7546\pm0.0078$ \\
JWST/NIRCam F162M & $0.0294\pm0.0030$     & JWST/MIRI F770W   & $0.530\pm0.006$ \\
JWST/NIRCam F182M & $0.0536\pm0.0029$     & JWST/MIRI F1000W  & $0.516\pm0.113$ \\
JWST/NIRCam F200W & $0.0908\pm0.0026$     & JWST/MIRI F1500W  & $0.667\pm0.043$ \\
JWST/NIRCam F210M & $0.1164\pm0.0040$     & JWST/MIRI F2100W  & $1.057\pm0.205$ \\
\hline
\end{tabular}
\label{tab:Photometry}
\end{center}
\tablecomments{The data sources of the photometry are described in Section~\ref{sec:Image}. For detections with significance lower than $3\sigma$, we report the $1\sigma$ upper limits here.
}
\vspace{5mm}
\end{table*}

\subsection{Spectroscopy}\label{sec:Spec}

The \textit{Red Cliff} was spectroscopically observed in two different JWST NIRSpec programs. First, the Skyfire program 
% \citep[GO\#5718, PIs: D. Kocevski and J. Guo;][]{Kocevski26_Skyfire} 
has five NIRSpec Micro-Shutter Array (MSA) pointings in the CEERS field, aiming to confirm the existence of AGNs from both unobscured candidates and LRDs through detecting broad Balmer emission lines. The Skyfire survey is described in detail in \citet{Kocevski26_Skyfire}. 
For each pointing, we used the G395M/F290LP configuration with three one-shutter nods, achieving a total exposure time of $7{,}020$ seconds. Observed on 2025 December $17^{\rm th}$, the \textit{Red Cliff} was selected as one of the main targets in this program due to its photometric identification as an LRD in \cite{Kokorev_2024} and due to its MIRI detection (see Section \ref{sec:TarSel}).

Additionally, the \textit{Red Cliff} was observed by the DeepDive program (GO\#3567, PI: F. Valentino), which is designed to study massive quiescent galaxies at $z\sim 3$--$4$ and contains five NIRCam pointings and eight NIRSpec MSA pointings. 
The primary targets of this project are 11 quiescent galaxies with $M_\star>10^{11}M_\odot$ and spectroscopic redshifts confirmed by ground-based observations. In the footprint of the CEERS field, the \textit{Red Cliff} was observed by the G235M/F170LP configuration with a total exposure time of $8{,}578$ seconds, although it is not included among the primary targets since it had no prior ground-based redshift.
%This object is not a primary target, but is observed by the DeepDive program.
More details of the DeepDive program are provided in \citet{Ito2025_Deepdive}. 
The observation was conducted on 2024 March $18^{\rm th}$.
This archival G235M spectrum has also been included in recent broad-line and Balmer-absorption censuses \citep{Baccus26,Yanagisawa26_ATLASII}.

\begin{figure*}[]
\centering
\includegraphics[width=140mm]{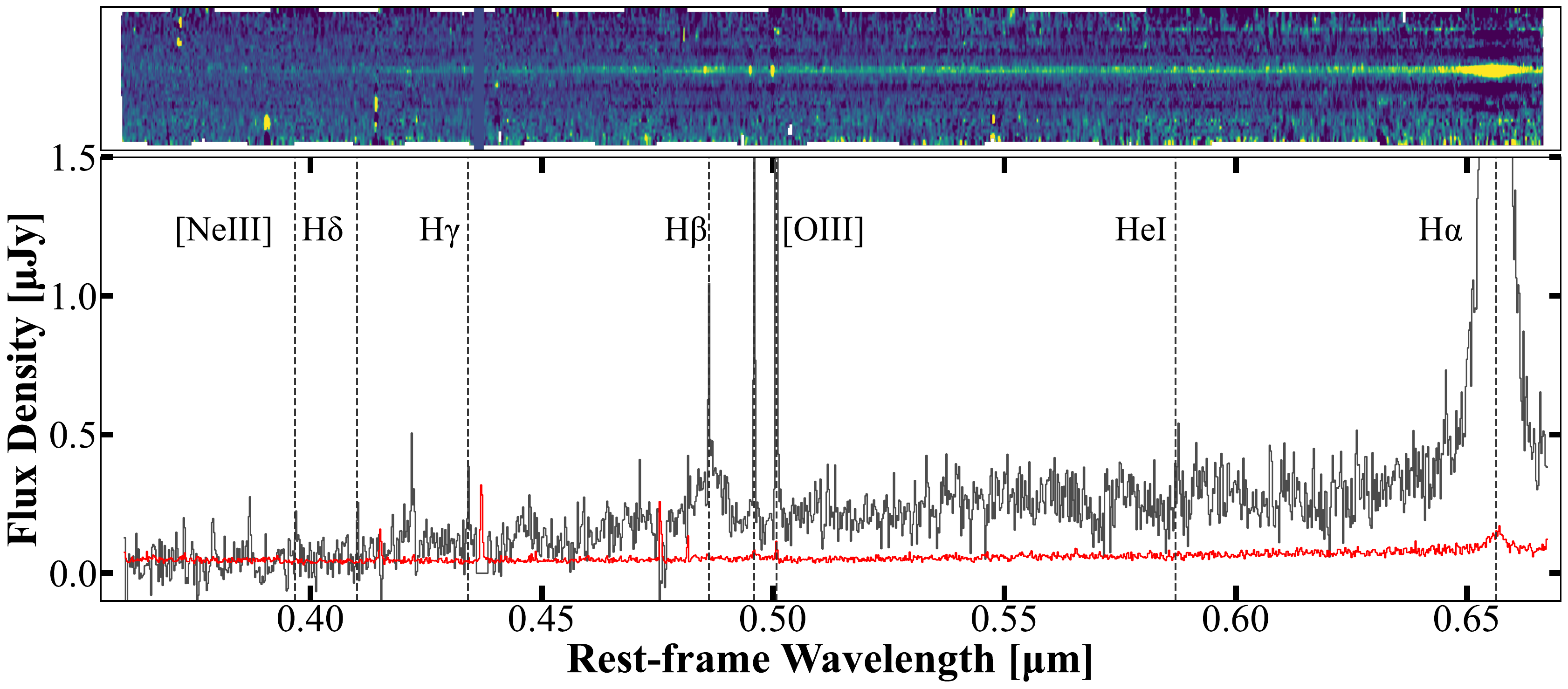}\\
\includegraphics[width=140mm]{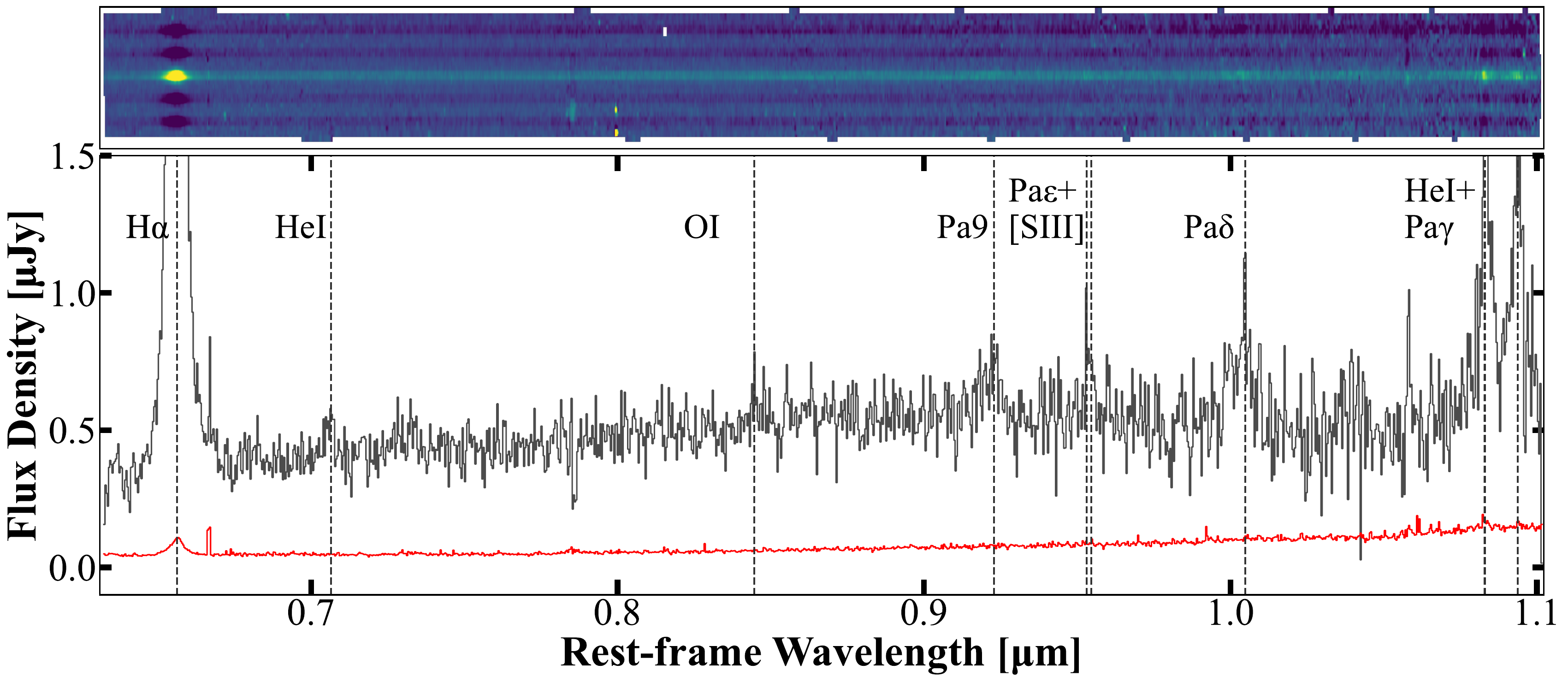}\\
\caption{The DeepDive G235M (\textit{Top}) and Skyfire G395M (\textit{Bottom}) spectra of the \textit{Red Cliff} before slit-loss correction. The 2D spectra and extracted 1D spectra are shown. The 1D data are shown in black while the 1$\sigma$ uncertainty is plotted in red. We mark the prominent emission lines with vertical black dashed lines. In the G235M 2D spectrum, the
zero-order image of another source near H$\gamma$ and [\ion{O}{3}]$\lambda 4363$ is masked to avoid confusion.
}
\vspace{5mm}
\label{fig:TwoSpec}
\end{figure*}

Both spectra were reduced using the methodology described in \cite{Kocevski26_Skyfire}. 
The final 2D and 1D spectra of the two programs are presented in Figures \ref{fig:confirmedAGN} and \ref{fig:TwoSpec}. We confirm the redshift of this object at $z_{\rm spec}=3.721$ based on the centroid of the narrow [\ion{O}{3}]$\lambda\lambda$4959,5007 doublet, which is in agreement with the redshift measured by a comprehensive fit on multiple lines reported in \cite{Kocevski26_Skyfire}. 
For this object, the continuum is bright enough to be detected in both medium resolution spectra. We note that the fluxes of both spectra are in good agreement with each other within $3\%$ on the continuum of their overlapping wavelength range ($2.99$--$3.05\ \mu$m) and $1\%$ for the H$\alpha$ fluxes (Appendix~\ref{sec:InstruResDis}). 
They also align with the NIRCam photometry measurement within $35\%$ before any further calibration, but show an increasing deficit from short to long wavelengths which is most probably caused by the slit loss from the increasing point-spread function size. We therefore correct both spectra with one linear function of wavelength, $c(\lambda)=c_0+c_1(\lambda/\mu{\rm m}-3.5)$, fitted to the ratios of the NIRCam to the synthetic flux densities. The fitted correction parameters are $c_0=$\,$1.146\pm0.021$ and $c_1=$\,$0.107\pm0.021$. The corrections are $1.02$ at H$\beta$, $1.10$ at H$\alpha$, and $1.32$ at \ion{He}{1}~$\lambda10830$. All spectral properties in the remainder of this paper refer to the corrected spectra.

%%%%%%%%
%	Fig.2.     %
%%%%%%%%

\section{Data Analysis}\label{sec:DA}
Figure~\ref{fig:confirmedAGN} shows the photometric SED and NIRCam images of the 
\textit{Red Cliff} and the photometry is reported in Table \ref{tab:Photometry}. The photometry shows a flat rest-frame UV continuum with a pronounced Balmer break between F150W and F200W. A red continuum is observed in optical bands, followed by another rise in the two longest-wavelength MIRI/F1500W and F2100W bands in the rest-frame NIR. 
We quantify the continuum slopes and the photometric Balmer break in Section \ref{sec:SED}, and model the UV-to-NIR SED in Section~\ref{sec:SEDFitting}.
\subsection{Spectral Energy Distribution}\label{sec:SED}

Following the continuum slope measurement in \cite{Kocevski25_LRDsurvey}, we tested whether the \textit{Red Cliff} is consistent with the photometric LRD criteria.
The UV spectrum slope derived from a single power-law fitting with the F814W, F115W, and F150W flux densities is $\beta_{\rm UV} (\equiv {\rm d\ ln}\ f_\lambda/{\rm d\ ln}\ \lambda)=-1.58\pm0.44$
and the optical slope is $\beta_{\rm opt}=0.92\pm0.05$, obtained from the F200W and F356W flux densities. We intentionally excluded the F277W from the optical slope estimate since the F277W photometry is affected by H$\alpha$ emission. These slopes reflect the V-shaped continuum and satisfy the LRD criteria.

This object exhibits a stronger Balmer break in comparison with most typical LRDs and massive quiescent galaxies. 
Due to the lack of spectroscopic coverage at wavelengths shorter than the Balmer limit wavelength, we do not compute the flux discontinuity across the break from the spectral data.
Instead, we measure the Balmer break strength using the F150W (rest-frame $\sim3200$ \AA) and F200W (rest-frame $\sim4200$ \AA) photometry that capture the flux density at both the bluer and redder sides of the break without being affected by strong line emission.
Thus, we use $f_{\rm \nu,F200W}/f_{\rm \nu,F150W}=5.09\pm0.73$ to represent the Balmer break strength. 

\begin{figure}
\centering
\includegraphics[width=80mm]{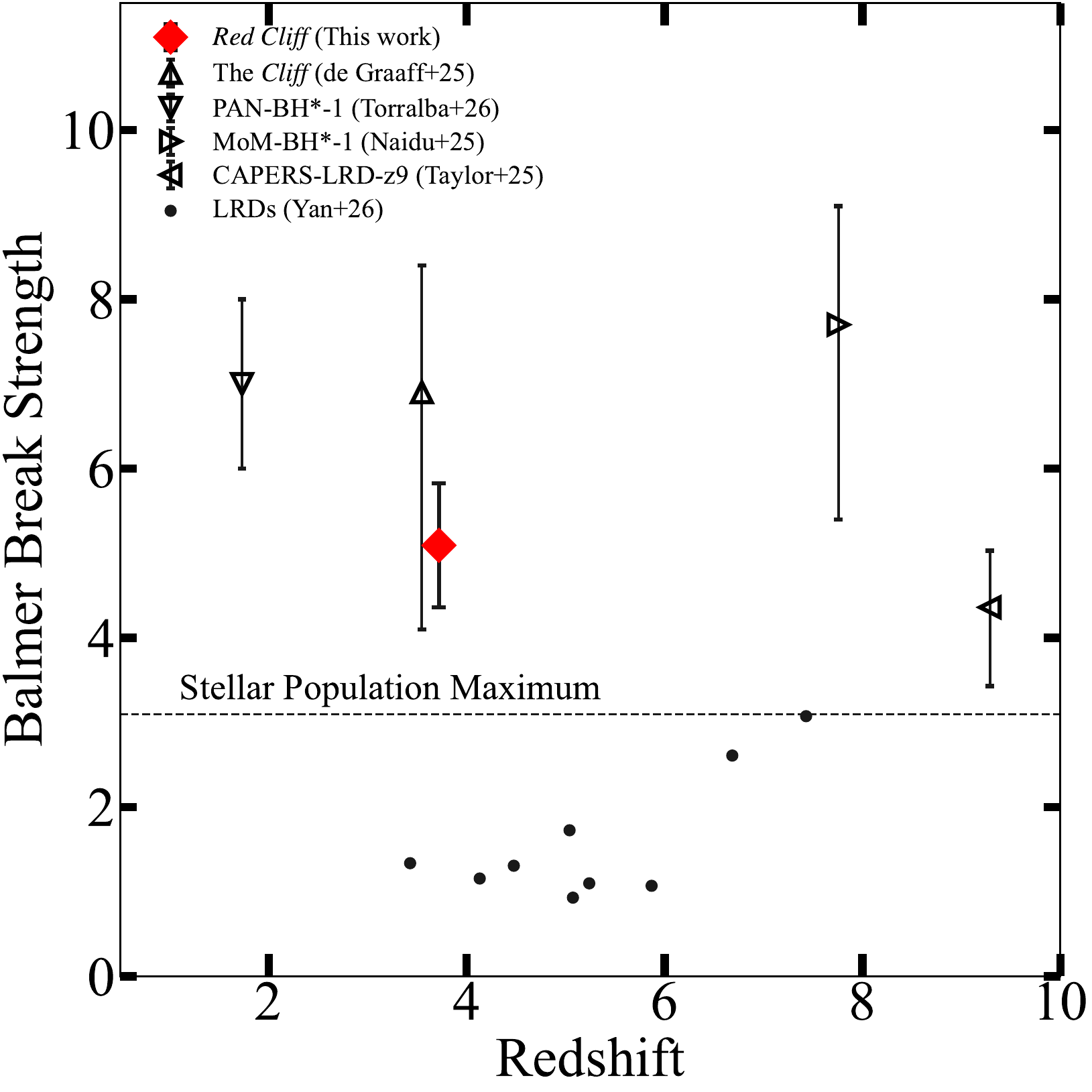}\\
\caption{The Balmer break strength of LRDs. The \textit{Red Cliff} is shown in a red diamond. The LRDs with known strong Balmer breaks, the \textit{Cliff} \citep{deGraaff25_Cliff}, PAN-BH*-1 \citep{Torralba26_PANBH1}, MoM-BH*-1 \citep{Naidu25_MoMBH1} and CAPERS-LRD-z9 \citep{Taylor25_CAPERSLRDz9} are also plotted with the upward, reverse, right and left open triangles, respectively. Other LRDs with moderate Balmer break strength reported in \cite{YanZu26_BBBDBA} are shown in black dots. The dashed horizontal line represents the upper limit of the stellar population \citep[$\sim 3.1$, e.g.][]{deGraaff25_Cliff}.
}
\vspace{5mm}
\label{fig:BBStrength}
\end{figure}

Figure \ref{fig:BBStrength} compares the Balmer break strength with literature values. The Balmer break of the \textit{Red Cliff} is stronger than the upper limit predicted from stellar population synthesis models and those observed in most LRDs. 
A few exceptions include the \textit{Cliff} \citep{deGraaff25_Cliff}, MoM-BH*-1 \citep{Naidu25_MoMBH1}, CAPERS-LRD-z9 \citep{Taylor25_CAPERSLRDz9} and PAN-BH*-1 \citep{Torralba26_PANBH1}. These objects have Balmer break strengths of $\sim 4-7$. 

\subsection{SED Fitting: Blackbody+Balmer-break Model}\label{sec:SEDFitting}

To explain the shape of the SED, we tested the SED fitting with different models. We note that the HST photometry is not included in the fitting input due to the low SNR, and the redshifts of all models are fixed to the spectroscopic redshift  $z_{\rm [OIII]}=3.7210$ measured from the [\ion{O}{3}]$\lambda\lambda4959,5007$ doublet (see Section~\ref{sec:ELFitting}).

We construct a model with multiple components. First, we adopted a star-forming galaxy model from \cite{Inoue_2011}. This model has a nearly flat continuum slope in $f_\nu$, which can nicely represent the SED in the rest-frame UV part. 
We note that this is just one possible model to explain the UV emission. Since we only have photometry measurements in the rest-frame UV band, we cannot determine the origin of the UV light. 

Then, we use a modified blackbody SED to represent the continuum on the rest-frame optical wavelength. In this wavelength range, it shows a rising SED from rest-frame $\sim4000$ \AA\ to $\sim7000$ \AA, and becomes flat at $\sim10000$ \AA. Therefore, we expect the blackbody temperature $T_{\rm opt}$ to fall in the range of $4000$–$5000$ K, and we treat it as a free parameter in the fitting. We next modify the model with a Balmer break as we reported in the observational data (Section~\ref{sec:SED}). According to \cite{Inayoshi25_absorption}, the dense gas slab surrounding an AGN with $n_{\rm H}\sim10^{9-11}\ \mathrm{cm^{-3}}$ can produce a Balmer break feature. The transmission curve is calculated following the method described in Appendix B of \cite{Inayoshi_Shangguan_26}, assuming the hydrogen column density $N_{\rm H}=10^{24}\ {\rm cm^{-2}}$, volume density $n_{\rm H}=10^{10}\ {\rm cm^{-3}}$ and ionization parameter $\mathrm{log}\ U=-1.5$.
Additionally, we add a fixed emission-line template constructed from all measured spectral lines acquired in Section~\ref{sec:ELFitting}, which notably captures the strong H$\alpha$ boost in F277W and F300M, as well as Pa$\delta$+\ion{Fe}{2}~$\lambda9999$ in F460M and F480M.
By contrast, \HbOIII falls in the gap between F210M and F250M, and Pa$\gamma$+\ion{He}{1}~$\lambda10830$ lies redward of F480M, so neither of them affects the photometry. Including fixed emission lines in the SED fitting requires an iteration. We note that the luminosity of both continuum components and emission lines converges within three runs as we expected.

Finally, we adopted another blackbody emission with a lower temperature $T_{\rm NIR}$ to explain the rising SED at rest-frame $\lambda_{\rm rest}>2\ \mathrm{\mu m}$. This temperature is one free parameter to be decided in the following fitting. Here we only have two photometry data points and use one blackbody model to represent the emission, and we do not exclude any other reasonable radiation mechanisms.

In total, we have five free parameters in each fitting: the luminosities of three components and the temperatures of the two blackbody emissions. We fit the SED model described above to the photometry with a Markov Chain Monte Carlo (MCMC) method, using the \texttt{emcee} Python package \citep{Foreman-Mackey13_emcee}. We employ 32 MCMC ``walkers" initialized around parameter values corresponding to the observed fluxes in the F150W, F444W, and F2100W bands for the three luminosities with two initial temperatures of $T_{\rm opt}=4500\ \mathrm{K}$ and $T_{\rm NIR}=800\ \mathrm{K}$. Each walker is allowed to have 5000 steps to explore the parameter space, and the first 2000 steps are discarded to reduce the ``burn-in" effect of the chain.

The fitting result to all 24 JWST bands is reported as follows. For the UV component, it reaches a total UV luminosity of\ $L_{\rm UV}=6.50^{+0.37}_{-0.37}\times10^{42}\ \mathrm{erg\ s^{-1}}$ at the rest-frame wavelength range $1216$--$3646$ \AA. The optical component exhibits a temperature of $T_{\rm opt}=4153^{+45}_{-44}$ K and a total luminosity of $L_{\rm opt}=7.41^{+0.16}_{-0.16}\times10^{43}\ \mathrm{erg\ s^{-1}}$. 
The NIR component has a temperature of $T_{\rm NIR}=594^{+73}_{-54}\ \mathrm{K}$ with a total luminosity of $L_{\rm NIR}=3.15^{+1.09}_{-0.86}\times10^{43}\ \mathrm{erg\ s^{-1}}$. The NIR component carries 28\% of the total luminosity integrated in rest-frame UV-NIR wavelengths, suggesting moderate dust attenuation.

We note that an LRD analog at $z\simeq 0.1$, the \textit{Egg} (\citealt{Lin26_TheEgg}), also exhibits a NIR flux excess detected in multiple bands. These excesses were interpreted with a three-component blackbody model emitted by dust, with temperatures spanning from $\sim1000\ \mathrm{K}$ to $\sim90\ \mathrm{K}$. Given the limited number of NIR detections for our object, we adopt a single-component blackbody model rather than introducing additional components that cannot be robustly constrained. The resulting temperature falls within the range covered by the blackbody components of the \textit{Egg}, suggesting a consistent origin of the NIR excess.
Additionally, we notice that only $20\%$ of the NIR blackbody component is emitted at $\lambda_{\rm rest}\lesssim4.5\ \mu$m and most of the component comes from the extrapolation. Thus, the $L_{\rm NIR}$ should be considered model dependent.

%%%%%%%%
%	Fig.3.     %
%%%%%%%%

\subsection{Emission Line Fitting}\label{sec:ELFitting}

With the broad wavelength coverage of the two medium resolution spectra, we can identify multiple emission lines, including Balmer, Paschen, helium, and metal lines. In this section, we describe how we fit the emission lines to measure their profiles and fluxes. The measurements of all lines are shown in Table \ref{tab:EmissionLines}. 

For each emission line, we perform the fitting on a window with a width of $\pm15{,}000$~km~s$^{-1}$ from the slit-loss corrected spectrum. 
We estimate the continuum in each window by adopting the continuum model acquired in Section \ref{sec:SEDFitting} and rescaling it by a factor $k$ during the fitting. We found that $k$ falls within $\pm19\%$ of unity for most of the windows, except [\ion{Ne}{3}]$\lambda$3869 which is near the edge of the G235M spectrum and requires $k=0.63$. Regarding the instrumental resolution, the value stated in the official JWST documentation assumes a 2.2 pixel width of the target \citep{Jakobsen22_NIRSpec}, and a higher spectral resolution may be achieved with a point source by $11\%$ to $\simeq100\%$ \citep[e.g.][]{deGraaff24_IonGasKin,Shajib25_NIRSpecR}. In this study, we use a correction of $1.7$ on the resolving power, adopted from \cite{Rusakov26_LRDCocoons} to estimate the line-spread function (LSF) and apply it to emission line fitting. 
We note that any reasonable choice of LSF width does not significantly affect our conclusions.

\subsubsection{[\ion{O}{3}]$\lambda\lambda4959,5007$}\label{sec:O3}
We fit the [\ion{O}{3}]$\lambda\lambda4959,5007$ doublet with a single Gaussian profile for each line, assuming that both lines have the same width and a fixed flux ratio of [\ion{O}{3}]$\lambda5007$/[\ion{O}{3}]$\lambda4959=3:1$. The fitting result is shown in Table \ref{tab:EmissionLines} and Figure \ref{fig:HbO3}. We take the redshift $z_{\rm [OIII]}=3.7210$ to be the systemic redshift of the target and the intrinsic line width ${\rm FWHM_{[OIII]}=115\ km\ s^{-1}}$ to be the fiducial width of the narrow component in other lines. 
These two values are applied to the further fitting. We note that the [\ion{O}{3}] width is narrower than the instrumental resolution. It highly depends on the estimate of spectral resolution and does not strongly affect the further fitting since it is always convolved with the LSF.

\subsubsection{H$\beta$}

Secondly, we perform our measurement on the Balmer lines. We begin with the H$\beta$ emission line because it has a clear narrow component comparing with H$\alpha$.

The fitting procedure is described as follows.
For the H$\beta$ emission line, we tested fitting it with models which contain one, two, or three Gaussian components. Here, all components share the same redshift to [\ion{O}{3}] with no velocity shift allowed, and the width of the narrowest component is fixed to be the same as [\ion{O}{3}].

For each model, we first perform a least-squares fitting with the \textit{curve\_fit} method in the \texttt{scipy} package. Then we refit it with the MCMC method, and the least-squares result is treated as the initial guess of the MCMC walkers. We again use the \texttt{emcee} package to do the fitting and the walker setup is similar to Section \ref{sec:SEDFitting}.

\begin{figure}
\centering
\includegraphics[width=85mm]{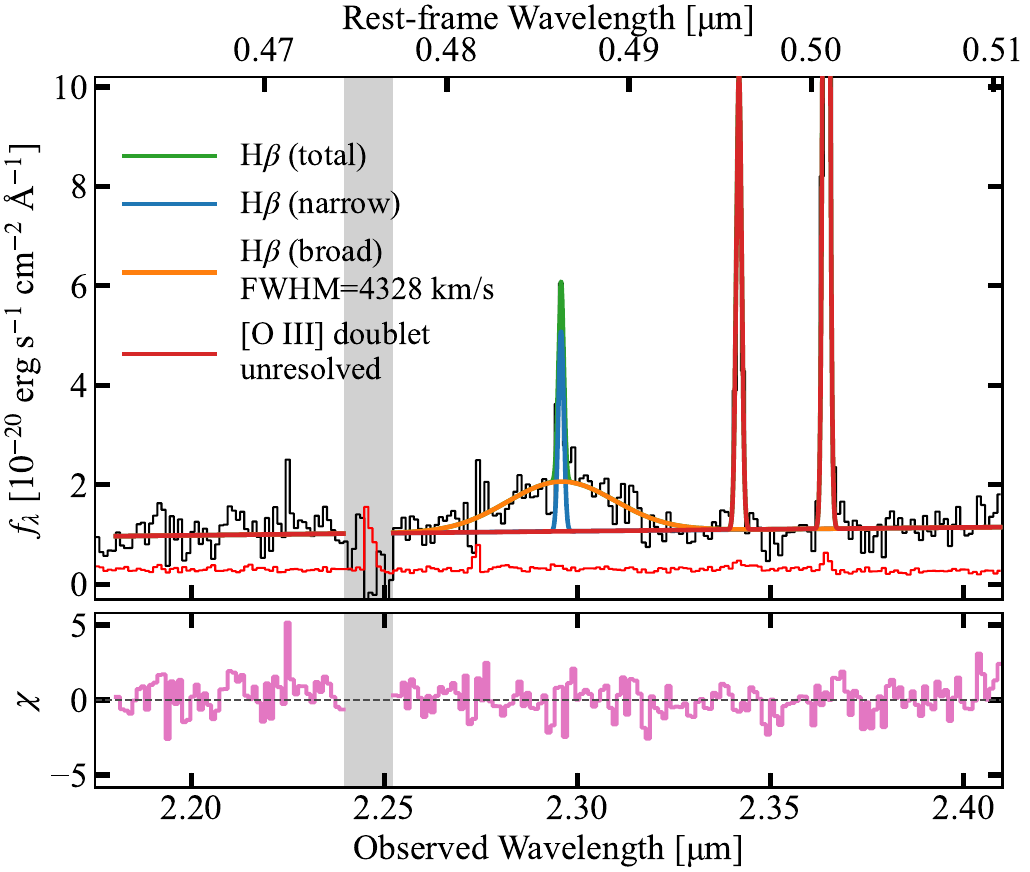}\\
\caption{\HbOIII emission. \textit{Top}: The observation data is plotted in black while the 1$\sigma$ error is in red. For [\ion{O}{3}] doublet, the fitting result is shown in red curve. For H$\beta$, the blue curve represents the narrow component and the orange curve refers to the broad component. The final total result is shown in green. The region contaminated by artifacts in the 2D spectrum is shaded by gray and excluded from the fitting. \textit{Bottom}: The residual ($\chi\equiv(f_{\rm \lambda, data}-f_{\rm \lambda, model})/\sigma$) of fitting.
}
\vspace{5mm}
\label{fig:HbO3}
\end{figure}

Finally, we choose the model with the lowest Bayesian Information Criterion (BIC) as the fitting result. Presented in Figure~\ref{fig:HbO3}, this refers to a double-Gaussian model and the third Gaussian component is not preferred, unlike the fitting of H$\alpha$ (see the following section). The electron-scattering-driven exponential wing is not preferred either.
We note that although there is an apparent 2-pixel absorption blueward to the line center, the BIC does not support a robust detection of the absorption feature. Therefore, we confirm the existence of the broad component with $\mathrm{FWHM_{H\beta,b}}=4328^{+428}_{-377}\ \mathrm{km\ s^{-1}}$ and $F_{\rm H\beta,b}= 3.51^{+0.31}_{-0.30}\times10^{-18}\ \mathrm{erg\ s^{-1}\ cm^{-2}}$.

%%%%%%%%
%	Fig.4.     %
%%%%%%%%

\subsubsection{H$\alpha$}\label{sec:Ha}

We next study the H$\alpha$ emission. We note that the H$\alpha$ emission line, which is located at the long-wavelength end of the G235M and the short-wavelength end of the G395M, is detected by both spectra. Here, we use the G235M data for the higher spectral resolution at the long-wavelength end, and the differences of the two spectra are discussed in Appendix~\ref{sec:InstruResDis}.

The procedure to fit the H$\alpha$ emission line is the same as in H$\beta$. Additionally, we test whether the [\ion{N}{2}] doublet is detected. The doublet is also fixed to the same redshift and width as [\ion{O}{3}], and the flux ratio is set to  [\ion{N}{2}]$\lambda6583$/[\ion{N}{2}]$\lambda6548=3:1$. For models with more than one component, we examined if any absorption feature exists on the broad components.
According to \cite{Inayoshi25_absorption}, the profile of the absorption is determined by 
\begin{equation}\label{Equ:abs}
f_\lambda=1-C+Ce^{-\tau_\lambda},
\end{equation}
where
\begin{equation}\label{Equ:tau_lambda}
    \tau_\lambda=\tau_0{\rm exp}[-\dfrac{(\Delta v-c(\lambda-\lambda_0)/\lambda_0)^2}{b^2}],
\end{equation}
where $C$ is the covering factor, $\tau_0$ is the optical depth at the absorption center, $\Delta v$ is the velocity shift and $b$ represents the width of the absorption. By definition, we have the constraints $0<C<1$, $\tau_0>0$ and $b>0$ and they are applied in the fitting. We also tested this absorption model on other emission lines. For H$\beta$ emission line, no significant absorption is detected.

However, we report two caveats on the H$\alpha$ fitting. 
The first one is the degeneracy between the narrow component and the absorption. In the H$\alpha$ emission line, the apparent absorption component is near to the line center with a velocity shift $|\Delta v|\lesssim50\ \mathrm{km\ s^{-1}}$, which is smaller than the LSF width $133\ \mathrm{km\ s^{-1}}$. 
This small shift causes the narrow and absorption components to blend under the current spectral resolution, making it difficult to determine the narrow component flux and the absorption depth independently. Here we assume the narrow line region of the system follows the Case B recombination and fix the narrow component flux to $F_{\rm H\alpha,n}=3.1\times F_{\rm H\beta,n}= 2.18\times10^{-18}\ \mathrm{erg\ s^{-1}\ cm^{-2}}$ \citep{Osterbrock_1989}. We note that multiple previous studies reported that the narrow components of the Balmer lines in the LRDs follow the Case B relation (e.g. \citealt{Nikopoulos25}) and we regard this assumption as reasonable.

The second caveat occurs in the estimation of $\tau_0$. From Equation~(\ref{Equ:tau_lambda}),  we found that the value of $\tau_0$ mainly affects the steepness of the absorption edge. However, there are only $\sim 2$ pixels of detection for the saturated absorption, and it provides little information on the detailed shape of the absorption. Thus, $\tau_0$ remains unconstrained. %and the MCMC walkers continuously rise up during the fitting. 
Here we set a nominal upper limit $\tau_0<1000$ to guarantee a reasonable fit on the other parameters. This upper limit is chosen to allow for a very optically thick environment and the precise value does not significantly affect the result.
%\red{we honestly report the fitting output of $\tau_0$ in Table \ref{tab:EmissionLines}}. 

\begin{figure}[]
\centering
\includegraphics[width=85mm]{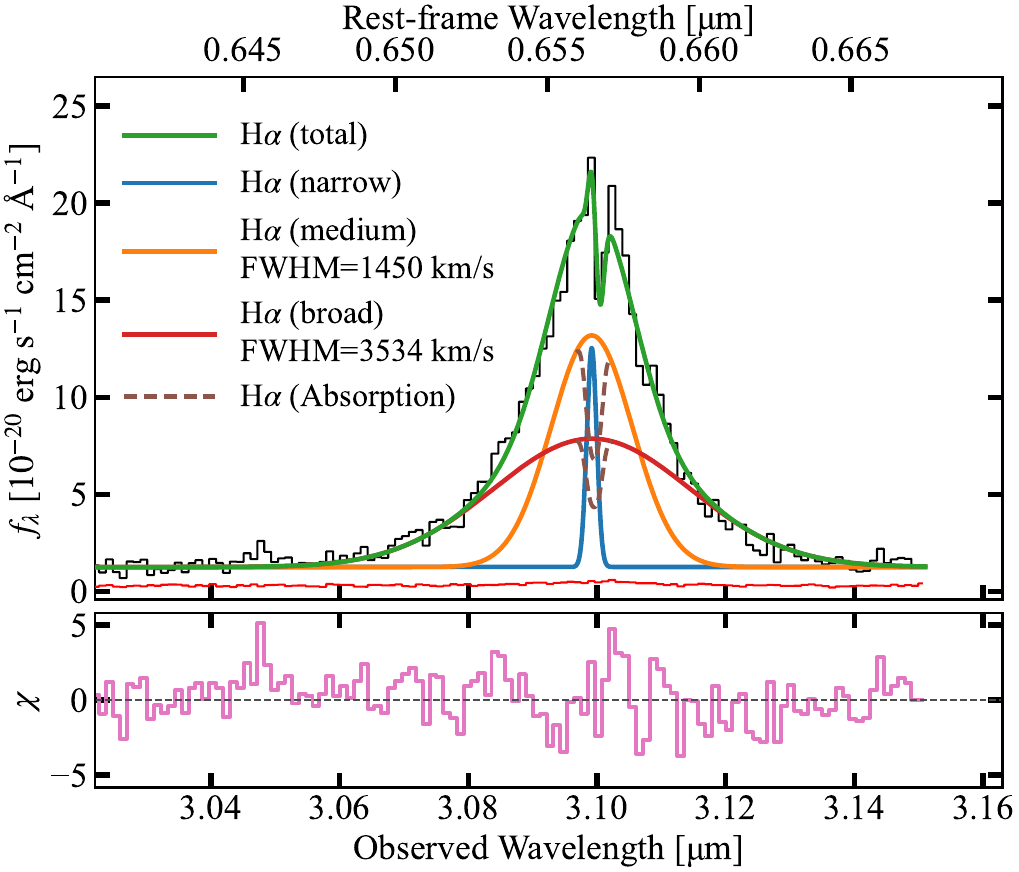}\\
\caption{H$\alpha$ emission. \textit{Top}: The observation data is plotted in black while the 1$\sigma$ error is in red. The narrow, medium and broad components are shown in blue, orange and red, respectively. The absorption on the medium and broad component is in dashed brown curve while the final complete model is in green.  \textit{Bottom}: The residual of fitting.
}
\vspace{5mm}
\label{fig:Ha}
\end{figure}

In Figure~\ref{fig:Ha}, we show that a 3-Gaussian model with absorption is preferred, and [\ion{N}{2}] is not significantly detected. 
We derive a medium component with $\mathrm{FWHM_{H\alpha,m}}=1450^{+80}_{-83}\ \mathrm{km\ s^{-1}}$ and a broad component with $\mathrm{FWHM_{H\alpha,b}}=3534^{+198}_{-173}\ \mathrm{km\ s^{-1}}$. We note that even the broadest component is narrower than the broad H$\beta$, implying a complicated kinematic and radiating environment in the central region of the object.
One absorption feature is found with a velocity offset $\Delta v=36^{+5}_{-5}\ \mathrm{km\ s^{-1}}$ and a width of $b=49^{+5}_{-4}\ \mathrm{km\ s^{-1}}$. We find that at this velocity range, the absorber masks nearly half of the emitter, leading to a covering factor of $C=0.55^{+0.03}_{-0.03}$.

We note that \citet{Yanagisawa26_ATLASII} independently detected this H$\alpha$ absorption in the archival DeepDive G235M spectrum (as DeepDive-20910), reporting a consistent redshifted, optically thick absorber ($\Delta v_{\rm abs}=10^{+85}_{-19}\ \mathrm{km\ s^{-1}}$, $\mathrm{FWHM}_{\rm abs}=113^{+24}_{-46}\ \mathrm{km\ s^{-1}}$, and $\log\tau_0=1.15\pm0.53$). Their higher inferred covering factor ($C_f=0.88^{+0.09}_{-0.14}$) and slightly different centroid likely reflect differences in the assumed broad-line profile and the treatment of the blended narrow H$\alpha$ component.
While the majority ($\simeq83\%$) of LRDs with Balmer line absorption in the current census exhibit blueshifted absorption \citep{Yanagisawa26_ATLASII}, the \textit{Red Cliff} is among the small minority with redshifted H$\alpha$ absorbers, alongside the \textit{Cliff} \citep{deGraaff25_Cliff}, A2744-45924 \citep{Labbe_2024,Matthee26}, BT-J1148 \citep{Matthee_2024,Yanagisawa26_ATLASII}, and OCEANS-100424 \citep{Davis26}. More discussion about these targets is in Section~\ref{sec:Abs}.

%%%%%%%%
%	Fig.5.     %
%%%%%%%%

\subsubsection{\ion{He}{1}~$\lambda$10830+Pa$\gamma$}\label{sec:HeI}
\begin{figure}[]
\centering
\includegraphics[width=85mm]{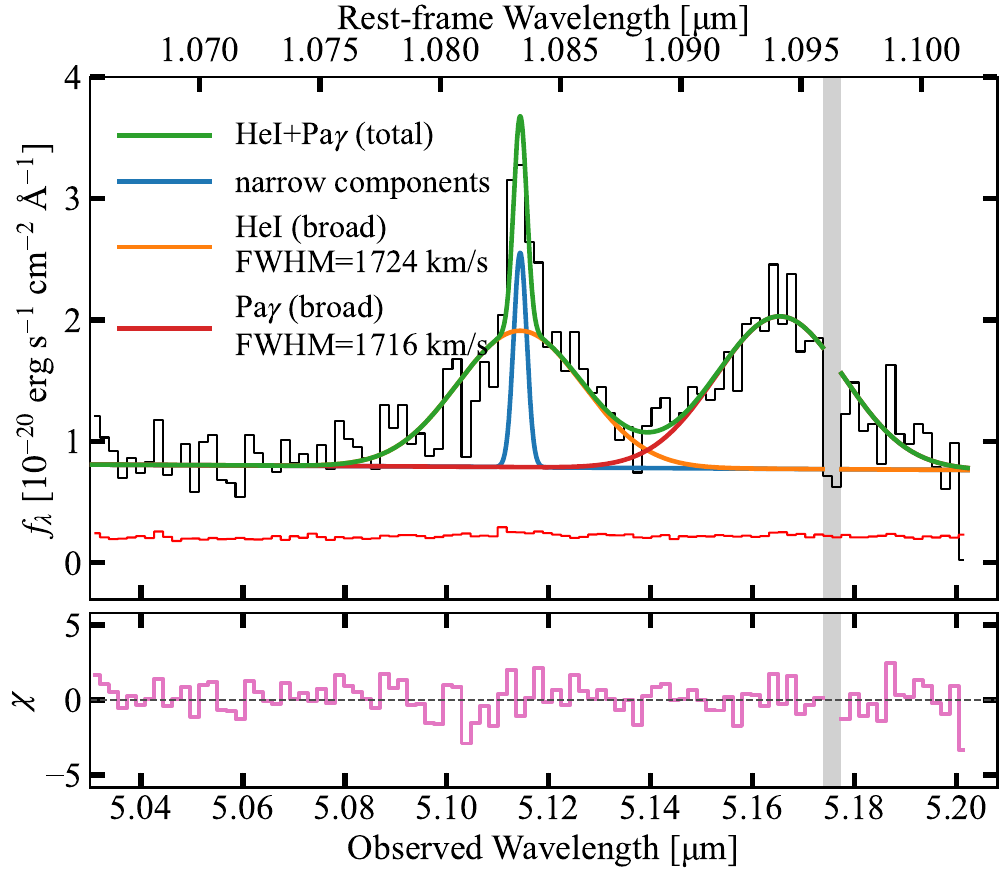}\\
\caption{\ion{He}{1}+Pa$\gamma$ emission. \textit{Top}: The observation data is plotted in black while the 1$\sigma$ error is in red. The narrow, broad \ion{He}{1} $\lambda10830$ and broad Pa$\gamma$ components are shown in blue, orange and red, respectively. The final complete model is in green.
\textit{Bottom}: The residual of fitting.
}
\vspace{5mm}
\label{fig:HeIPag}
\end{figure}

Here we highlight the measurement on the \ion{He}{1}~$\lambda$10830+Pa$\gamma$ lines. The zoom-in spectrum and fitting result are shown in Figure \ref{fig:HeIPag}. These two lines are fitted simultaneously because of their similar wavelength. The fitting procedure is similar to H$\beta$ and we also examined whether each of these two emission lines contains a broad component and an absorption feature. We found that the fitting supports that both lines have a broad component with $\mathrm{FWHM_{10830,b}}=1724^{+220}_{-189}\ \mathrm{km\ s^{-1}}$ and $\mathrm{FWHM_{Pa\gamma,b}}=1716^{+151}_{-143}\ \mathrm{km\ s^{-1}}$. 

We notice that there is a tentative absorption detection of \ion{He}{1}$\lambda10830$. Fitting with the absorption will decrease the $\chi^2$ by 13. However, it is not preferred by the BIC due to the new parameters introduced. We therefore adopt the model without absorption to keep the consistency in the study, and the discussion is left in Section \ref{sec:Abs} and Appendix \ref{app:hei}. No absorption is significantly detected in Pa$\gamma$, and the two redshifted faint pixels are artifacts or contamination, according to the 2D spectrum. 

\subsubsection{Other Lines}\label{sec:OtherLines}

\begin{figure*}[]
\centering
\includegraphics[width=175mm]{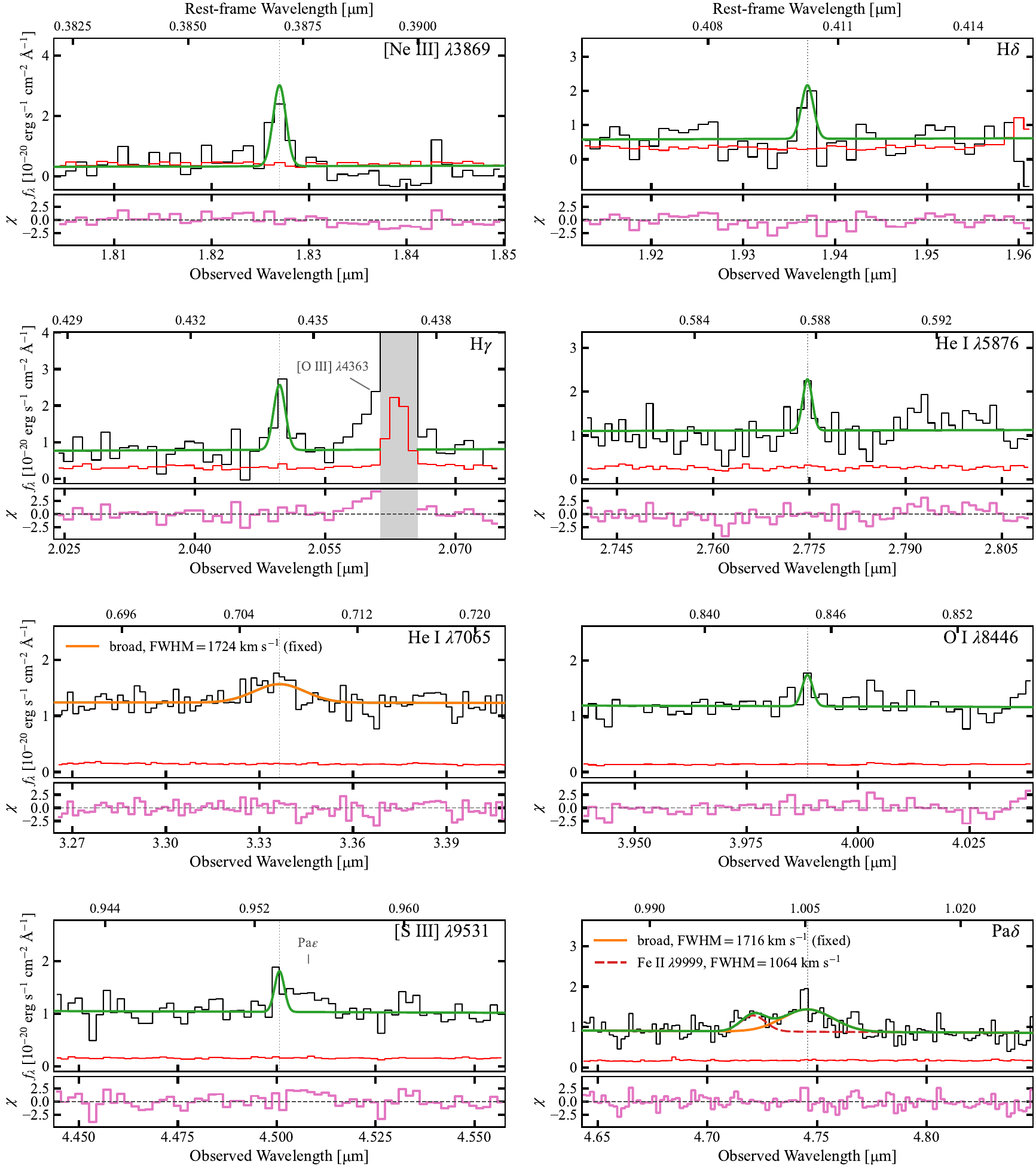}
\caption{Same as Figure~\ref{fig:HbO3}, but for the other lines of Table~\ref{tab:EmissionLines}, one line per panel (dotted line: expected position). The green curve is the model (continuum and all components of the fit). All lines except \ion{He}{1}~$\lambda7065$ and Pa$\delta$ have only a narrow component. 
\ion{He}{1}~$\lambda7065$ has only a broad component, with fixed FWHM to broad \ion{He}{1}~$\lambda10830$; for Pa$\delta$, the broad Pa$\delta$ component with the FWHM of Pa$\gamma$ (orange) and \ion{Fe}{2}~$\lambda9999$ (red dashed) are also shown (Section~\ref{sec:OtherLines}). Weak lines with $<3\sigma$ detections are not listed in Table~\ref{tab:EmissionLines} but marked in the plot if they are in the wavelength range.}
\label{fig:gallery}
\end{figure*}

The properties of other emission lines identified with a $\mathrm{SNR}>3$ in the two spectra are listed in Table \ref{tab:EmissionLines} and shown in Figure \ref{fig:gallery}. 
%For all of these emission lines, only a narrow component can be identified and we report the flux here.
[\ion{Ne}{3}]~$\lambda3869$, H$\delta$, H$\gamma$, \ion{He}{1}~$\lambda5876$, \ion{O}{1}~$\lambda8446$, and [\ion{S}{3}]~$\lambda9531$ show only narrow components. 
\ion{He}{1}~$\lambda7065$ has a broad component, whose width is poorly constrained. We thus fix its FWHM to that of broad \ion{He}{1}~$\lambda10830$ ($1724$~km~s$^{-1}$), and obtain a flux of $6.95^{+1.05}_{-1.10}\times10^{-19}\ {\rm erg\ s^{-1}\ cm^{-2}}$.
Then we estimated the upper limit of the broad components in other Balmer and \ion{He}{1} lines by summing up the error spectrum. With the width fixed to that of broad H$\beta$, broad H$\gamma$ and H$\delta$ have $2\sigma$ upper limits of $5.6\times10^{-19}$ and $6.3\times10^{-19}\ {\rm erg\ s^{-1}\ cm^{-2}}$. Similarly, with the width fixed to that of broad \ion{He}{1}~$\lambda10830$, broad \ion{He}{1}~$\lambda5876$ has $F<$\,$3.0\times10^{-19}\ {\rm erg\ s^{-1}\ cm^{-2}}$.

Additionally, the blue wing of [\ion{O}{3}]~$\lambda4363$ is detected with $>4\sigma$, but it is adjacent to the zero-order image of another source in the 2D spectrum (intentionally masked in Figure~\ref{fig:TwoSpec} to avoid misleading demonstration), and we do not use it.

A single broad Gaussian for Pa$\delta$ (FWHM\,$=$\,$2517^{+368}_{-334}$ km~s$^{-1}$) leaves a positive residual $\simeq1000$--$2500$~km~s$^{-1}$ blueward of the line. This unfitted emission is likely to be \ion{Fe}{2}~$\lambda9999$, which is commonly blended with Pa$\delta$ in the near-infrared spectra of AGNs \citep[e.g.][]{Landt08_AGNNIR}. We notice that the width of Pa$\delta$ is therefore not well determined once \ion{Fe}{2} is included, and we adopt the width of the well-measured Pa$\gamma$ line of the same series. Thus, Pa$\delta$ has a flux of $1.54\times10^{-18}\ {\rm erg\ s^{-1}\ cm^{-2}}$ ($27\%$ less than the single Gaussian), and \ion{Fe}{2}~$\lambda9999$ has a flux of $6.3\times10^{-19}\ {\rm erg\ s^{-1}\ cm^{-2}}$. 

\begin{table*}[tbp]
\renewcommand\thetable{2} %! fix indexing
\caption{Emission Line Properties}
\begin{center}
\begin{tabular}{lc@{\hspace{1.5cm}}lc}
\hline
\hline
Property & Value & Property & Value \\
\hline
\multicolumn{2}{c}{[\ion{O}{3}]$\lambda5007$} & \multicolumn{2}{c}{H$\alpha$ (G395M)}\\
$z_{\rm [OIII]}$ & $3.72105^{+0.00003}_{-0.00003}$ & $F_{\rm H\alpha,m}$ & $2.12^{+0.14}_{-0.14}\times10^{-17}$\\
$F_{\rm [OIII]}$ & $4.81^{+0.09}_{-0.09}\times10^{-18}$ & $\mathrm{FWHM_{H\alpha,m}}$ & $1566^{+60}_{-60}$\\
$\mathrm{FWHM_{n}}$ & $115^{+9}_{-9}$ & $F_{\rm H\alpha,b}$ & $2.27^{+0.14}_{-0.13}\times10^{-17}$\\
\multicolumn{2}{c}{H$\beta$} & $\mathrm{FWHM_{H\alpha,b}}$ & $3865^{+161}_{-149}$\\
$F_{\rm H\beta,n}$ & $7.04^{+0.65}_{-0.65}\times10^{-19}$ & $C$ & $0.83^{+0.11}_{-0.13}$\\
$F_{\rm H\beta,b}$ & $3.51^{+0.31}_{-0.30}\times10^{-18}$ & $\Delta v$ & $16^{+8}_{-8}$\\
$\mathrm{FWHM_{H\beta,b}}$ & $4328^{+428}_{-377}$ & $\tau_0$ & $>25$\\
\multicolumn{2}{c}{H$\alpha$ (G235M, adopted)} & $b$ & $30^{+7}_{-5}$\\
$F_{\rm H\alpha,n}$ & $2.18\times10^{-18}$ (fixed) & \multicolumn{2}{c}{\ion{He}{1}$\lambda10830$+Pa$\gamma$}\\
$F_{\rm H\alpha,m}$ & $1.92^{+0.20}_{-0.19}\times10^{-17}$ & $F_{\rm 10830,n}$ & $5.75^{+0.91}_{-0.90}\times10^{-19}$\\
$\mathrm{FWHM_{H\alpha,m}}$ & $1450^{+80}_{-83}$ & $F_{\rm 10830,b}$ & $3.49^{+0.29}_{-0.28}\times10^{-18}$\\
$F_{\rm H\alpha,b}$ & $2.51^{+0.18}_{-0.19}\times10^{-17}$ & $\mathrm{FWHM_{10830,b}}$ & $1724^{+220}_{-189}$\\
$\mathrm{FWHM_{H\alpha,b}}$ & $3534^{+198}_{-173}$ & $F_{\rm Pa\gamma,b}$ & $3.94^{+0.29}_{-0.28}\times10^{-18}$\\
$C$ & $0.55^{+0.03}_{-0.03}$ & $\mathrm{FWHM_{Pa\gamma,b}}$ & $1716^{+151}_{-143}$\\
$\Delta v$ & $36^{+5}_{-5}$ & \multicolumn{2}{c}{Pa$\delta$}\\
$\tau_0$ & $>36$ & $F_{\rm Pa\delta,b}$ & $1.54^{+0.18}_{-0.19}\times10^{-18}$\\
$b$ & $49^{+5}_{-4}$ & $F_{\rm FeII\lambda9999}$ & $6.3^{+2.4}_{-1.6}\times10^{-19}$\\
\hline
\multicolumn{4}{c}{Other lines}\\
$F_{\rm [NeIII]\lambda3869}$ & $4.44^{+0.70}_{-0.70}\times10^{-19}$ & $F_{\rm HeI\lambda7065,b}$ & $6.95^{+1.05}_{-1.10}\times10^{-19}$\\
$F_{\rm H\delta}$ & $2.64^{+0.49}_{-0.51}\times10^{-19}$ & $F_{\rm OI\lambda8446}$ & $1.69^{+0.42}_{-0.42}\times10^{-19}$\\
$F_{\rm H\gamma}$ & $3.03^{+0.59}_{-0.59}\times10^{-19}$ & $F_{\rm [SIII]\lambda9531}$ & $2.39^{+0.48}_{-0.48}\times10^{-19}$\\
$F_{\rm HeI\lambda5876}$ & $2.18^{+0.54}_{-0.53}\times10^{-19}$ & & \\
\hline
\end{tabular}
\label{tab:EmissionLines}
\end{center}
\tablecomments{Fluxes in erg~s$^{-1}$~cm$^{-2}$ and velocities in km~s$^{-1}$. Uncertainties are 1$\sigma$. Widths are intrinsic, and velocities are measured from the wavelength derived from the intrinsic redshift (Section~\ref{sec:O3}). Narrow components have the width of [\ion{O}{3}] and are not repeated. The subscripts n, m, and b denote the narrow, medium, and broad components. Broad-line fluxes are intrinsic, i.e., before absorption, and the H$\alpha$ absorber covers the medium and the broad components. The H$\alpha$ fit to G235M is adopted, and the independent fit to G395M with the same model (Appendix~\ref{sec:InstruResDis}) is listed for comparison. In both fits, the narrow H$\alpha$ flux is fixed to $3.1\times F_{\rm H\beta,n}$. For $\tau_0$, the $2\sigma$ lower limits for a uniform prior $0<\tau_0<1000$ are shown because the absorption is saturated. For Pa$\delta$ and \ion{He}{1}$\lambda7065$, the emission line width is fixed to the broad component of Pa$\gamma$ and \ion{He}{1}$\lambda10830$, respectively.}
\end{table*}

\section{Discussion}\label{sec:Discussion}
 
\subsection{Black Hole Mass}\label{sec:BHPropertyDis}
Here, we estimate the black hole mass with two approaches. First, we derive the single-epoch black hole mass with different emission lines. For H$\alpha$, we adopted the equation from \cite{Greene_Ho_2005}:
\begin{align}
%    M_{\rm BH,H\alpha,1}=\left(2.0^{+0.4}_{-0.3}\right)\times
%    10^6\left(\dfrac{L_{\rm H\alpha}}{10^{42}\ {\rm erg\ s^{-1}}}\right)^{0.55\pm0.02}\\
%    \times\left(\dfrac{\rm FWHM_{\rm H\alpha,b}}{10^{3}\ {\rm km\ s^{-1}}}\right)^{2.06\pm0.06}M_{\odot}\\
%    = 6.9^{+0.9}_{-0.7}\times10^7 M_\odot
    M_{\rm BH,H\alpha}&=
    2.0^{+0.4}_{-0.3}\times 10^6~M_{\odot}\nonumber\\
    \times &
    \left(\dfrac{L_{\rm H\alpha}}{10^{42}\ {\rm erg\ s^{-1}}}\right)^{0.55\pm0.02} \left(\dfrac{\rm FWHM_{\rm H\alpha,b}}{10^{3}\ {\rm km\ s^{-1}}}\right)^{2.06\pm0.06},\nonumber\\[5pt]
    &\simeq  7.1^{+0.8}_{-0.7}\times10^7 M_\odot.
\end{align}
We note that for this object, the FWHM of the medium H$\alpha$ component already exceeds the fiducial threshold of a broad line ($1000\ \mathrm{km\ s^{-1}}$). Thus, we adopt the total luminosity of the medium and broad components as $L_{\rm H\alpha}$. We notice that these multiple broad Gaussian components might suggest the existence of a binary black hole companion \citep{Inayoshi_Shangguan_26}. 
\cite{Kocevski26_Skyfire} reported a black hole mass of $1.02^{+0.13}_{-0.13}\times10^8\msun$, with H$\alpha$ single-epoch scaling relationship calibrated in \cite{Reines13_DwarfGalaxyAGN}.
For H$\beta$, we also applied the calibration from \cite{Greene_Ho_2005}:
\begin{align}
    M_{\rm BH,H\beta}&=(3.6\pm0.2)\times    10^6~M_\odot\nonumber\\
    \times &\left(\dfrac{L_{\rm H\beta}}{10^{42}\ {\rm erg\ s^{-1}}}\right)^{0.56\pm0.02}\left(\dfrac{\rm FWHM_{\rm H\beta,b}}{10^{3}\ {\rm km\ s^{-1}}}\right)^{2},\nonumber\\[5pt]
    &\simeq  4.3^{+1.1}_{-0.8}\times10^7 M_\odot.
\end{align}

From the SED fit, we obtain a monochromatic luminosity at rest-frame 5100 \AA\ of $\lambda L_{5100}=3.00^{+0.08}_{-0.08}\times10^{43}\ \mathrm{erg\ s^{-1}}$.
Using this continuum luminosity together with the H$\alpha$ and H$\beta$ line widths, 
we estimate the black hole masses to be $M_{\rm BH,H\alpha}^{\rm cont}=3.1^{+0.4}_{-0.3}\times10^7~ M_\odot$ and $M_{\rm BH,H\beta}^{\rm cont}=3.8^{+0.8}_{-0.6}\times10^7~M_\odot$, for H$\alpha$ and H$\beta$ lines, respectively (Equation 1, 5, and 6 from \citealt{Greene_Ho_2005}). The two H$\beta$ estimates agree within a 1$\sigma$ uncertainty, while the continuum-based H$\alpha$ estimate is lower than the line-luminosity-based mass by a factor of $\sim2.3$.
This discrepancy appears consistent with the fact that the broad H$\alpha$ equivalent widths in LRDs are higher than those of typical AGNs by a factor of three \citep{Maiolino25_Xray}.

For Pa$\gamma$, we use Equation~2 from \cite{Landt13_BHMassNIR}:
\begin{align}
M_{\rm BH,Pa\gamma}&=1.8\times 10^7~M_\odot \nonumber\\
\times & \left(\dfrac{\nu L_{\rm\nu, 1\mu m}}{10^{44}\ {\rm erg\ s^{-1}}}\right)^{0.44}\left(\dfrac{\rm FWHM_{\rm Pa\gamma,b}}{10^{3}\ {\rm km\ s^{-1}}}\right)^{1.76},\nonumber\\[5pt]
&\simeq 3.5^{+0.6}_{-0.5}\times10^7 M_\odot,
\end{align}
which is originally calibrated on broad Pa$\alpha$ and Pa$\beta$ lines, but also extrapolated to Pa$\gamma$ lines as a reference \citep[e.g.][]{WangB_2025}.

Secondly, we calculate the black hole mass from the luminosity using the following relation:
\begin{align}
    M_{\rm BH,Edd}&\simeq 7.9\times 10^5~M_\odot \times \lambda_{\rm Edd}^{-1}\left(\frac{L_{\rm bol}}{10^{44}~{\rm erg~s}^{-1}}\right),\nonumber\\
    &\simeq (1.28\pm0.03)\times10^6~\msun.
\end{align}

Here we assume the Eddington ratio to be $\lambda_{\rm Edd}=1$, since recent works suggest that LRDs may undergo super-Eddington accretion \citep[e.g.][]{Pacucci24_SuperEdd,Inayoshi25_absorption} and the luminosity is close to the Eddington luminosity.
The bolometric luminosity is converted from $\lambda L_{\rm5100}$, with a correction factor of $5.4$ for LRDs \citep{Greene26_BolCorr}.
%We also use the total luminosity of the three SED components in Section \ref{sec:SEDFitting} to represent the bolometric luminosity. We argue that since LRDs are mainly undetected in other bands, the main energy output should fall in the rest-frame UV to NIR band, and this assumption is reasonable.

The black hole masses estimated from different approaches are listed in Table \ref{tab:BHMass}. We found that the single-epoch masses align with each other within $\sim0.5$ dex, but are $\sim1.5$ dex above the mass assuming Eddington accretion.
Thus, if the virial assumptions hold, the \textit{Red Cliff} accretes at a few percent of the Eddington rate, well below the super-Eddington accretion proposed for LRDs. The masses would be lower if the line widths are not set by virial motions alone, for example if the wings are broadened by electron scattering in the dense gas \citep[e.g.][]{Rusakov26_LRDCocoons}.
%These two black hole mass estimate are significantly not aligned. It might suggests that many scaling relations in LRDs have big differences to the calibration on the local AGNs.

%\red{BH mass: Edd ratio 1? single-epoch? BH Properties, Relation of BLs in lines.}
\begin{table}[t]
\renewcommand\thetable{3} %! fix indexing
\caption{Black Hole Mass Estimates}
\begin{center}
% \tablenum{1}
\begin{tabular}{cc}
\hline
\hline
 Method & Mass [$10^6\ M_{\odot}$]  \\ 

\hline
Single Epoch \\
\hline
H$\alpha$ with $L_{\rm H\alpha}$&$71^{+8}_{-7}$\\
H$\alpha$ with $\lambda L_{\rm 5100}$&$31^{+4}_{-3}$\\
\cite{Kocevski26_Skyfire}&$102^{+13}_{-13}$\\
H$\beta$ with $L_{\rm H\beta}$&$43^{+11}_{-8}$\\
H$\beta$ with $\lambda L_{\rm 5100}$&$38^{+8}_{-6}$\\
Pa$\gamma$ with $\nu L_{\nu, 1\ \mu \rm m}$&$35^{+6}_{-5}$\\
\hline
Eddington Luminosity&$1.28\pm0.03$\\

\hline

\end{tabular}
\label{tab:BHMass}
\end{center}
\tablecomments{
Black hole masses derived by different methods. The single epoch estimates with Balmer lines are from \cite{Greene_Ho_2005}, and the Pa$\gamma$ estimate is based on \cite{Landt13_BHMassNIR}, extrapolated by \cite{WangB_2025}. Uncertainties only include measurement errors.
}
\vspace{5mm}
\end{table}

%\subsection{Broad-line Profiles}\label{sec:BLProfile}

\subsection{Emission and Absorption Lines}

\subsubsection{Broad-line Profiles}\label{sec:BLProfile}

For LRDs, the profiles and origins of the broad line component are currently under debate. 
The Gaussian profile has been taken as the fiducial choice and applied to the emission line fitting in many studies \citep[e.g.][]{Matthee_2024,Taylor_24_BLAGN,WangB_2025,Jones25_LRDBH}. However, multiple recent studies \citep[e.g.][]{Rusakov26_LRDCocoons,Torralba26_PANBH1} claim that the broad component exhibits an exponential profile. 
For this object, we found that the exponential wing model is not preferred by the BIC of the fitting on broad H$\beta$ emission.

Additionally, these two kinds of profiles are made by different physical reasons and may be distinguished by the emission line properties. 
The Gaussian profile is produced by the Keplerian motion of the broad-line region and different lines have different line widths. 
In particular, the relation between H$\alpha$ and H$\beta$ broad lines is expected to follow the relationship observed in local AGNs \citep{Greene_Ho_2005},
\begin{align}
   \frac{\mathrm{FWHM_{H\beta}}}{1000~\mathrm{km\ s^{-1}}}&= 1.07^{+0.07}_{-0.07} \times \left(\dfrac{\mathrm{FWHM_{H\alpha}}}{1000\ \mathrm{km\ s^{-1}}}\right) ^{(1.03\pm0.03)},
\end{align}
because of the shallower optical depths of the H$\beta$ emission lines.
For the exponential profile, however, the emission line is broadened by electron scattering and all lines approximately share the same width.
For our target, the FWHMs of the four broad components are significantly different, which supports the assumption of kinematic line broadening.
The expected H$\beta$ FWHM from the H$\alpha$ with the local calibration is $3930\pm420\ \mathrm{km\ s^{-1}}$ and is consistent with the measurement on the \textit{Red Cliff}.

\subsubsection{Balmer Line Decrements}\label{BLRatio}

At $T=10^4$~K, Case~B recombination gives the Balmer decrement values of H$\alpha$/H$\beta=2.86$ and H$\gamma$/H$\beta=0.468$ for $n_e=10^2\ {\rm cm^{-3}}$ \citep[e.g.][]{Osterbrock_1989}. However, the \textit{Red Cliff} shows the broad H$\alpha_{\rm b}$/H$\beta_{\rm b}=7.1^{+0.9}_{-0.8}$ and the broad H$\gamma_{\rm b}$/H$\beta_{\rm b}$ ratio of $<$\,$0.16$ ($2\sigma$).
Interpreting these values by dust extinction requires $A_V=3.1^{+0.4}_{-0.4}$~mag and $>9.0$~mag, respectively, assuming a Calzetti law \citep{Calzetti_2000}. These results conflict with the upper limit calculated in Section~\ref{sec:BHEnvelopeDis}.
On the other hand, these Balmer decrements can be naturally explained by the radiative transfer effects in dense gas clouds. According to Figure~5 in \cite{YanZu26_BBBDBA}, the \textit{Red Cliff} hosts dense gas clouds with a hydrogen column density of $N_{\rm H}\simeq 10^{24}\ {\rm cm^{-2}}$ and a volume density of $n_{\rm H}\simeq 10^{10}\ {\rm cm^{-3}}$.

\subsubsection{Absorption Features}\label{sec:Abs}
The saturated H$\alpha$ absorption requires a column density of hydrogen at the $n=2$ level to be $N_{\mathrm H,2}\gtrsim$\,$4.0\times10^{14}$~cm$^{-2}$ at $2\sigma$ confidence, according to Equation 2 of \cite{Inayoshi25_absorption}. 
This feature evidences the presence of dense gas in the LRD nucleus. 
The absorption also has a small velocity shift: $+36^{+5}_{-5}$~km~s$^{-1}$, which is similar to the H$\alpha$ absorption of the \textit{Cliff} ($+49^{+26}_{-21}$~km~s$^{-1}$; \citealt{deGraaff25_Cliff}). 
The absorbing gas is nearly static or slowly falling toward the BH instead of outflowing.
With an effective covering factor of $C=0.55$, the absorber might cover a large portion, but not all, of the emission at the line center.
As discussed in Section \ref{sec:Ha}, only five known high-redshift LRDs exhibit redshifted H$\alpha$ absorption. Among them, the \textit{Red Cliff} has the smallest velocity shift.
Notably, all five sources have prominent Balmer breaks, consistent with the trend between Balmer break strength and absorber velocity reported by \citet{Matthee26} and \citet{Davis26}.
Physically, these targets may suggest that all systems hosting infalling absorbers possess a dense pseudo-photosphere. One physical interpretation is a balance between gravity and radiation pressure, in which denser absorbers become gravity-dominated and fall inward \citep{Yanagisawa26_ATLASII}.
Alternatively, these systems may be viewed along an equatorial line of sight that intercepts the inflowing gas \citep{Matthee26}.

For a given transition of hydrogen from an upper level ($u$) to a lower level ($l$), the optical depth at the line center is
\begin{align}
\tau_0=\sqrt{\pi}\,e^2 f_{lu}\lambda_{lu} N_{\mathrm{H},l}/(m_ec\,b),
\end{align}
where $e$ is the electron charge, $m_e$ is the
electron mass, $f_{lu}$ is the oscillator strength between the two states, $\lambda_{lu}$ is the wavelength of a photon emitted in the transition, and $N_{\mathrm{H},l}$ is the column density of the hydrogen at the lower level \citep{Draine11_ISMBook}.

Thus, as for the same Balmer series, the optical depth at H$\beta$ is $0.138$ times that at H$\alpha$ for the same absorber. Therefore, we have $\tau_{\rm 0,H\beta}\gtrsim5$ at $2\sigma$ confidence. On the other hand, the non-detection of H$\beta$ absorption might suggest that the $N_{\rm H,2}$ of the absorber is not high enough to create saturated H$\beta$ absorption if the absorber is cold and has zero source function. Assuming that an H$\beta$ absorption with $\tau_{\rm 0,H\beta}$ comparable to H$\alpha$ ($\gtrsim36$) should be detected, we can derive an upper limit of $N_{\rm H,2}$ to be $\lesssim2.0\times10^{15}\ \mathrm{cm^{-2}}$.

In contrast to H$\alpha$, the tentative \ion{He}{1}~$\lambda10830$ absorber (Appendix~\ref{app:hei}) would be blueshifted by $\simeq$\,$-736$~km~s$^{-1}$, within the range of $-230$ to $-830$~km~s$^{-1}$ found for other LRDs \citep{Joudzbalis24_RosettaStone,WangB_2025,Loiacono25_BiRD,Lin26_TheEgg}. If the detection is real, the velocity might suggest that the \ion{He}{1} absorber outflow coexists with the nearly static H$\alpha$ absorbing gas.

\subsection{Photosphere and Dust}\label{sec:BHEnvelopeDis}

If the optical component is emitted by the photosphere of a dense envelope around the BH \citep[e.g.][]{Inayoshi25_absorption}, its luminosity and temperature imply a photospheric radius of $R_{\rm ph}=(L_{\rm opt}/4\pi\sigma_{\rm SB}T_{\rm opt}^4)^{1/2}\simeq$\,$1.9\times10^{16}$~cm. 
This radius is comparable to or slightly smaller than the H$\beta$ broad-line region size expected from the local radius-luminosity relation, corresponding to $R_{\rm BLR}\simeq$\,$4.6\times10^{16}$~cm \citep{Bentz13_BLR}.
If the NIR component originates from thermal emission by warm dust heated by the central source, radiative equilibrium places the dust layer at $R_{\rm dust}\simeq 2.97^{+1.17}_{-0.95}\times 10^{17}$~cm, or $\simeq 16^{+7}_{-5}$ times the photospheric radius.

\begin{figure}
\centering
\includegraphics[width=80mm]{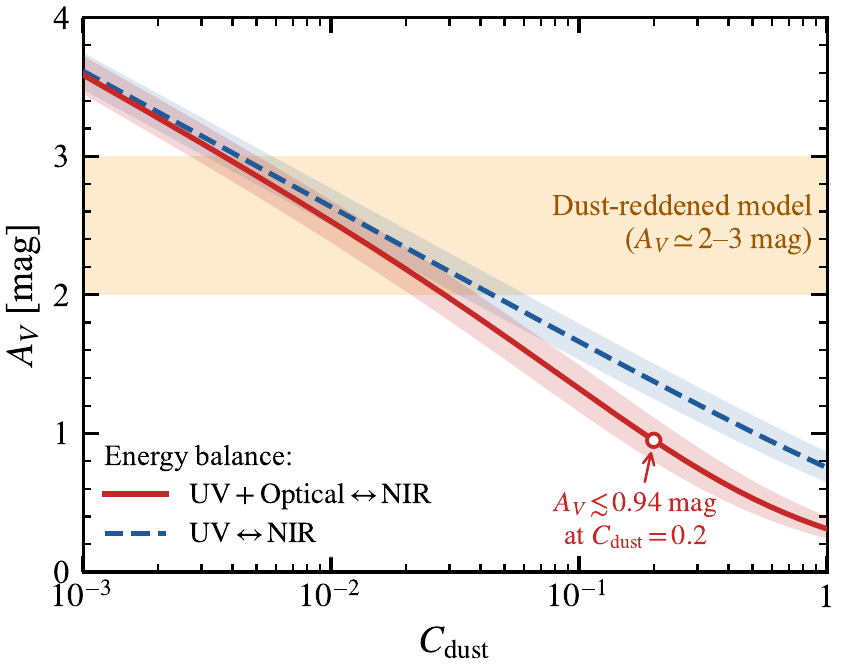}\\
\caption{The relation between dust attenuation and dust covering fraction derived from energy balance. The red solid curve considers the balance between UV+optical emission and NIR emission, while the blue dashed curve only represents the balance between UV and NIR. The red and blue shaded regions are the 1$\sigma$ uncertainties.}
\vspace{5mm}
\label{fig:AvCdust}
\end{figure}

The observed NIR luminosity also places an upper limit on dust extinction through energy conservation between the UV, optical, and NIR bands.
Assuming that the entire NIR component originates from dust reprocessing of the UV and optical radiation, the energy budget requires
\begin{equation}
C_{\rm dust}\left[L_{\rm UV}(10^{0.4A_{\rm UV}}-1)
+L_{\rm opt}(10^{0.4A_V}-1)\right]
\leq L_{\rm NIR},
\end{equation}
where $C_{\rm dust}$ is the dust covering fraction, the luminosities refer to the observed values, and the extinction is assumed to be uniform across the dust-covered solid angle, including our line of sight.
Using the observed luminosity ratios of $L_{\rm UV}:L_{\rm opt}:L_{\rm NIR}=1:11.4:4.8$ and adopting the attenuation law of \citet{Calzetti_2000} ($A_{\rm UV}\simeq 2.55 A_V$ at 1500~\AA), we obtain $A_V\lesssim 0.31$, $0.62$, and $0.94$~mag for $C_{\rm dust}=1.0$, $0.4$, and $0.2$, respectively (Figure \ref{fig:AvCdust}).
Conversely, dust extinction of $A_V\simeq 2$--$3$~mag would require an extremely small covering fraction ($C_{\rm dust}\lesssim 0.004$--$0.03$) to avoid overproducing the observed NIR luminosity.
This energy-budget constraint disfavors dust reddening as the primary origin of the red optical continuum of the \emph{Red Cliff}, unless the obscuring dust has a very small covering fraction.

The NIR energy budget provides an independent test of current models for the optical continuum of LRDs, complementary to the emission-line diagnostics discussed above. We consider three classes of models:

\vspace{2mm}
(1) {\it Black hole star (BH$^*$) models.}
The red optical continuum is naturally explained by thermal emission from the pseudo-photosphere of a dense, dust-free gas envelope \citep{Naidu25_MoMBH1, deGraaff25_Cliff, Kido25_BHEnvelope}.
The NIR excess can be readily accounted for by dust outside the photosphere at $\sim0.1$~pc, reprocessing $\sim40\%$ of the photospheric luminosity without substantially obscuring our line of sight.

(2) {\it Ionized gas cocoon models.}
Similarly, in the model of \citet{Sneppen26_LRDCocoon}, the red optical continuum arises from hydrogen recombination emission in a dense, nearly dust-free gas cocoon.
Dust outside the cocoon can account for the observed NIR excess without violating the energy-budget constraint.

(3) {\it Dust-reddened AGN models.}
In contrast, the unification model of \citet{Madau_Maiolino26} attributes the red optical continuum to dust extinction along high-inclination sightlines.
The typical extinction of $A_V\simeq3$~mag required in this model substantially exceeds our upper limit of $A_V\lesssim0.94$~mag for their fiducial dust covering fraction of $C_{\rm dust}\simeq0.2$.
Such a large extinction would require an extremely small covering fraction ($C_{\rm dust}\lesssim0.004$), which results in a large contrast in the number fraction between dust-obscured and unobscured AGN populations.

\subsection{Comparison to Other LRDs with an NIR Excess}

\cite{Catone2026} recently reported MIRI detections of the LRD A2744-20698 (U20698) at $z=2.41$ that reveal hot dust at $T_d=846\pm26$~K on $\sim0.1$~pc scales.
Although the inferred dust radius is comparable to that of the \emph{Red Cliff}, the two sources differ substantially in their dust-to-optical luminosity ratios: $L_{\rm NIR}/L_{\rm opt}\gtrsim1.2$ for U20698 and $\simeq0.43$ for the \emph{Red Cliff}.
The energy budget of U20698 requires a heating source more luminous than the observed optical continuum.
Thus, \cite{Catone2026} proposed a scenario involving a dust-reddened ($A_V>1.9$~mag) super-Eddington accretion disk seen at high inclination.

Moreover, the two sources show distinct optical spectral properties.
U20698 shows a relatively cool continuum ($T\simeq 3000$~K) without a strong Balmer break, whereas the \emph{Red Cliff} has a warmer continuum ($T_{\rm opt}\simeq4150$~K) and one of the strongest Balmer breaks known.
The latter more closely resembles A2744-49263 reported by \citet{weibel26}, which exhibits a pronounced Balmer break and a similarly low luminosity ratio of $L_{\rm NIR}/L_{\rm opt}\simeq 0.35$.
These differences are consistent with the trend reported by \citet{Barro26} that LRDs exhibiting stronger Balmer breaks have relatively weaker dust emission.
One possible interpretation is that the dense gas responsible for strong Balmer breaks covers a larger solid angle around the central engine, reducing the fraction of the intrinsic AGN radiation that directly illuminates the surrounding dust.
In such systems, dust heating may be dominated by radiation reprocessed by the dense gas rather than direct emission from the accretion disk.

An important caveat is the limited rest-frame wavelength coverage of our MIRI observations.
For the \emph{Red Cliff}, the longest-wavelength band (F2100W) probes rest-frame $\simeq4.5~\mu$m, shortward of the peak of the 590~K blackbody at $\simeq6~\mu$m.
Only $\sim 20\%$ of the inferred $L_{\rm NIR}$ is therefore emitted within the observed wavelength range, whereas the dust emission of U20698 is sampled beyond its peak.
Our observations cannot exclude additional cooler dust components, as found in the local LRD analog the \textit{Egg}, whose IR excess requires dust spanning a wide temperature range ($\sim90$--1000~K; \citealt{Lin26_TheEgg}).
If such components significantly increase the total dust luminosity to $\gtrsim L_{\rm opt}$, dust heating by the observed UV/optical continuum alone would become energetically difficult, and our upper limit on dust extinction would be relaxed.
Observations at longer rest-frame wavelengths are thus essential to establish the total dust energy budget and further distinguish between LRD models \citep{Chen25_DustCrisis}.

\section{Summary} \label{sec:conclusion}
We have presented JWST imaging and spectroscopy of the \textit{Red Cliff}, an LRD at $z_{\rm spec}=3.721$ with detections in 20 NIRCam and four MIRI bands out to rest-frame $4.5\ \mu$m and medium resolution spectroscopy from rest-frame $0.37$ to $1.1\ \mu$m. Our main results are as follows.
\begin{itemize}
    \item The F200W/F150W flux ratio, $f_{\rm \nu,F200W}/f_{\rm \nu,F150W}=5.09\pm0.73$, indicates a strong Balmer break which is beyond the maximum of the stellar population and most of the detected LRDs.
    \item The UV-to-NIR SED is well reproduced by a UV component ($L_{\rm UV}\simeq$\,$6.5\times10^{42}\ {\rm erg\ s^{-1}}$), a $\simeq$\,$4150$~K blackbody for optical continuum, with Balmer absorption from dense gas ($L_{\rm opt}\simeq$\,$7.4\times10^{43}\ {\rm erg\ s^{-1}}$), and another $\simeq$\,$590$~K blackbody component producing the NIR excess ($L_{\rm NIR}\simeq3.2\times10^{43}\ {\rm erg\ s^{-1}}$) which may be emitted by warm dust. The fitted optical component implies a photospheric radius of $\simeq1.9\times10^{16}$~cm if it originates from a dense BH envelope, and the NIR excess is consistent with cooler dust emission on $\sim16$ times larger scales. These luminosities suggest an upper limit of the dust extinction of $A_{\rm V}<0.94$\ mag assuming a dust covering factor $C_{\rm dust}\simeq0.2$.
    \item H$\alpha$ requires intermediate and broad components with FWHMs of approximately $1450$ and $3530$~km~s$^{-1}$, respectively. Broad H$\beta$ has FWHM $\simeq4330$~km~s$^{-1}$, whereas broad \ion{He}{1}~$\lambda10830$ and Pa$\gamma$ have FWHMs near $1700$~km~s$^{-1}$. These differences favor a contribution from line-dependent gas kinematics or emitting regions. The two gratings recover consistent H$\alpha$ profiles and integrated fluxes, with no compelling flux variability over approximately 4.5 months in the source frame.
    \item Local single-epoch calibrations give BH masses of approximately $(3$--$10)\times10^7M_\odot$, and the estimated bolometric luminosity corresponds to a few percent of the Eddington luminosity.    
    \item The broad Balmer emission lines show extreme Balmer decrements of H$\alpha_{\rm b}$/H$\beta_{\rm b}=7.1^{+0.9}_{-0.8}$ and H$\gamma_{\rm b}$/H$\beta_{\rm b}<$\,$0.16$. These ratios cannot be explained by dust reddening. However, they are consistent with the dense gas absorption with $N_{\rm H}\sim10^{24}\ {\rm cm^{-2}}$ and $n_{\rm H}\sim10^{10}\ {\rm cm^{-3}}$.
    \item Saturated H$\alpha$ absorption is redshifted by $\Delta v=36\pm5$~km~s$^{-1}$ and has a covering factor of $C\simeq0.55$ in the model. The inferred $n=2$ hydrogen column density is $N_{\rm H,2}\gtrsim4.0\times10^{14}\ {\rm cm^{-2}}$, which supports dense gas near the central source. A possible blueshifted \ion{He}{1} absorber remains tentative.

\end{itemize}

\begin{acknowledgments}
We greatly thank Eiichi Egami for constructive discussions. 
K.~I. and M.~O. acknowledge support from the National Natural Science Foundation of China (12073003, 12003003, 11721303, 11991052, 11950410493), 
and the China Manned Space Project (CMS-CSST-2021-A04 and CMS-CSST-2021-A06). 
M.~O. acknowledges support from the Japan Society for the Promotion of Science (JSPS) KAKENHI grant No. JP24K22894.
We wish to thank the entire JWST team and the CEERS collaboration for the operation of the telescope and for developing their observing program with a zero-exclusive-access period. This work is based on observations made with the NASA/ESA/CSA James Webb Space Telescope, and these observations are associated with programs 1345, 3567, 3794, and 5718. 

\end{acknowledgments}
\vspace{5mm}
\facilities{JWST, HST}

\software{astropy \citep{2013A&A...558A..33A, Astropy_2018, Astropy_2022}, emcee \citep{Foreman-Mackey13_emcee}, scipy \citep{2020SciPy-NMeth}}

\appendix

\section{Consistency Between Gratings}\label{sec:InstruResDis}

\begin{figure}[]
\centering
\includegraphics[width=160mm]{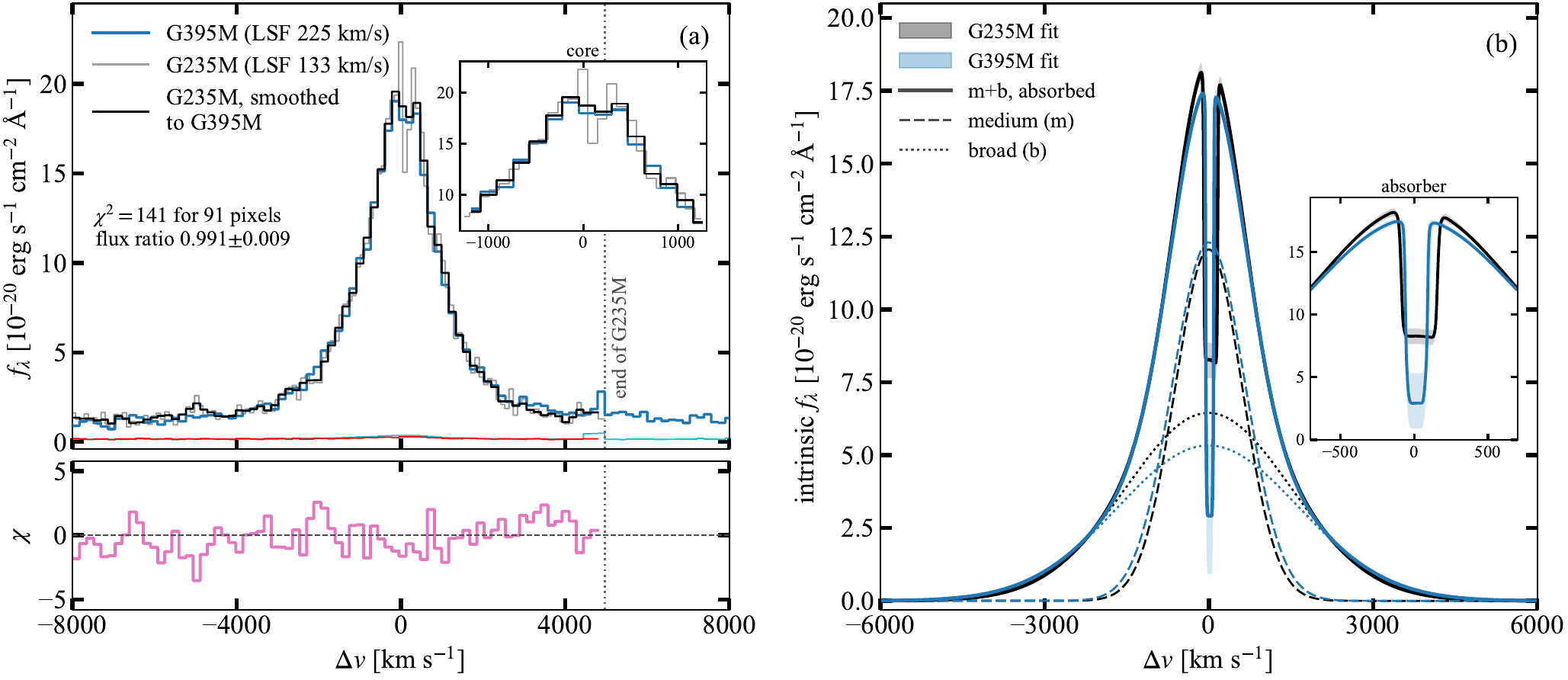}\\
\caption{H$\alpha$ in the two gratings. \textit{Left}: G395M (blue), G235M at its native resolution (gray), and G235M convolved to the G395M resolution and rebinned onto its pixels (black), with the $1\sigma$ uncertainties of G395M (cyan) and of the convolved G235M (red); the inset panel shows the line core, and the dotted line marks the end of G235M. In the panel below, $\chi=(f_{\rm G395M}-f_{\rm G235M,\,convolved})/\sigma$ is shown. \textit{Right}: intrinsic profiles of medium (dashed line) and broad (dotted line) components of the fits to the two gratings. The full profiles after absorption without narrow component are shown in solid and the shaded regions represent $1\sigma$ uncertainties.}
\vspace{5mm}
\label{fig:Ha395}
\end{figure}

The H$\alpha$ emission line is observed with both G235M and G395M, which provides an opportunity to examine how the results depend on the spectral resolution and on the position of the line on the detector. 
The direct comparison is shown in Figure \ref{fig:Ha395}.
At $3.10\ \mu$m, the LSF has FWHM\,$=$\,$133$~km~s$^{-1}$ in G235M and $225$~km~s$^{-1}$ in G395M; in G235M, H$\alpha$ lies $5000$~km~s$^{-1}$ from the red end of the spectrum, whereas in G395M the continuum is covered on both sides.

After convolving and rebinning, the G235M spectrum differs from the G395M spectrum by little more than the noise ($\chi^2=$\,$141$ for $91$ pixels, or $1.5$ per pixel), and the continuum-subtracted H$\alpha$ fluxes agree to about $1\%$ (G395M/G235M ratio $0.991\pm0.009$).
Fitted independently with the same model, the G395M spectrum also requires both medium and broad Gaussian components and the absorption. The intrinsic profiles of the two fits are nearly the same (Figure~\ref{fig:Ha395}, Right), demonstrating a good consistency between different gratings. On the other hand, it also shows that the \textit{Red Cliff} does not have any variability between the two epochs separated by $\Delta t\sim4.5$ months in the source frame.

\section{\ion{He}{1}~$\lambda10830$ Absorption}\label{app:hei}
\begin{figure}[]
\centering
\includegraphics[width=85mm]{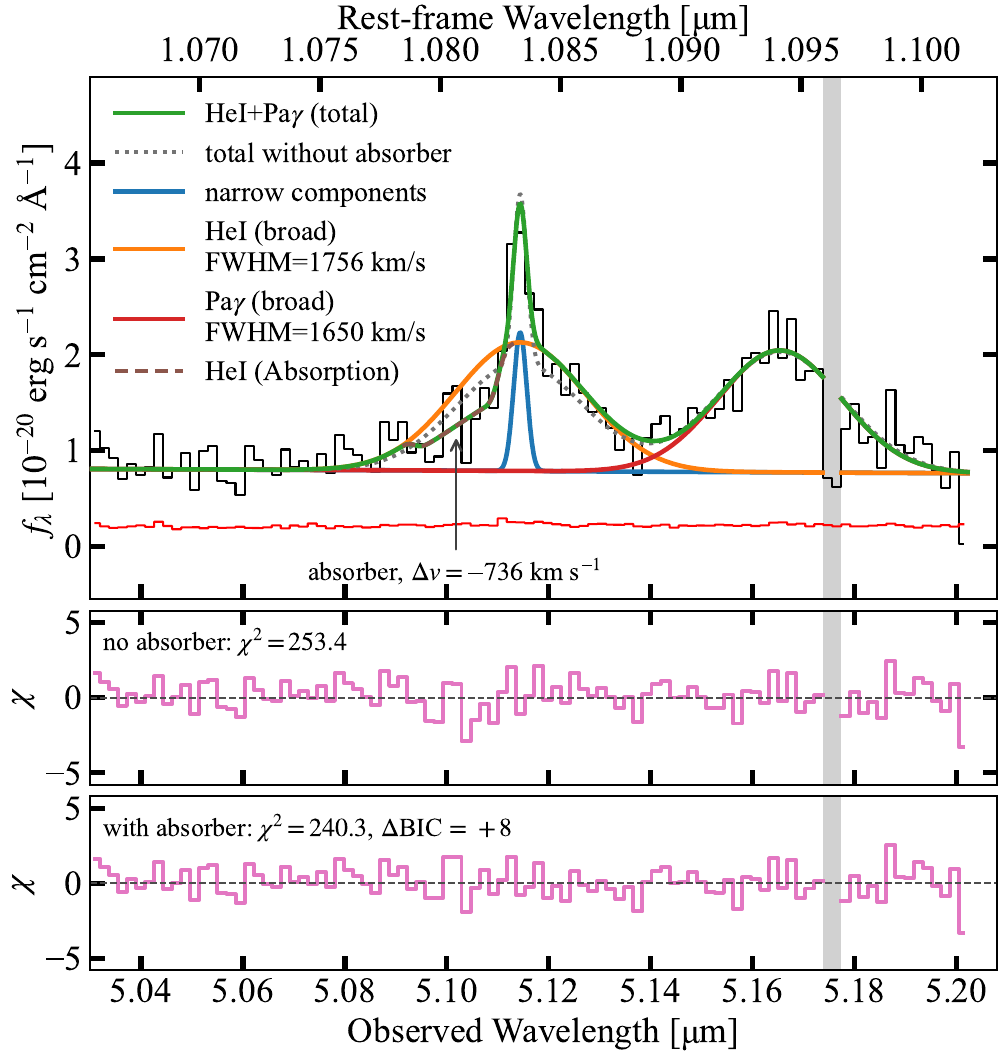}\\
\caption{Same as Figure~\ref{fig:HeIPag}, but with an absorber on the broad \ion{He}{1} component. The \ion{He}{1} absorption is shown in dashed brown and the model without absorption adopted in the main text is represented by dotted gray (Section \ref{sec:HeI}). The two lower panels show the residuals without and with the absorption.}
\label{fig:HeIabs}
\end{figure}

Motivated by the blueshifted \ion{He}{1}~$\lambda10830$ absorbers of other LRDs (Section~\ref{sec:Abs}) and by a tentative absorber in our earlier analysis, we added the absorption described by Equation~(\ref{Equ:abs}) to the broad \ion{He}{1} component of the adopted model (Figure~\ref{fig:HeIabs}).
The absorber then lies at $\Delta v=-736^{+181}_{-438}$~km~s$^{-1}$, with $C=$\,$0.40^{+0.14}_{-0.13}$ and $b=$\,$219^{+152}_{-110}$~km~s$^{-1}$. It compensates for the negative residual at the blue wing of the broad \ion{He}{1} line, and enhances the broad line flux by $17\%$ to cover the positive residual at the red wing. The fit is improved by $\Delta\chi^2=13.1$, but it gains a disfavored $\Delta$BIC\,$=$\,$+8$ for four additional parameters. 
Thus, we regard the absorption as tentative and do not include it in the adopted model. Its interpretation is discussed in Section~\ref{sec:Abs}.

\bibliography{ref}

@ARTICLE{Labbe_2024,
       author = {{Labbe}, Ivo and {Greene}, Jenny E. and {Matthee}, Jorryt and {Treiber}, Helena and {Kokorev}, Vasily and {Miller}, Tim B. and {Kramarenko}, Ivan and {Setton}, David J. and {Ma}, Yilun and {Goulding}, Andy D. and {Bezanson}, Rachel and {Naidu}, Rohan P. and {Williams}, Christina C. and {Atek}, Hakim and {Brammer}, Gabriel and {Cutler}, Sam E. and {Chemerynska}, Iryna and {Cloonan}, Aidan P. and {Dayal}, Pratika and {de Graaff}, Anna and {Fudamoto}, Yoshinobu and {Fujimoto}, Seiji and {Furtak}, Lukas J. and {Glazebrook}, Karl and {Heintz}, Kasper E. and {Leja}, Joel and {Marchesini}, Danilo and {Nanayakkara}, Themiya and {Nelson}, Erica J. and {Oesch}, Pascal A. and {Pan}, Richard and {Price}, Sedona H. and {Shivaei}, Irene and {Sobral}, David and {Suess}, Katherine A. and {van Dokkum}, Pieter and {Wang}, Bingjie and {Weaver}, John R. and {Whitaker}, Katherine E. and {Zitrin}, Adi},
        title = "{An unambiguous AGN and a Balmer break in an Ultraluminous Little Red Dot at z=4.47 from Ultradeep UNCOVER and All the Little Things Spectroscopy}",
      journal = {arXiv e-prints},
         year = 2024,
        month = dec,
          eid = {arXiv:2412.04557},
        pages = {arXiv:2412.04557},
          doi = {10.48550/arXiv.2412.04557},
archivePrefix = {arXiv},
       eprint = {2412.04557},
 primaryClass = {astro-ph.GA},
       adsurl = {https://ui.adsabs.harvard.edu/abs/2024arXiv241204557L}
}

@ARTICLE{WangB_2025,
       author = {{Wang}, Bingjie and {de Graaff}, Anna and {Davies}, Rebecca L. and {Greene}, Jenny E. and {Leja}, Joel and {Brammer}, Gabriel B. and {Goulding}, Andy D. and {Miller}, Tim B. and {Suess}, Katherine A. and {Weibel}, Andrea and {Williams}, Christina C. and {Bezanson}, Rachel and {Boogaard}, Leindert A. and {Cleri}, Nikko J. and {Hirschmann}, Michaela and {Katz}, Harley and {Labb{\'e}}, Ivo and {Maseda}, Michael V. and {Matthee}, Jorryt and {McConachie}, Ian and {Naidu}, Rohan P. and {Oesch}, Pascal A. and {Rix}, Hans-Walter and {Setton}, David J. and {Whitaker}, Katherine E.},
        title = "{RUBIES: JWST/NIRSpec Confirmation of an Infrared-luminous, Broad-line Little Red Dot with an Ionized Outflow}",
      journal = {\apj},
         year = 2025,
        month = may,
       volume = {984},
       number = {2},
          eid = {121},
        pages = {121},
          doi = {10.3847/1538-4357/adc1ca},
archivePrefix = {arXiv},
       eprint = {2403.02304},
 primaryClass = {astro-ph.GA},
       adsurl = {https://ui.adsabs.harvard.edu/abs/2025ApJ...984..121W}
}

@ARTICLE{WangB_2024,
       author = {{Wang}, Bingjie and {Leja}, Joel and {de Graaff}, Anna and {Brammer}, Gabriel B. and {Weibel}, Andrea and {van Dokkum}, Pieter and {Baggen}, Josephine F.~W. and {Suess}, Katherine A. and {Greene}, Jenny E. and {Bezanson}, Rachel and {Cleri}, Nikko J. and {Hirschmann}, Michaela and {Labb{\'e}}, Ivo and {Matthee}, Jorryt and {McConachie}, Ian and {Naidu}, Rohan P. and {Nelson}, Erica and {Oesch}, Pascal A. and {Setton}, David J. and {Williams}, Christina C.},
        title = "{RUBIES: Evolved Stellar Populations with Extended Formation Histories at z {\ensuremath{\sim}} 7{\textendash}8 in Candidate Massive Galaxies Identified with JWST/NIRSpec}",
      journal = {\apjl},
         year = 2024,
        month = jul,
       volume = {969},
       number = {1},
          eid = {L13},
        pages = {L13},
          doi = {10.3847/2041-8213/ad55f7},
archivePrefix = {arXiv},
       eprint = {2405.01473},
 primaryClass = {astro-ph.GA},
       adsurl = {https://ui.adsabs.harvard.edu/abs/2024ApJ...969L..13W}
}

@ARTICLE{Li_LRD_2024,
       author = {{Li}, Zhengrong and {Inayoshi}, Kohei and {Chen}, Kejian and {Ichikawa}, Kohei and {Ho}, Luis C.},
        title = "{Little Red Dots: Rapidly Growing Black Holes Reddened by Extended Dusty Flows}",
      journal = {arXiv e-prints},
         year = 2024,
        month = jul,
          eid = {arXiv:2407.10760},
        pages = {arXiv:2407.10760},
          doi = {10.48550/arXiv.2407.10760},
archivePrefix = {arXiv},
       eprint = {2407.10760},
 primaryClass = {astro-ph.GA},
       adsurl = {https://ui.adsabs.harvard.edu/abs/2024arXiv240710760L}
}

@ARTICLE{Oke_Gunn_1983,
       author = {{Oke}, J.~B. and {Gunn}, J.~E.},
        title = "{Secondary standard stars for absolute spectrophotometry.}",
      journal = {\apj},
         year = 1983,
        month = mar,
       volume = {266},
        pages = {713-717},
          doi = {10.1086/160817},
       adsurl = {https://ui.adsabs.harvard.edu/abs/1983ApJ...266..713O}
}

@ARTICLE{2013A&A...558A..33A,
       author = {{Astropy Collaboration} and {Robitaille}, Thomas P. and
         {Tollerud}, Erik J. and {Greenfield}, Perry and {Droettboom}, Michael and
         {Bray}, Erik and {Aldcroft}, Tom and {Davis}, Matt and
         {Ginsburg}, Adam and {Price-Whelan}, Adrian M. and
         {Kerzendorf}, Wolfgang E. and {Conley}, Alexander and {Crighton}, Neil and
         {Barbary}, Kyle and {Muna}, Demitri and {Ferguson}, Henry and
         {Grollier}, Fr{\'e}d{\'e}ric and {Parikh}, Madhura M. and
         {Nair}, Prasanth H. and {Unther}, Hans M. and {Deil}, Christoph and
         {Woillez}, Julien and {Conseil}, Simon and {Kramer}, Roban and
         {Turner}, James E.~H. and {Singer}, Leo and {Fox}, Ryan and
         {Weaver}, Benjamin A. and {Zabalza}, Victor and {Edwards}, Zachary I. and
         {Azalee Bostroem}, K. and {Burke}, D.~J. and {Casey}, Andrew R. and
         {Crawford}, Steven M. and {Dencheva}, Nadia and {Ely}, Justin and
         {Jenness}, Tim and {Labrie}, Kathleen and {Lim}, Pey Lian and
         {Pierfederici}, Francesco and {Pontzen}, Andrew and {Ptak}, Andy and
         {Refsdal}, Brian and {Servillat}, Mathieu and {Streicher}, Ole},
        title = "{Astropy: A community Python package for astronomy}",
      journal = {\aap},
         year = "2013",
        month = "Oct",
       volume = {558},
          eid = {A33},
        pages = {A33},
          doi = {10.1051/0004-6361/201322068},
archivePrefix = {arXiv},
       eprint = {1307.6212},
 primaryClass = {astro-ph.IM},
       adsurl = {https://ui.adsabs.harvard.edu/abs/2013A&A...558A..33A}
}

@ARTICLE{Kocevski_2023,
       author = {{Kocevski}, Dale D. and {Onoue}, Masafusa and {Inayoshi}, Kohei and {Trump}, Jonathan R. and {Arrabal Haro}, Pablo and {Grazian}, Andrea and {Dickinson}, Mark and {Finkelstein}, Steven L. and {Kartaltepe}, Jeyhan S. and {Hirschmann}, Michaela and {Aird}, James and {Holwerda}, Benne W. and {Fujimoto}, Seiji and {Juneau}, St{\'e}phanie and {Amor{\'\i}n}, Ricardo O. and {Backhaus}, Bren E. and {Bagley}, Micaela B. and {Barro}, Guillermo and {Bell}, Eric F. and {Bisigello}, Laura and {Calabr{\`o}}, Antonello and {Cleri}, Nikko J. and {Cooper}, M.~C. and {Ding}, Xuheng and {Grogin}, Norman A. and {Ho}, Luis C. and {Hutchison}, Taylor A. and {Inoue}, Akio K. and {Jiang}, Linhua and {Jones}, Brenda and {Koekemoer}, Anton M. and {Li}, Wenxiu and {Li}, Zhengrong and {McGrath}, Elizabeth J. and {Molina}, Juan and {Papovich}, Casey and {P{\'e}rez-Gonz{\'a}lez}, Pablo G. and {Pirzkal}, Nor and {Wilkins}, Stephen M. and {Yang}, Guang and {Yung}, L.~Y. Aaron},
        title = "{Hidden Little Monsters: Spectroscopic Identification of Low-mass, Broad-line AGNs at z > 5 with CEERS}",
      journal = {\apjl},
         year = 2023,
        month = sep,
       volume = {954},
       number = {1},
          eid = {L4},
        pages = {L4},
          doi = {10.3847/2041-8213/ace5a0},
archivePrefix = {arXiv},
       eprint = {2302.00012},
 primaryClass = {astro-ph.GA},
       adsurl = {https://ui.adsabs.harvard.edu/abs/2023ApJ...954L...4K}
}

@ARTICLE{Bagley_CEERS_2023,
       author = {{Bagley}, Micaela B. and {Finkelstein}, Steven L. and {Koekemoer}, Anton M. and {Ferguson}, Henry C. and {Arrabal Haro}, Pablo and {Dickinson}, Mark and {Kartaltepe}, Jeyhan S. and {Papovich}, Casey and {P{\'e}rez-Gonz{\'a}lez}, Pablo G. and {Pirzkal}, Nor and {Somerville}, Rachel S. and {Willmer}, Christopher N.~A. and {Yang}, Guang and {Yung}, L.~Y. Aaron and {Fontana}, Adriano and {Grazian}, Andrea and {Grogin}, Norman A. and {Hirschmann}, Michaela and {Kewley}, Lisa J. and {Kirkpatrick}, Allison and {Kocevski}, Dale D. and {Lotz}, Jennifer M. and {Medrano}, Aubrey and {Morales}, Alexa M. and {Pentericci}, Laura and {Ravindranath}, Swara and {Trump}, Jonathan R. and {Wilkins}, Stephen M. and {Calabr{\`o}}, Antonello and {Cooper}, M.~C. and {Costantin}, Luca and {de la Vega}, Alexander and {Hilbert}, Bryan and {Hutchison}, Taylor A. and {Larson}, Rebecca L. and {Lucas}, Ray A. and {McGrath}, Elizabeth J. and {Ryan}, Russell and {Wang}, Xin and {Wuyts}, Stijn},
        title = "{CEERS Epoch 1 NIRCam Imaging: Reduction Methods and Simulations Enabling Early JWST Science Results}",
      journal = {\apjl},
         year = 2023,
        month = mar,
       volume = {946},
       number = {1},
          eid = {L12},
        pages = {L12},
          doi = {10.3847/2041-8213/acbb08},
archivePrefix = {arXiv},
       eprint = {2211.02495},
 primaryClass = {astro-ph.IM},
       adsurl = {https://ui.adsabs.harvard.edu/abs/2023ApJ...946L..12B}
}

@ARTICLE{Greene_2024,
       author = {{Greene}, Jenny E. and {Labbe}, Ivo and {Goulding}, Andy D. and {Furtak}, Lukas J. and {Chemerynska}, Iryna and {Kokorev}, Vasily and {Dayal}, Pratika and {Volonteri}, Marta and {Williams}, Christina C. and {Wang}, Bingjie and {Setton}, David J. and {Burgasser}, Adam J. and {Bezanson}, Rachel and {Atek}, Hakim and {Brammer}, Gabriel and {Cutler}, Sam E. and {Feldmann}, Robert and {Fujimoto}, Seiji and {Glazebrook}, Karl and {de Graaff}, Anna and {Khullar}, Gourav and {Leja}, Joel and {Marchesini}, Danilo and {Maseda}, Michael V. and {Matthee}, Jorryt and {Miller}, Tim B. and {Naidu}, Rohan P. and {Nanayakkara}, Themiya and {Oesch}, Pascal A. and {Pan}, Richard and {Papovich}, Casey and {Price}, Sedona H. and {van Dokkum}, Pieter and {Weaver}, John R. and {Whitaker}, Katherine E. and {Zitrin}, Adi},
        title = "{UNCOVER Spectroscopy Confirms the Surprising Ubiquity of Active Galactic Nuclei in Red Sources at z > 5}",
      journal = {\apj},
         year = 2024,
        month = mar,
       volume = {964},
       number = {1},
          eid = {39},
        pages = {39},
          doi = {10.3847/1538-4357/ad1e5f},
archivePrefix = {arXiv},
       eprint = {2309.05714},
 primaryClass = {astro-ph.GA},
       adsurl = {https://ui.adsabs.harvard.edu/abs/2024ApJ...964...39G}
}

@ARTICLE{Kokorev_2024,
       author = {{Kokorev}, Vasily and {Caputi}, Karina I. and {Greene}, Jenny E. and {Dayal}, Pratika and {Trebitsch}, Maxime and {Cutler}, Sam E. and {Fujimoto}, Seiji and {Labb{\'e}}, Ivo and {Miller}, Tim B. and {Iani}, Edoardo and {Navarro-Carrera}, Rafael and {Rinaldi}, Pierluigi},
        title = "{A Census of Photometrically Selected Little Red Dots at 4 < z < 9 in JWST Blank Fields}",
      journal = {arXiv e-prints},
         year = 2024,
        month = jan,
          eid = {arXiv:2401.09981},
        pages = {arXiv:2401.09981},
          doi = {10.48550/arXiv.2401.09981},
archivePrefix = {arXiv},
       eprint = {2401.09981},
 primaryClass = {astro-ph.GA},
       adsurl = {https://ui.adsabs.harvard.edu/abs/2024arXiv240109981K}
}

@ARTICLE{Matthee_2024,
       author = {{Matthee}, Jorryt and {Naidu}, Rohan P. and {Brammer}, Gabriel and {Chisholm}, John and {Eilers}, Anna-Christina and {Goulding}, Andy and {Greene}, Jenny and {Kashino}, Daichi and {Labbe}, Ivo and {Lilly}, Simon J. and {Mackenzie}, Ruari and {Oesch}, Pascal A. and {Weibel}, Andrea and {Wuyts}, Stijn and {Xiao}, Mengyuan and {Bordoloi}, Rongmon and {Bouwens}, Rychard and {van Dokkum}, Pieter and {Illingworth}, Garth and {Kramarenko}, Ivan and {Maseda}, Michael V. and {Mason}, Charlotte and {Meyer}, Romain A. and {Nelson}, Erica J. and {Reddy}, Naveen A. and {Shivaei}, Irene and {Simcoe}, Robert A. and {Yue}, Minghao},
        title = "{Little Red Dots: An Abundant Population of Faint Active Galactic Nuclei at z {\ensuremath{\sim}} 5 Revealed by the EIGER and FRESCO JWST Surveys}",
      journal = {\apj},
         year = 2024,
        month = mar,
       volume = {963},
       number = {2},
          eid = {129},
        pages = {129},
          doi = {10.3847/1538-4357/ad2345},
       adsurl = {https://ui.adsabs.harvard.edu/abs/2024ApJ...963..129M}
}

@ARTICLE{Loiacono25_BiRD,
  author = {Loiacono, Federica and Gilli, Roberto and Mignoli, Marco
    and Mazzolari, Giovanni and Decarli, Roberto and Brusa, Marcella
    and Calura, Francesco and Chiaberge, Marco and Comastri, Andrea
    and D'Amato, Quirino and Iwasawa, Kazushi and Juod{\v{z}}balis, Ignas
    and Lanzuisi, Giorgio and Maiolino, Roberto and Marchesi, Stefano
    and Norman, Colin and Peca, Alessandro and Prandoni, Isabella
    and Sapori, Matteo and Signorini, Matilde and Tozzi, Paolo
    and Vanzella, Eros and Vignali, Cristian and Vito, Fabio
    and Zamorani, Gianni},
  title = {{A big red dot at cosmic noon}},
  journal = {Astronomy \& Astrophysics},
  year = {2025},
  volume = {703},
  pages = {A36},
  doi = {10.1051/0004-6361/202555946},
  archivePrefix = {arXiv},
  eprint = {2506.12141},
  primaryClass = {astro-ph.GA}
}

@ARTICLE{Calzetti_2000,
       author = {{Calzetti}, Daniela and {Armus}, Lee and {Bohlin}, Ralph C. and {Kinney}, Anne L. and {Koornneef}, Jan and {Storchi-Bergmann}, Thaisa},
        title = "{The Dust Content and Opacity of Actively Star-forming Galaxies}",
      journal = {\apj},
         year = 2000,
        month = apr,
       volume = {533},
       number = {2},
        pages = {682-695},
          doi = {10.1086/308692},
archivePrefix = {arXiv},
       eprint = {astro-ph/9911459},
 primaryClass = {astro-ph},
       adsurl = {https://ui.adsabs.harvard.edu/abs/2000ApJ...533..682C}
}

@ARTICLE{Greene_Ho_2005,
       author = {{Greene}, Jenny E. and {Ho}, Luis C.},
        title = "{Estimating Black Hole Masses in Active Galaxies Using the H{\ensuremath{\alpha}} Emission Line}",
      journal = {\apj},
         year = 2005,
        month = sep,
       volume = {630},
       number = {1},
        pages = {122-129},
          doi = {10.1086/431897},
archivePrefix = {arXiv},
       eprint = {astro-ph/0508335},
 primaryClass = {astro-ph},
       adsurl = {https://ui.adsabs.harvard.edu/abs/2005ApJ...630..122G}
}

@BOOK{Osterbrock_1989,
       author = {{Osterbrock}, Donald E.},
        title = "{Astrophysics of gaseous nebulae and active galactic nuclei}",
         year = 1989,
       adsurl = {https://ui.adsabs.harvard.edu/abs/1989agna.book.....O}
}

@ARTICLE{Inoue_2011,
   author = {{Inoue}, A.~K.},
    title = "{Rest-frame ultraviolet-to-optical spectral characteristics of extremely metal-poor and metal-free galaxies}",
  journal = {\mnras},
archivePrefix = "arXiv",
   eprint = {1102.5150},
 primaryClass = "astro-ph.CO",
     year = 2011,
    month = aug,
   volume = 415,
    pages = {2920-2931},
      doi = {10.1111/j.1365-2966.2011.18906.x},
   adsurl = {http://adsabs.harvard.edu/abs/2011MNRAS.415.2920I}
}

@ARTICLE{Barro_2023,
       author = {{Barro}, Guillermo and {Perez-Gonzalez}, Pablo G. and {Kocevski}, Dale D. and {McGrath}, Elizabeth J. and {Trump}, Jonathan R. and {Simons}, Raymond C. and {Somerville}, Rachel S. and {Yung}, L.~Y. Aaron and {Arrabal Haro}, Pablo and {Bagley}, Michaela B. and {Cleri}, Nikko J. and {Costantin}, Luca and {Davis}, Kelcey and {Dickinson}, Mark and {Finkelstein}, Steve L. and {Giavalisco}, Mauro and {Gomez-Guijarro}, Carlos and {Hathi}, Nimish P. and {Hirschmann}, Michaela and {Akins}, Hollis B. and {Holwerda}, Benne W. and {Huertas-Company}, Marc and {Lucas}, Ray A. and {Papovich}, Casey and {Seille}, Lise-Marie and {Tacchella}, Sandro and {Wilkins}, Stephen M. and {de la Vega}, Alexander and {Yang}, Guang and {Zavala}, Jorge A.},
        title = "{Extremely red galaxies at $z=5-9$ with MIRI and NIRSpec: dusty galaxies or obscured AGNs?}",
      journal = {arXiv e-prints},
         year = 2023,
        month = may,
          eid = {arXiv:2305.14418},
        pages = {arXiv:2305.14418},
          doi = {10.48550/arXiv.2305.14418},
archivePrefix = {arXiv},
       eprint = {2305.14418},
 primaryClass = {astro-ph.GA},
       adsurl = {https://ui.adsabs.harvard.edu/abs/2023arXiv230514418B}
}

@ARTICLE{Ueda_2014,
       author = {{Ueda}, Yoshihiro and {Akiyama}, Masayuki and {Hasinger}, G{\"u}nther and {Miyaji}, Takamitsu and {Watson}, Michael G.},
        title = "{Toward the Standard Population Synthesis Model of the X-Ray Background: Evolution of X-Ray Luminosity and Absorption Functions of Active Galactic Nuclei Including Compton-thick Populations}",
      journal = {\apj},
         year = 2014,
        month = may,
       volume = {786},
       number = {2},
          eid = {104},
        pages = {104},
          doi = {10.1088/0004-637X/786/2/104},
archivePrefix = {arXiv},
       eprint = {1402.1836},
 primaryClass = {astro-ph.CO},
       adsurl = {https://ui.adsabs.harvard.edu/abs/2014ApJ...786..104U}
}

@ARTICLE{Akins_2024LRD,
       author = {{Akins}, Hollis B. and {Casey}, Caitlin M. and {Lambrides}, Erini and {Allen}, Natalie and {Andika}, Irham T. and {Brinch}, Malte and {Champagne}, Jaclyn B. and {Cooper}, Olivia and {Ding}, Xuheng and {Drakos}, Nicole E. and {Faisst}, Andreas and {Finkelstein}, Steven L. and {Franco}, Maximilien and {Fujimoto}, Seiji and {Gentile}, Fabrizio and {Gillman}, Steven and {Gozaliasl}, Ghassem and {Harish}, Santosh and {Hayward}, Christopher C. and {Hirschmann}, Michaela and {Ilbert}, Olivier and {Kartaltepe}, Jeyhan S. and {Kocevski}, Dale D. and {Koekemoer}, Anton M. and {Kokorev}, Vasily and {Liu}, Daizhong and {Long}, Arianna S. and {McCracken}, Henry Joy and {McKinney}, Jed and {Onoue}, Masafusa and {Paquereau}, Louise and {Renzini}, Alvio and {Rhodes}, Jason and {Robertson}, Brant E. and {Shuntov}, Marko and {Silverman}, John D. and {Tanaka}, Takumi S. and {Toft}, Sune and {Trakhtenbrot}, Benny and {Valentino}, Francesco and {Zavala}, Jorge},
        title = "{COSMOS-Web: The over-abundance and physical nature of ``little red dots''--Implications for early galaxy and SMBH assembly}",
      journal = {arXiv e-prints},
         year = 2024,
        month = jun,
          eid = {arXiv:2406.10341},
        pages = {arXiv:2406.10341},
          doi = {10.48550/arXiv.2406.10341},
archivePrefix = {arXiv},
       eprint = {2406.10341},
 primaryClass = {astro-ph.GA},
       adsurl = {https://ui.adsabs.harvard.edu/abs/2024arXiv240610341A}
}

@ARTICLE{Taylor_24_BLAGN,
       author = {{Taylor}, Anthony J. and {Finkelstein}, Steven L. and {Kocevski}, Dale D. and {Jeon}, Junehyoung and {Bromm}, Volker and {Amorin}, Ricardo O. and {Arrabal Haro}, Pablo and {Backhaus}, Bren E. and {Bagley}, Micaela B. and {Ba{\~n}ados}, Eduardo and {Bhatawdekar}, Rachana and {Brooks}, Madisyn and {Calabro}, Antonello and {Chavez Ortiz}, Oscar A. and {Cheng}, Yingjie and {Cleri}, Nikko J. and {Cole}, Justin W. and {Davis}, Kelcey and {Dickinson}, Mark and {Donnan}, Callum and {Dunlop}, James S. and {Ellis}, Richard S. and {Fernandez}, Vital and {Fontana}, Adriano and {Fujimoto}, Seiji and {Giavalisco}, Mauro and {Grazian}, Andrea and {Guo}, Jingsong and {Hathi}, Nimish P. and {Holwerda}, Benne W. and {Hirschmann}, Michaela and {Inayoshi}, Kohei and {Kartaltepe}, Jeyhan S. and {Khusanova}, Yana and {Koekemoer}, Anton M. and {Kokorev}, Vasily and {Larson}, Rebecca L. and {Leung}, Gene C.~K. and {Lucas}, Ray A. and {McLeod}, Derek J. and {Napolitano}, Lorenzo and {Onoue}, Masafusa and {Pacucci}, Fabio and {Papovich}, Casey and {P{\'e}rez-Gonz{\'a}lez}, Pablo G. and {Pirzkal}, Nor and {Somerville}, Rachel S. and {Trump}, Jonathan R. and {Wilkins}, Stephen M. and {Yung}, L.~Y. Aaron and {Zhang}, Haowen},
        title = "{Broad-Line AGN at $3.5<z<6$: The Black Hole Mass Function and a Connection with Little Red Dots}",
      journal = {arXiv e-prints},
         year = 2024,
        month = sep,
          eid = {arXiv:2409.06772},
        pages = {arXiv:2409.06772},
          doi = {10.48550/arXiv.2409.06772},
archivePrefix = {arXiv},
       eprint = {2409.06772},
 primaryClass = {astro-ph.GA},
       adsurl = {https://ui.adsabs.harvard.edu/abs/2024arXiv240906772T}
}

@ARTICLE{Astropy_2018,
       author = {{Astropy Collaboration} and {Price-Whelan}, A.~M. and {Sip{\H{o}}cz}, B.~M. and {G{\"u}nther}, H.~M. and {Lim}, P.~L. and {Crawford}, S.~M. and {Conseil}, S. and {Shupe}, D.~L. and {Craig}, M.~W. and {Dencheva}, N. and {Ginsburg}, A. and {VanderPlas}, J.~T. and {Bradley}, L.~D. and {P{\'e}rez-Su{\'a}rez}, D. and {de Val-Borro}, M. and {Aldcroft}, T.~L. and {Cruz}, K.~L. and {Robitaille}, T.~P. and {Tollerud}, E.~J. and {Ardelean}, C. and {Babej}, T. and {Bach}, Y.~P. and {Bachetti}, M. and {Bakanov}, A.~V. and {Bamford}, S.~P. and {Barentsen}, G. and {Barmby}, P. and {Baumbach}, A. and {Berry}, K.~L. and {Biscani}, F. and {Boquien}, M. and {Bostroem}, K.~A. and {Bouma}, L.~G. and {Brammer}, G.~B. and {Bray}, E.~M. and {Breytenbach}, H. and {Buddelmeijer}, H. and {Burke}, D.~J. and {Calderone}, G. and {Cano Rodr{\'\i}guez}, J.~L. and {Cara}, M. and {Cardoso}, J.~V.~M. and {Cheedella}, S. and {Copin}, Y. and {Corrales}, L. and {Crichton}, D. and {D'Avella}, D. and {Deil}, C. and {Depagne}, {\'E}. and {Dietrich}, J.~P. and {Donath}, A. and {Droettboom}, M. and {Earl}, N. and {Erben}, T. and {Fabbro}, S. and {Ferreira}, L.~A. and {Finethy}, T. and {Fox}, R.~T. and {Garrison}, L.~H. and {Gibbons}, S.~L.~J. and {Goldstein}, D.~A. and {Gommers}, R. and {Greco}, J.~P. and {Greenfield}, P. and {Groener}, A.~M. and {Grollier}, F. and {Hagen}, A. and {Hirst}, P. and {Homeier}, D. and {Horton}, A.~J. and {Hosseinzadeh}, G. and {Hu}, L. and {Hunkeler}, J.~S. and {Ivezi{\'c}}, {\v{Z}}. and {Jain}, A. and {Jenness}, T. and {Kanarek}, G. and {Kendrew}, S. and {Kern}, N.~S. and {Kerzendorf}, W.~E. and {Khvalko}, A. and {King}, J. and {Kirkby}, D. and {Kulkarni}, A.~M. and {Kumar}, A. and {Lee}, A. and {Lenz}, D. and {Littlefair}, S.~P. and {Ma}, Z. and {Macleod}, D.~M. and {Mastropietro}, M. and {McCully}, C. and {Montagnac}, S. and {Morris}, B.~M. and {Mueller}, M. and {Mumford}, S.~J. and {Muna}, D. and {Murphy}, N.~A. and {Nelson}, S. and {Nguyen}, G.~H. and {Ninan}, J.~P. and {N{\"o}the}, M. and {Ogaz}, S. and {Oh}, S. and {Parejko}, J.~K. and {Parley}, N. and {Pascual}, S. and {Patil}, R. and {Patil}, A.~A. and {Plunkett}, A.~L. and {Prochaska}, J.~X. and {Rastogi}, T. and {Reddy Janga}, V. and {Sabater}, J. and {Sakurikar}, P. and {Seifert}, M. and {Sherbert}, L.~E. and {Sherwood-Taylor}, H. and {Shih}, A.~Y. and {Sick}, J. and {Silbiger}, M.~T. and {Singanamalla}, S. and {Singer}, L.~P. and {Sladen}, P.~H. and {Sooley}, K.~A. and {Sornarajah}, S. and {Streicher}, O. and {Teuben}, P. and {Thomas}, S.~W. and {Tremblay}, G.~R. and {Turner}, J.~E.~H. and {Terr{\'o}n}, V. and {van Kerkwijk}, M.~H. and {de la Vega}, A. and {Watkins}, L.~L. and {Weaver}, B.~A. and {Whitmore}, J.~B. and {Woillez}, J. and {Zabalza}, V. and {Astropy Contributors}},
        title = "{The Astropy Project: Building an Open-science Project and Status of the v2.0 Core Package}",
      journal = {\aj},
         year = 2018,
        month = sep,
       volume = {156},
       number = {3},
          eid = {123},
        pages = {123},
          doi = {10.3847/1538-3881/aabc4f},
archivePrefix = {arXiv},
       eprint = {1801.02634},
 primaryClass = {astro-ph.IM},
       adsurl = {https://ui.adsabs.harvard.edu/abs/2018AJ....156..123A}
}

@ARTICLE{Astropy_2022,
       author = {{Astropy Collaboration} and {Price-Whelan}, Adrian M. and {Lim}, Pey Lian and {Earl}, Nicholas and {Starkman}, Nathaniel and {Bradley}, Larry and {Shupe}, David L. and {Patil}, Aarya A. and {Corrales}, Lia and {Brasseur}, C.~E. and {N{\"o}the}, Maximilian and {Donath}, Axel and {Tollerud}, Erik and {Morris}, Brett M. and {Ginsburg}, Adam and {Vaher}, Eero and {Weaver}, Benjamin A. and {Tocknell}, James and {Jamieson}, William and {van Kerkwijk}, Marten H. and {Robitaille}, Thomas P. and {Merry}, Bruce and {Bachetti}, Matteo and {G{\"u}nther}, H. Moritz and {Aldcroft}, Thomas L. and {Alvarado-Montes}, Jaime A. and {Archibald}, Anne M. and {B{\'o}di}, Attila and {Bapat}, Shreyas and {Barentsen}, Geert and {Baz{\'a}n}, Juanjo and {Biswas}, Manish and {Boquien}, M{\'e}d{\'e}ric and {Burke}, D.~J. and {Cara}, Daria and {Cara}, Mihai and {Conroy}, Kyle E. and {Conseil}, Simon and {Craig}, Matthew W. and {Cross}, Robert M. and {Cruz}, Kelle L. and {D'Eugenio}, Francesco and {Dencheva}, Nadia and {Devillepoix}, Hadrien A.~R. and {Dietrich}, J{\"o}rg P. and {Eigenbrot}, Arthur Davis and {Erben}, Thomas and {Ferreira}, Leonardo and {Foreman-Mackey}, Daniel and {Fox}, Ryan and {Freij}, Nabil and {Garg}, Suyog and {Geda}, Robel and {Glattly}, Lauren and {Gondhalekar}, Yash and {Gordon}, Karl D. and {Grant}, David and {Greenfield}, Perry and {Groener}, Austen M. and {Guest}, Steve and {Gurovich}, Sebastian and {Handberg}, Rasmus and {Hart}, Akeem and {Hatfield-Dodds}, Zac and {Homeier}, Derek and {Hosseinzadeh}, Griffin and {Jenness}, Tim and {Jones}, Craig K. and {Joseph}, Prajwel and {Kalmbach}, J. Bryce and {Karamehmetoglu}, Emir and {Ka{\l}uszy{\'n}ski}, Miko{\l}aj and {Kelley}, Michael S.~P. and {Kern}, Nicholas and {Kerzendorf}, Wolfgang E. and {Koch}, Eric W. and {Kulumani}, Shankar and {Lee}, Antony and {Ly}, Chun and {Ma}, Zhiyuan and {MacBride}, Conor and {Maljaars}, Jakob M. and {Muna}, Demitri and {Murphy}, N.~A. and {Norman}, Henrik and {O'Steen}, Richard and {Oman}, Kyle A. and {Pacifici}, Camilla and {Pascual}, Sergio and {Pascual-Granado}, J. and {Patil}, Rohit R. and {Perren}, Gabriel I. and {Pickering}, Timothy E. and {Rastogi}, Tanuj and {Roulston}, Benjamin R. and {Ryan}, Daniel F. and {Rykoff}, Eli S. and {Sabater}, Jose and {Sakurikar}, Parikshit and {Salgado}, Jes{\'u}s and {Sanghi}, Aniket and {Saunders}, Nicholas and {Savchenko}, Volodymyr and {Schwardt}, Ludwig and {Seifert-Eckert}, Michael and {Shih}, Albert Y. and {Jain}, Anany Shrey and {Shukla}, Gyanendra and {Sick}, Jonathan and {Simpson}, Chris and {Singanamalla}, Sudheesh and {Singer}, Leo P. and {Singhal}, Jaladh and {Sinha}, Manodeep and {Sip{\H{o}}cz}, Brigitta M. and {Spitler}, Lee R. and {Stansby}, David and {Streicher}, Ole and {{\v{S}}umak}, Jani and {Swinbank}, John D. and {Taranu}, Dan S. and {Tewary}, Nikita and {Tremblay}, Grant R. and {de Val-Borro}, Miguel and {Van Kooten}, Samuel J. and {Vasovi{\'c}}, Zlatan and {Verma}, Shresth and {de Miranda Cardoso}, Jos{\'e} Vin{\'\i}cius and {Williams}, Peter K.~G. and {Wilson}, Tom J. and {Winkel}, Benjamin and {Wood-Vasey}, W.~M. and {Xue}, Rui and {Yoachim}, Peter and {Zhang}, Chen and {Zonca}, Andrea and {Astropy Project Contributors}},
        title = "{The Astropy Project: Sustaining and Growing a Community-oriented Open-source Project and the Latest Major Release (v5.0) of the Core Package}",
      journal = {\apj},
         year = 2022,
        month = aug,
       volume = {935},
       number = {2},
          eid = {167},
        pages = {167},
          doi = {10.3847/1538-4357/ac7c74},
archivePrefix = {arXiv},
       eprint = {2206.14220},
 primaryClass = {astro-ph.IM},
       adsurl = {https://ui.adsabs.harvard.edu/abs/2022ApJ...935..167A}
}

@ARTICLE{McGrath_CEERSGalfit,
       author = {{McGrath}, Elizabeth J. and {Finkelstein}, Steven L. and {Barro}, Guillermo and {Pandya}, Viraj and {Ferguson}, Henry C. and {Kartaltepe}, Jeyhan S. and {Kocevski}, Dale D. and {Amor{\'\i}n}, Ricardo O. and {Backhaus}, Bren E. and {Buitrago}, Fernando and {Calabr{\`o}}, Antonello and {Cheng}, Yingjie and {Costantin}, Luca and {Cox}, Isa G. and {Davis}, Kelcey and {Gandolfi}, Giovanni and {Guo}, Yuchen and {Hathi}, Nimish P. and {Hirschmann}, Michaela and {Holwerda}, Benne W. and {Huertas-Company}, Marc and {Koekemoer}, Anton M. and {Lucas}, Ray A. and {Mobasher}, Bahram and {Pacucci}, Fabio and {Papovich}, Casey and {P{\'e}rez-Gonz{\'a}lez}, Pablo G. and {Trump}, Jonathan R. and {Yung}, L.~Y. Aaron and {Arrabal Haro}, Pablo and {Bagley}, Micaela B. and {Dickinson}, Mark and {Fontana}, Adriano and {Grazian}, Andrea and {Grogin}, Norman A. and {Kewley}, Lisa J. and {Kirkpatrick}, Allison and {Lotz}, Jennifer M. and {Pentericci}, Laura and {Pirzkal}, Nor and {Ravindranath}, Swara and {Somerville}, Rachel S. and {Wilkins}, Stephen M. and {Yang}, Guang and {Seill{\'e}}, Lise-Marie and {Wang}, Xin},
        title = "{A Morphology Catalog of Galaxies in CEERS: Evolution in the Size and Color Gradients of Galaxies Since Cosmic Dawn}",
      journal = {\apjl},
         year = 2026,
        month = mar,
       volume = {999},
       number = {1},
          eid = {L6},
        pages = {L6},
          doi = {10.3847/2041-8213/ae3da2},
archivePrefix = {arXiv},
       eprint = {2602.22306},
 primaryClass = {astro-ph.GA},
       adsurl = {https://ui.adsabs.harvard.edu/abs/2026ApJ...999L...6M}
}

@ARTICLE{Ito2025_Deepdive,
       author = {{Ito}, K. and {Valentino}, F. and {Brammer}, G. and {Hamadouche}, M.~L. and {Whitaker}, K.~E. and {Kokorev}, V. and {Zhu}, P. and {Kakimoto}, T. and {Wu}, P.-F. and {Antwi-Danso}, J. and {Baker}, W.~M. and {Ceverino}, D. and {Faisst}, A.~L. and {Farcy}, M. and {Fujimoto}, S. and {Gallazzi}, A. and {Gillman}, S. and {Gottumukkala}, R. and {Heintz}, K.~E. and {Hirschmann}, M. and {Jespersen}, C.~K. and {Kubo}, M. and {Lee}, M. and {Magdis}, G. and {Onodera}, M. and {Shimakawa}, R. and {Tanaka}, M. and {Toft}, S. and {Weaver}, J. R},
        title = "{DeepDive: A deep dive into the physics of the first massive quiescent galaxies in the Universe}",
      journal = {arXiv e-prints},
         year = 2025,
        month = jun,
          eid = {arXiv:2506.22642},
        pages = {arXiv:2506.22642},
          doi = {10.48550/arXiv.2506.22642},
archivePrefix = {arXiv},
       eprint = {2506.22642},
 primaryClass = {astro-ph.GA},
       adsurl = {https://ui.adsabs.harvard.edu/abs/2025arXiv250622642I}
}

@ARTICLE{deGraaff25_Cliff,
       author = {{de Graaff}, Anna and {Rix}, Hans-Walter and {Naidu}, Rohan P. and {Labb{\'e}}, Ivo and {Wang}, Bingjie and {Leja}, Joel and {Matthee}, Jorryt and {Katz}, Harley and {Greene}, Jenny E. and {Hviding}, Raphael E. and {Baggen}, Josephine and {Bezanson}, Rachel and {Boogaard}, Leindert A. and {Brammer}, Gabriel and {Dayal}, Pratika and {van Dokkum}, Pieter and {Goulding}, Andy D. and {Hirschmann}, Michaela and {Maseda}, Michael V. and {McConachie}, Ian and {Miller}, Tim B. and {Nelson}, Erica and {Oesch}, Pascal A. and {Setton}, David J. and {Shivaei}, Irene and {Weibel}, Andrea and {Whitaker}, Katherine E. and {Williams}, Christina C.},
        title = "{A remarkable ruby: Absorption in dense gas, rather than evolved stars, drives the extreme Balmer break of a little red dot at z = 3.5}",
      journal = {\aap},
         year = 2025,
        month = sep,
       volume = {701},
          eid = {A168},
        pages = {A168},
          doi = {10.1051/0004-6361/202554681},
archivePrefix = {arXiv},
       eprint = {2503.16600},
 primaryClass = {astro-ph.GA},
       adsurl = {https://ui.adsabs.harvard.edu/abs/2025A&A...701A.168D}
}

@ARTICLE{Naidu25_MoMBH1,
       author = {{Naidu}, Rohan P. and {Matthee}, Jorryt and {Katz}, Harley and {de Graaff}, Anna and {Oesch}, Pascal and {Smith}, Aaron and {Greene}, Jenny E. and {Brammer}, Gabriel and {Weibel}, Andrea and {Hviding}, Raphael and {Chisholm}, John and {Labb\textbackslash'e}, Ivo and {Simcoe}, Robert A. and {Witten}, Callum and {Atek}, Hakim and {Baggen}, Josephine F.~W. and {Belli}, Sirio and {Bezanson}, Rachel and {Boogaard}, Leindert A. and {Bose}, Sownak and {Covelo-Paz}, Alba and {Dayal}, Pratika and {Fudamoto}, Yoshinobu and {Furtak}, Lukas J. and {Giovinazzo}, Emma and {Goulding}, Andy and {Gronke}, Max and {Heintz}, Kasper E. and {Hirschmann}, Michaela and {Illingworth}, Garth and {Inoue}, Akio K. and {Johnson}, Benjamin D. and {Leja}, Joel and {Leonova}, Ecaterina and {McConachie}, Ian and {Maseda}, Michael V. and {Natarajan}, Priyamvada and {Nelson}, Erica and {Setton}, David J. and {Shivaei}, Irene and {Sobral}, David and {Stefanon}, Mauro and {Tacchella}, Sandro and {Toft}, Sune and {Torralba}, Alberto and {van Dokkum}, Pieter and {van der Wel}, Arjen and {Volonteri}, Marta and {Walter}, Fabian and {Wang}, Bingjie and {Watson}, Darach},
        title = "{A ``Black Hole Star'' Reveals the Remarkable Gas-Enshrouded Hearts of the Little Red Dots}",
      journal = {arXiv e-prints},
         year = 2025,
        month = mar,
          eid = {arXiv:2503.16596},
        pages = {arXiv:2503.16596},
          doi = {10.48550/arXiv.2503.16596},
archivePrefix = {arXiv},
       eprint = {2503.16596},
 primaryClass = {astro-ph.GA},
       adsurl = {https://ui.adsabs.harvard.edu/abs/2025arXiv250316596N}
}

@ARTICLE{YanZu26_BBBDBA,
       author = {{Yan}, Zu and {Inayoshi}, Kohei and {Chen}, Kejian and {Guo}, Jingsong},
        title = "{Balmer Transition Signatures from Gas-enshrouded, Dust-poor Active Galactic Nuclei}",
      journal = {\apj},
         year = 2026,
        month = may,
       volume = {1002},
       number = {2},
          eid = {159},
        pages = {159},
          doi = {10.3847/1538-4357/ae5dbd},
archivePrefix = {arXiv},
       eprint = {2512.11050},
 primaryClass = {astro-ph.GA},
       adsurl = {https://ui.adsabs.harvard.edu/abs/2026ApJ..1002..159Y}
}

@ARTICLE{Nikopoulos25,
       author = {{Nikopoulos}, G.~P. and {Watson}, D. and {Sneppen}, A. and {Rusakov}, V. and {Heintz}, K.~E. and {Witstok}, J. and {Brammer}, G.},
        title = "{Evidence of violation of Case B recombination in Little Red Dots}",
      journal = {arXiv e-prints},
         year = 2025,
        month = oct,
          eid = {arXiv:2510.06362},
        pages = {arXiv:2510.06362},
          doi = {10.48550/arXiv.2510.06362},
archivePrefix = {arXiv},
       eprint = {2510.06362},
 primaryClass = {astro-ph.GA},
       adsurl = {https://ui.adsabs.harvard.edu/abs/2025arXiv251006362N}
}

@ARTICLE{Inayoshi25_absorption,
       author = {{Inayoshi}, Kohei and {Maiolino}, Roberto},
        title = "{Extremely Dense Gas around Little Red Dots and High-redshift Active Galactic Nuclei: A Nonstellar Origin of the Balmer Break and Absorption Features}",
      journal = {\apjl},
         year = 2025,
        month = feb,
       volume = {980},
       number = {2},
          eid = {L27},
        pages = {L27},
          doi = {10.3847/2041-8213/adaebd},
archivePrefix = {arXiv},
       eprint = {2409.07805},
 primaryClass = {astro-ph.GA},
       adsurl = {https://ui.adsabs.harvard.edu/abs/2025ApJ...980L..27I}
}

@ARTICLE{Kocevski25_LRDsurvey,
       author = {{Kocevski}, Dale D. and {Finkelstein}, Steven L. and {Barro}, Guillermo and {Taylor}, Anthony J. and {Calabr{\`o}}, Antonello and {Laloux}, Brivael and {Buchner}, Johannes and {Trump}, Jonathan R. and {Leung}, Gene C.~K. and {Yang}, Guang and {Dickinson}, Mark and {P{\'e}rez-Gonz{\'a}lez}, Pablo G. and {Pacucci}, Fabio and {Inayoshi}, Kohei and {Somerville}, Rachel S. and {McGrath}, Elizabeth J. and {Akins}, Hollis B. and {Bagley}, Micaela B. and {Bowler}, Rebecca A.~A. and {Bisigello}, Laura and {Carnall}, Adam and {Casey}, Caitlin M. and {Cheng}, Yingjie and {Cleri}, Nikko J. and {Costantin}, Luca and {Cullen}, Fergus and {Davis}, Kelcey and {Donnan}, Callum T. and {Dunlop}, James S. and {Ellis}, Richard S. and {Ferguson}, Henry C. and {Fujimoto}, Seiji and {Fontana}, Adriano and {Giavalisco}, Mauro and {Grazian}, Andrea and {Grogin}, Norman A. and {Hathi}, Nimish P. and {Hirschmann}, Michaela and {Huertas-Company}, Marc and {Holwerda}, Benne W. and {Illingworth}, Garth and {Juneau}, St{\'e}phanie and {Kartaltepe}, Jeyhan S. and {Koekemoer}, Anton M. and {Li}, Wenxiu and {Lucas}, Ray A. and {Magee}, Dan and {Mason}, Charlotte and {McLeod}, Derek J. and {McLure}, Ross J. and {Napolitano}, Lorenzo and {Papovich}, Casey and {Pirzkal}, Nor and {Rodighiero}, Giulia and {Santini}, Paola and {Wilkins}, Stephen M. and {Yung}, L.~Y. Aaron},
        title = "{The Rise of Faint, Red Active Galactic Nuclei at z > 4: A Sample of Little Red Dots in the JWST Extragalactic Legacy Fields}",
      journal = {\apj},
         year = 2025,
        month = jun,
       volume = {986},
       number = {2},
          eid = {126},
        pages = {126},
          doi = {10.3847/1538-4357/adbc7d},
archivePrefix = {arXiv},
       eprint = {2404.03576},
 primaryClass = {astro-ph.GA},
       adsurl = {https://ui.adsabs.harvard.edu/abs/2025ApJ...986..126K}
}

@ARTICLE{Torralba26_PANBH1,
       author = {{Torralba}, Alberto and {Matthee}, Jorryt and {Weibel}, Andrea and {Naidu}, Rohan P. and {Ma}, Yilun and {Cloonan}, Aidan P. and {Desai}, Aayush and {de Graaff}, Anna and {Greene}, Jenny E. and {Jespersen}, Christian Kragh and {Kramarenko}, Ivan G. and {Mascia}, Sara and {Oesch}, Pascal A. and {Sun}, Wendy Q. and {Williams}, Christina C.},
        title = "{A Black Hole Star at Cosmic Noon: Extreme Balmer break, photospheric continuum, and broad absorption by thick winds in a Little Red Dot at z=1.7}",
      journal = {arXiv e-prints},
         year = 2026,
        month = mar,
          eid = {arXiv:2603.28335},
        pages = {arXiv:2603.28335},
          doi = {10.48550/arXiv.2603.28335},
archivePrefix = {arXiv},
       eprint = {2603.28335},
 primaryClass = {astro-ph.GA},
       adsurl = {https://ui.adsabs.harvard.edu/abs/2026arXiv260328335T}
}

@ARTICLE{Foreman-Mackey13_emcee,
       author = {{Foreman-Mackey}, Daniel and {Hogg}, David W. and {Lang}, Dustin and {Goodman}, Jonathan},
        title = "{emcee: The MCMC Hammer}",
      journal = {\pasp},
         year = 2013,
        month = mar,
       volume = {125},
       number = {925},
        pages = {306},
          doi = {10.1086/670067},
archivePrefix = {arXiv},
       eprint = {1202.3665},
 primaryClass = {astro-ph.IM},
       adsurl = {https://ui.adsabs.harvard.edu/abs/2013PASP..125..306F}
}

@ARTICLE{Inayoshi_Shangguan_26,
       author = {{Inayoshi}, Kohei and {Shangguan}, Jinyi and {Chen}, Xian and {Ho}, Luis C. and {Haiman}, Zolt{\'a}n},
        title = "{The Emergence of Little Red Dots from Binary Massive Black Holes}",
      journal = {\apj},
         year = 2026,
        month = may,
       volume = {1002},
       number = {1},
          eid = {25},
        pages = {25},
          doi = {10.3847/1538-4357/ae548d},
archivePrefix = {arXiv},
       eprint = {2505.05322},
 primaryClass = {astro-ph.HE},
       adsurl = {https://ui.adsabs.harvard.edu/abs/2026ApJ..1002...25I}
}

@ARTICLE{Taylor25_CAPERSLRDz9,
       author = {{Taylor}, Anthony J. and {Kokorev}, Vasily and {Kocevski}, Dale D. and {Akins}, Hollis B. and {Cullen}, Fergus and {Dickinson}, Mark and {Finkelstein}, Steven L. and {Arrabal Haro}, Pablo and {Bromm}, Volker and {Giavalisco}, Mauro and {Inayoshi}, Kohei and {Juneau}, St{\'e}phanie and {Leung}, Gene C.~K. and {P{\'e}rez-Gonz{\'a}lez}, Pablo G. and {Somerville}, Rachel S. and {Trump}, Jonathan R. and {Amor{\'\i}n}, Ricardo O. and {Barro}, Guillermo and {Burgarella}, Denis and {Brooks}, Madisyn and {Carnall}, Adam C. and {Casey}, Caitlin M. and {Cheng}, Yingjie and {Chisholm}, John and {Chworowsky}, Katherine and {Davis}, Kelcey and {Donnan}, Callum T. and {Dunlop}, James S. and {Ellis}, Richard S. and {Fern{\'a}ndez}, Vital and {Fujimoto}, Seiji and {Grogin}, Norman A. and {Gupta}, Ansh R. and {Hathi}, Nimish P. and {Jung}, Intae and {Hirschmann}, Michaela and {Kartaltepe}, Jeyhan S. and {Koekemoer}, Anton M. and {Larson}, Rebecca L. and {Leung}, Ho-Hin and {Llerena}, Mario and {Lucas}, Ray A. and {McLeod}, Derek J. and {McLure}, Ross and {Napolitano}, Lorenzo and {Papovich}, Casey and {Stanton}, Thomas M. and {Tripodi}, Roberta and {Wang}, Xin and {Wilkins}, Stephen M. and {Yung}, L.~Y. Aaron and {Zavala}, Jorge A.},
        title = "{CAPERS-LRD-z9: A Gas-enshrouded Little Red Dot Hosting a Broad-line Active Galactic Nucleus at z = 9.288}",
      journal = {\apjl},
         year = 2025,
        month = aug,
       volume = {989},
       number = {1},
          eid = {L7},
        pages = {L7},
          doi = {10.3847/2041-8213/ade789},
archivePrefix = {arXiv},
       eprint = {2505.04609},
 primaryClass = {astro-ph.GA},
       adsurl = {https://ui.adsabs.harvard.edu/abs/2025ApJ...989L...7T}
}

@ARTICLE{Lin26_TheEgg,
       author = {{Lin}, Xiaojing and {Fan}, Xiaohui and {Cai}, Zheng and {Bian}, Fuyan and {Liu}, Hanpu and {Sun}, Fengwu and {Ma}, Yilun and {Greene}, Jenny E. and {Strauss}, Michael A. and {Green}, Richard and {Lyu}, Jianwei and {Champagne}, Jaclyn B. and {Goulding}, Andy D. and {Inayoshi}, Kohei and {Jin}, Xiangyu and {Leung}, Gene C.~K. and {Li}, Mingyu and {Liu}, Weizhe and {Liu}, Yichen and {Mao}, Junjie and {Pudoka}, Maria Anne and {Tee}, Wei Leong and {Wang}, Ben and {Wang}, Feige and {Wu}, Yunjing and {Yang}, Jinyi and {Zhang}, Haowen and {Zhu}, Yongda},
        title = "{The Discovery of Little Red Dots in the Local Universe: Signatures of Cool Gas Envelopes}",
      journal = {\apj},
         year = 2026,
        month = feb,
       volume = {997},
       number = {2},
          eid = {364},
        pages = {364},
          doi = {10.3847/1538-4357/ae2bdf},
archivePrefix = {arXiv},
       eprint = {2507.10659},
 primaryClass = {astro-ph.GA},
       adsurl = {https://ui.adsabs.harvard.edu/abs/2026ApJ...997..364L}
}

@ARTICLE{Setton25_ALMA,
       author = {{Setton}, David J. and {Greene}, Jenny E. and {Spilker}, Justin S. and {Williams}, Christina C. and {Labb{\'e}}, Ivo and {Ma}, Yilun and {Wang}, Bingjie and {Whitaker}, Katherine E. and {Leja}, Joel and {de Graaff}, Anna and {Alberts}, Stacey and {Bezanson}, Rachel and {Boogaard}, Leindert A. and {Brammer}, Gabriel and {Cutler}, Sam E. and {Cleri}, Nikko J. and {Cooper}, Olivia R. and {Dayal}, Pratika and {Fujimoto}, Seiji and {Furtak}, Lukas J. and {Goulding}, Andy D. and {Hirschmann}, Michaela and {Kokorev}, Vasily and {Maseda}, Michael V. and {McConachie}, Ian and {Matthee}, Jorryt and {Miller}, Tim B. and {Naidu}, Rohan P. and {Oesch}, Pascal A. and {Pan}, Richard and {Price}, Sedona H. and {Suess}, Katherine A. and {Weaver}, John R. and {Xiao}, Mengyuan and {Zhang}, Yunchong and {Zitrin}, Adi},
        title = "{A Confirmed Deficit of Hot and Cold Dust Emission in the Most Luminous Little Red Dots}",
      journal = {\apjl},
         year = 2025,
        month = sep,
       volume = {991},
       number = {1},
          eid = {L10},
        pages = {L10},
          doi = {10.3847/2041-8213/ade78b},
archivePrefix = {arXiv},
       eprint = {2503.02059},
 primaryClass = {astro-ph.GA},
       adsurl = {https://ui.adsabs.harvard.edu/abs/2025ApJ...991L..10S}
}

@ARTICLE{Furtak25_QSO1,
       author = {{Furtak}, Lukas J. and {Secunda}, Amy R. and {Greene}, Jenny E. and {Zitrin}, Adi and {Labb{\'e}}, Ivo and {Golubchik}, Miriam and {Bezanson}, Rachel and {Kokorev}, Vasily and {Atek}, Hakim and {Brammer}, Gabriel B. and {Chemerynska}, Iryna and {Cutler}, Sam E. and {Dayal}, Pratika and {Feldmann}, Robert and {Fujimoto}, Seiji and {Glazebrook}, Karl and {Leja}, Joel and {Ma}, Yilun and {Matthee}, Jorryt and {Naidu}, Rohan P. and {Nelson}, Erica J. and {Oesch}, Pascal A. and {Pan}, Richard and {Price}, Sedona H. and {Suess}, Katherine A. and {Wang}, Bingjie and {Weaver}, John R. and {Whitaker}, Katherine E.},
        title = "{Investigating photometric and spectroscopic variability in the multiply imaged little red dot A2744-QSO1}",
      journal = {\aap},
         year = 2025,
        month = jun,
       volume = {698},
          eid = {A227},
        pages = {A227},
          doi = {10.1051/0004-6361/202554110},
archivePrefix = {arXiv},
       eprint = {2502.07875},
 primaryClass = {astro-ph.GA},
       adsurl = {https://ui.adsabs.harvard.edu/abs/2025A&A...698A.227F}
}

@ARTICLE{Chen25_DustCrisis,
       author = {{Chen}, Kejian and {Li}, Zhengrong and {Inayoshi}, Kohei and {Ho}, Luis C.},
        title = "{Dust Budget Crisis in Little Red Dots}",
      journal = {\apjl},
         year = 2025,
        month = dec,
       volume = {994},
       number = {2},
          eid = {L42},
        pages = {L42},
          doi = {10.3847/2041-8213/ae1955},
archivePrefix = {arXiv},
       eprint = {2505.22600},
 primaryClass = {astro-ph.GA},
       adsurl = {https://ui.adsabs.harvard.edu/abs/2025ApJ...994L..42C}
}

@ARTICLE{Kokorev24_LRDQuenching,
       author = {{Kokorev}, Vasily and {Chisholm}, John and {Endsley}, Ryan and {Finkelstein}, Steven L. and {Greene}, Jenny E. and {Akins}, Hollis B. and {Bromm}, Volker and {Casey}, Caitlin M. and {Fujimoto}, Seiji and {Labb{\'e}}, Ivo and {Larson}, Rebecca L.},
        title = "{Silencing the Giant: Evidence of Active Galactic Nucleus Feedback and Quenching in a Little Red Dot at z = 4.13}",
      journal = {\apj},
         year = 2024,
        month = nov,
       volume = {975},
       number = {2},
          eid = {178},
        pages = {178},
          doi = {10.3847/1538-4357/ad7d03},
archivePrefix = {arXiv},
       eprint = {2407.20320},
 primaryClass = {astro-ph.GA},
       adsurl = {https://ui.adsabs.harvard.edu/abs/2024ApJ...975..178K}
}

@ARTICLE{Greene26_BolCorr,
       author = {{Greene}, Jenny E. and {Setton}, David J. and {Furtak}, Lukas J. and {Naidu}, Rohan P. and {Volonteri}, Marta and {Dayal}, Pratika and {Labbe}, Ivo and {van Dokkum}, Pieter and {Bezanson}, Rachel and {Brammer}, Gabriel and {Cutler}, Sam E. and {Glazebrook}, Karl and {de Graaff}, Anna and {Hirschmann}, Michaela and {Hviding}, Raphael E. and {Kokorev}, Vasily and {Leja}, Joel and {Liu}, Hanpu and {Ma}, Yilun and {Matthee}, Jorryt and {Nanayakkara}, Themiya and {Oesch}, Pascal A. and {Pan}, Richard and {Price}, Sedona H. and {Spilker}, Justin S. and {Wang}, Bingjie and {Weaver}, John R. and {Whitaker}, Katherine E. and {Williams}, Christina C. and {Zitrin}, Adi},
        title = "{What You See Is What You Get: Empirically Measured Bolometric Luminosities of Little Red Dots}",
      journal = {\apj},
         year = 2026,
        month = jan,
       volume = {996},
       number = {2},
          eid = {129},
        pages = {129},
          doi = {10.3847/1538-4357/ae1836},
archivePrefix = {arXiv},
       eprint = {2509.05434},
 primaryClass = {astro-ph.GA},
       adsurl = {https://ui.adsabs.harvard.edu/abs/2026ApJ...996..129G}
}

@ARTICLE{Kocevski26_Skyfire,
       author = {{Kocevski}, Dale D. and {Taylor}, Anthony J. and {Onoue}, Masafusa and {Inayoshi}, Kohei and {Finkelstein}, Steven L. and {Barro}, Guillermo and {Guo}, Jingsong and {Arrabal Haro}, Pablo and {Trump}, Jonathan R. and {Larson}, Rebecca L. and et al.},
        title = "{Skyfire: A Spectroscopic Census of Little Red Dots and Broad-Line AGN in the CEERS Field}",
      journal = {arXiv e-prints},
         year = 2026,
          eid = {arXiv:2609.00112},
        pages = {arXiv:2609.00112},
archivePrefix = {arXiv},
       eprint = {2609.00112},
       adsurl = {https://ui.adsabs.harvard.edu/abs/2026arXiv260900112K}
}

@ARTICLE{Jakobsen22_NIRSpec,
       author = {{Jakobsen}, P. and {Ferruit}, P. and {Alves de Oliveira}, C. and others},
        title = "{The Near-Infrared Spectrograph (NIRSpec) on the James Webb Space Telescope. I. Overview of the instrument and its capabilities}",
      journal = {\aap},
         year = 2022,
       volume = {661},
          eid = {A80},
        pages = {A80},
          doi = {10.1051/0004-6361/202142663},
       eprint = {2202.03305},
}

@ARTICLE{deGraaff24_IonGasKin,
       author = {{de Graaff}, Anna and {Rix}, Hans-Walter and {Carniani}, Stefano and {Suess}, Katherine A. and {Charlot}, St{\'e}phane and {Curtis-Lake}, Emma and {Arribas}, Santiago and {Baker}, William M. and {Boyett}, Kristan and {Bunker}, Andrew J. and {Cameron}, Alex J. and {Chevallard}, Jacopo and {Curti}, Mirko and {Eisenstein}, Daniel J. and {Franx}, Marijn and {Hainline}, Kevin and {Hausen}, Ryan and {Ji}, Zhiyuan and {Johnson}, Benjamin D. and {Jones}, Gareth C. and {Maiolino}, Roberto and {Maseda}, Michael V. and {Nelson}, Erica and {Parlanti}, Eleonora and {Rawle}, Tim and {Robertson}, Brant and {Tacchella}, Sandro and {{\"U}bler}, Hannah and {Williams}, Christina C. and {Willmer}, Christopher N.~A. and {Willott}, Chris},
        title = "{Ionised gas kinematics and dynamical masses of z {\ensuremath{\gtrsim}} 6 galaxies from JADES/NIRSpec high-resolution spectroscopy}",
      journal = {\aap},
         year = 2024,
        month = apr,
       volume = {684},
          eid = {A87},
        pages = {A87},
          doi = {10.1051/0004-6361/202347755},
archivePrefix = {arXiv},
       eprint = {2308.09742},
 primaryClass = {astro-ph.GA},
       adsurl = {https://ui.adsabs.harvard.edu/abs/2024A&A...684A..87D}
}

@ARTICLE{Shajib25_NIRSpecR,
       author = {{Shajib}, Anowar J. and {Treu}, Tommaso and {Melo}, Alejandra and {Roberts-Borsani}, Guido and {Knabel}, Shawn and {Cappellari}, Michele and {Frieman}, Joshua A.},
        title = "{An accurate measurement of the spectral resolution of the JWST Near Infrared Spectrograph}",
      journal = {\aap},
         year = 2025,
        month = oct,
       volume = {702},
          eid = {L12},
        pages = {L12},
          doi = {10.1051/0004-6361/202556281},
archivePrefix = {arXiv},
       eprint = {2507.03746},
 primaryClass = {astro-ph.IM},
       adsurl = {https://ui.adsabs.harvard.edu/abs/2025A&A...702L..12S}
}

@ARTICLE{Rusakov26_LRDCocoons,
       author = {{Rusakov}, V. and {Watson}, D. and {Nikopoulos}, G.~P. and {Brammer}, G. and {Gottumukkala}, R. and {Harvey}, T. and {Heintz}, K.~E. and {Damgaard}, R. and {Sim}, S.~A. and {Sneppen}, A. and {Vijayan}, A.~P. and {Adams}, N. and {Austin}, D. and {Conselice}, C.~J. and {Goolsby}, C.~M. and {Toft}, S. and {Witstok}, J.},
        title = "{Little red dots as young supermassive black holes in dense ionized cocoons}",
      journal = {\nat},
         year = 2026,
        month = jan,
       volume = {649},
       number = {8097},
        pages = {574-579},
          doi = {10.1038/s41586-025-09900-4},
archivePrefix = {arXiv},
       eprint = {2503.16595},
 primaryClass = {astro-ph.GA},
       adsurl = {https://ui.adsabs.harvard.edu/abs/2026Natur.649..574R}
}

@ARTICLE{Landt08_AGNNIR,
       author = {{Landt}, Hermine and {Bentz}, Misty C. and {Ward}, Martin J. and {Elvis}, Martin and {Peterson}, Bradley M. and {Korista}, Kirk T. and {Karovska}, Margarita},
        title = "{The Near-Infrared Broad Emission Line Region of Active Galactic Nuclei. I. The Observations}",
      journal = {\apjs},
         year = 2008,
        month = feb,
       volume = {174},
       number = {2},
        pages = {282-312},
          doi = {10.1086/522373},
archivePrefix = {arXiv},
       eprint = {0708.1083},
 primaryClass = {astro-ph},
       adsurl = {https://ui.adsabs.harvard.edu/abs/2008ApJS..174..282L}
}

@ARTICLE{Bentz13_BLR,
       author = {{Bentz}, Misty C. and {Denney}, Kelly D. and {Grier}, Catherine J. and {Barth}, Aaron J. and {Peterson}, Bradley M. and {Vestergaard}, Marianne and {Bennert}, Vardha N. and {Canalizo}, Gabriela and {De Rosa}, Gisella and {Filippenko}, Alexei V. and {Gates}, Elinor L. and {Greene}, Jenny E. and {Li}, Weidong and {Malkan}, Matthew A. and {Pogge}, Richard W. and {Stern}, Daniel and {Treu}, Tommaso and {Woo}, Jong-Hak},
        title = "{The Low-luminosity End of the Radius-Luminosity Relationship for Active Galactic Nuclei}",
      journal = {\apj},
         year = 2013,
        month = apr,
       volume = {767},
       number = {2},
          eid = {149},
        pages = {149},
          doi = {10.1088/0004-637X/767/2/149},
archivePrefix = {arXiv},
       eprint = {1303.1742},
 primaryClass = {astro-ph.CO},
       adsurl = {https://ui.adsabs.harvard.edu/abs/2013ApJ...767..149B}
}

@ARTICLE{Landt13_BHMassNIR,
       author = {{Landt}, Hermine and {Ward}, Martin J. and {Peterson}, Bradley M. and {Bentz}, Misty C. and {Elvis}, Martin and {Korista}, Kirk T. and {Karovska}, Margarita},
        title = "{A near-infrared relationship for estimating black hole masses in active galactic nuclei}",
      journal = {\mnras},
         year = 2013,
        month = jun,
       volume = {432},
       number = {1},
        pages = {113-126},
          doi = {10.1093/mnras/stt421},
archivePrefix = {arXiv},
       eprint = {1303.1923},
 primaryClass = {astro-ph.CO},
       adsurl = {https://ui.adsabs.harvard.edu/abs/2013MNRAS.432..113L}
}

@ARTICLE{Pacucci24_SuperEdd,
       author = {{Pacucci}, Fabio and {Narayan}, Ramesh},
        title = "{Mildly Super-Eddington Accretion onto Slowly Spinning Black Holes Explains the X-Ray Weakness of the Little Red Dots}",
      journal = {\apj},
         year = 2024,
        month = nov,
       volume = {976},
       number = {1},
          eid = {96},
        pages = {96},
          doi = {10.3847/1538-4357/ad84f7},
archivePrefix = {arXiv},
       eprint = {2407.15915},
 primaryClass = {astro-ph.HE},
       adsurl = {https://ui.adsabs.harvard.edu/abs/2024ApJ...976...96P}
}

@BOOK{Draine11_ISMBook,
       author = {{Draine}, Bruce T.},
        title = "{Physics of the Interstellar and Intergalactic Medium}",
         year = 2011,
       adsurl = {https://ui.adsabs.harvard.edu/abs/2011piim.book.....D}
}

@ARTICLE{Reines13_DwarfGalaxyAGN,
       author = {{Reines}, Amy E. and {Greene}, Jenny E. and {Geha}, Marla},
        title = "{Dwarf Galaxies with Optical Signatures of Active Massive Black Holes}",
      journal = {\apj},
         year = 2013,
        month = oct,
       volume = {775},
       number = {2},
          eid = {116},
        pages = {116},
          doi = {10.1088/0004-637X/775/2/116},
archivePrefix = {arXiv},
       eprint = {1308.0328},
 primaryClass = {astro-ph.CO},
       adsurl = {https://ui.adsabs.harvard.edu/abs/2013ApJ...775..116R}
}

@ARTICLE{Jones25_LRDBH,
       author = {{Jones}, Brenda L. and {Kocevski}, Dale D. and {Pacucci}, Fabio and {Taylor}, Anthony J. and {Finkelstein}, Steven L. and {Buchner}, Johannes and {Trump}, Jonathan R. and {Somerville}, Rachel S. and {Hirschmann}, Michaela and {Yung}, L.~Y. Aaron and {Barro}, Guillermo and {Bell}, Eric F. and {Bisigello}, Laura and {Calabro}, Antonello and {Cleri}, Nikko J. and {Dekel}, Avishai and {Dickinson}, Mark and {Gandolfi}, Giovanni and {Giavalisco}, Mauro and {Grogin}, Norman A. and {Inayoshi}, Kohei and {Kartaltepe}, Jeyhan S. and {Koekemoer}, Anton M. and {Napolitano}, Lorenzo and {Onoue}, Masafusa and {Ravindranath}, Swara and {Rodighiero}, Giulia and {Wilkins}, Stephen M.},
        title = "{The $M_{\rm BH}-M_{*}$ Relationship at $3<z<7$: Big Black Holes in Little Red Dots}",
      journal = {arXiv e-prints},
         year = 2025,
        month = oct,
          eid = {arXiv:2510.07376},
        pages = {arXiv:2510.07376},
          doi = {10.48550/arXiv.2510.07376},
archivePrefix = {arXiv},
       eprint = {2510.07376},
 primaryClass = {astro-ph.GA},
       adsurl = {https://ui.adsabs.harvard.edu/abs/2025arXiv251007376J}
}

@ARTICLE{Inayoshi_Ichikawa_2024,
       author = {{Inayoshi}, Kohei and {Ichikawa}, Kohei},
        title = "{Birth of Rapidly Spinning, Overmassive Black Holes in the Early Universe}",
      journal = {\apjl},
         year = 2024,
        month = oct,
       volume = {973},
       number = {2},
          eid = {L49},
        pages = {L49},
          doi = {10.3847/2041-8213/ad74e2},
archivePrefix = {arXiv},
       eprint = {2402.14706},
 primaryClass = {astro-ph.GA},
       adsurl = {https://ui.adsabs.harvard.edu/abs/2024ApJ...973L..49I}
}

@ARTICLE{Shangguan26,
       author = {{Shangguan}, Jinyi and {Chen}, Chang-Hao and {Ho}, Luis C. and {Liao}, Jiwei and {Liu}, Yanqing and {Wu}, Chengzhou and {Li}, Ruancun and {Inayoshi}, Kohei and {Jiang}, Linhua},
        title = "{The Extreme Rarity and Physical Properties of Low-redshift AGNs with Balmer Absorption}",
      journal = {arXiv e-prints},
         year = 2026,
        month = jun,
          eid = {arXiv:2606.04712},
        pages = {arXiv:2606.04712},
          doi = {10.48550/arXiv.2606.04712},
archivePrefix = {arXiv},
       eprint = {2606.04712},
 primaryClass = {astro-ph.GA},
       adsurl = {https://ui.adsabs.harvard.edu/abs/2026arXiv260604712S}
}

@ARTICLE{Setton25_LRDTurnOver,
       author = {{Setton}, David J. and {Greene}, Jenny E. and {de Graaff}, Anna and {Ma}, Yilun and {Leja}, Joel and {Matthee}, Jorryt and {Bezanson}, Rachel and {Boogaard}, Leindert A. and {Cleri}, Nikko J. and {Katz}, Harley and et al.},
        title = "{Little Red Dots at an Inflection Point: Ubiquitous V-shaped Turnover Consistently Occurs at the Balmer Limit}",
      journal = {\apj},
         year = 2025,
        month = dec,
       volume = {995},
       number = {1},
          eid = {118},
        pages = {118},
          doi = {10.3847/1538-4357/ae1500},
archivePrefix = {arXiv},
       eprint = {2411.03424},
 primaryClass = {astro-ph.GA},
       adsurl = {https://ui.adsabs.harvard.edu/abs/2025ApJ...995..118S}
}

@ARTICLE{Joudzbalis24_RosettaStone,
       author = {{Juod{\v{z}}balis}, Ignas and {Ji}, Xihan and {Maiolino}, Roberto and {D'Eugenio}, Francesco and {Scholtz}, Jan and {Risaliti}, Guido and {Fabian}, Andrew C. and {Mazzolari}, Giovanni and {Gilli}, Roberto and {Prandoni}, Isabella and et al.},
        title = "{JADES - the Rosetta stone of JWST-discovered AGN: deciphering the intriguing nature of early AGN}",
      journal = {\mnras},
         year = 2024,
        month = nov,
       volume = {535},
       number = {1},
        pages = {853-873},
          doi = {10.1093/mnras/stae2367},
archivePrefix = {arXiv},
       eprint = {2407.08643},
 primaryClass = {astro-ph.GA},
       adsurl = {https://ui.adsabs.harvard.edu/abs/2024MNRAS.535..853J}
}

@ARTICLE{Kido25_BHEnvelope,
       author = {{Kido}, Daisaburo and {Ioka}, Kunihito and {Hotokezaka}, Kenta and {Inayoshi}, Kohei and {Irwin}, Christopher M.},
        title = "{Black hole envelopes in Little Red Dots}",
      journal = {\mnras},
         year = 2025,
        month = dec,
       volume = {544},
       number = {4},
        pages = {3407-3416},
          doi = {10.1093/mnras/staf1898},
archivePrefix = {arXiv},
       eprint = {2505.06965},
 primaryClass = {astro-ph.HE},
       adsurl = {https://ui.adsabs.harvard.edu/abs/2025MNRAS.544.3407K}
}

@ARTICLE{Sneppen26_LRDCocoon,
       author = {{Sneppen}, A. and {Watson}, D. and {Matthews}, J.~H. and {Nikopoulos}, G. and {Allen}, N. and {Brammer}, G. and {Damgaard}, R. and {Heintz}, K.~E. and {Knigge}, C. and {Long}, K.~S. and et al.},
        title = "{Inside the cocoon: a comprehensive explanation of the spectra of Little Red Dots}",
      journal = {arXiv e-prints},
         year = 2026,
        month = jan,
          eid = {arXiv:2601.18864},
        pages = {arXiv:2601.18864},
          doi = {10.48550/arXiv.2601.18864},
archivePrefix = {arXiv},
       eprint = {2601.18864},
 primaryClass = {astro-ph.GA},
       adsurl = {https://ui.adsabs.harvard.edu/abs/2026arXiv260118864S}
}

@ARTICLE{Inayoshi26_LRDSpecUni,
       author = {{Inayoshi}, Kohei and {Murase}, Kohta and {Kashiyama}, Kazumi},
        title = "{Spectral Uniformity of Little Red Dots: A Natural Outcome of Coevolving Seed Black Holes and Nascent Starbursts}",
      journal = {\apj},
         year = 2026,
        month = mar,
       volume = {1000},
       number = {1},
          eid = {90},
        pages = {90},
          doi = {10.3847/1538-4357/ae42ce},
archivePrefix = {arXiv},
       eprint = {2509.19422},
 primaryClass = {astro-ph.GA},
       adsurl = {https://ui.adsabs.harvard.edu/abs/2026ApJ..1000...90I}
}

@ARTICLE{Casey24_DustinLRD,
       author = {{Casey}, Caitlin M. and {Akins}, Hollis B. and {Kokorev}, Vasily and {McKinney}, Jed and {Cooper}, Olivia R. and {Long}, Arianna S. and {Franco}, Maximilien and {Manning}, Sinclaire M.},
        title = "{Dust in Little Red Dots}",
      journal = {\apjl},
         year = 2024,
        month = nov,
       volume = {975},
       number = {1},
          eid = {L4},
        pages = {L4},
          doi = {10.3847/2041-8213/ad7ba7},
archivePrefix = {arXiv},
       eprint = {2407.05094},
 primaryClass = {astro-ph.GA},
       adsurl = {https://ui.adsabs.harvard.edu/abs/2024ApJ...975L...4C}
}

@article{weibel26,
	title = {Black {Hole} {Stars} {Across} the {Universe}: {Identifying} {Central} {Engine} {Dominated} {Little} {Red} {Dots} at \$z{\textbackslash}sim1.5-9.5\$},
	shorttitle = {Black {Hole} {Stars} {Across} the {Universe}},
	url = {https://ui.adsabs.harvard.edu/abs/2026arXiv260617271W/abstract},
	doi = {10.48550/arXiv.2606.17271},
	language = {en},
	urldate = {2026-09-12},
	journal = {arXiv e-prints},
	author = {Weibel, Andrea and Naidu, Rohan P. and Oesch, Pascal A. and de Graaff, Anna and Hviding, Raphael E. and Liu, Zhaoran and Matthee, Jorryt and Williams, Christina C. and Brammer, Gabriel and Covelo Paz, Alba and Greene, Jenny E. and Jespersen, Christian Kragh and Ji, Zhiyuan and Maseda, Michael V. and Setton, David J. and Sun, Wendy Q. and Torralba, Alberto and Witten, Callum and Xiao, Mengyuan},
	month = jun,
	year = {2026},
	pages = {arXiv:2606.17271},
}

@ARTICLE{Madau_Maiolino26,
       author = {{Madau}, Piero and {Maiolino}, Roberto},
        title = "{Little red dots as obscured little blue dots: A super-Eddington unification model}",
      journal = {\aap},
         year = 2026,
        month = oct,
       volume = {714},
          eid = {A276},
        pages = {A276},
          doi = {10.1051/0004-6361/202659606},
archivePrefix = {arXiv},
       eprint = {2602.22386},
 primaryClass = {astro-ph.GA},
       adsurl = {https://scixplorer.org/abs/2026A&A...714A.276M}
}

@ARTICLE{Barro26,
       author = {{Barro}, Guillermo and {P{\'e}rez-Gonz{\'a}lez}, Pablo G. and {Kocevski}, Dale D. and {McGrath}, Elizabeth J. and {Leung}, Gene C.~K. and {Cullen}, Fergus and {Dunlop}, James S. and {Ellis}, Richard S. and {Finkelstein}, Steven L. and {Grogin}, Norman A. and et al.},
        title = "{A Comprehensive Photometric Selection of ``Little Red Dots'' in MIRI Fields: An Infrared-Bright Little Red Dot at z = 3.1386 with Warm Dust Emission}",
      journal = {\apj},
         year = 2026,
        month = jan,
       volume = {997},
       number = {1},
          eid = {48},
        pages = {48},
          doi = {10.3847/1538-4357/ae0704},
archivePrefix = {arXiv},
       eprint = {2412.01887},
 primaryClass = {astro-ph.GA},
       adsurl = {https://scixplorer.org/abs/2026ApJ...997...48B}
}

@ARTICLE{Backhaus25,
       author = {{Backhaus}, Bren E. and {Kirkpatrick}, Allison and {Yang}, Guang and {Troiani}, Gregory and {Hamblin}, Kurt and {Kartaltepe}, Jeyhan S. and {Kocevski}, Dale D. and {Koekemoer}, Anton M. and {Lambrides}, Erini and {Papovich}, Casey and et al.},
        title = "{MEGA Mass Assembly with JWST: The MIRI EGS Galaxy and Active Galactic Nucleus Survey}",
      journal = {\aj},
         year = 2025,
        month = dec,
       volume = {170},
       number = {6},
          eid = {300},
        pages = {300},
          doi = {10.3847/1538-3881/ae0cc4},
archivePrefix = {arXiv},
       eprint = {2503.19078},
 primaryClass = {astro-ph.GA},
       adsurl = {https://scixplorer.org/abs/2025AJ....170..300B}
}

@misc{Catone2026,
      title={Hot-dust obscuration after all: MIRI reveals the nature of the Little Red Dot A2744-20698 at Cosmic Noon}, 
      author={Michele Catone and Pierluigi Rinaldi and Edoardo Iani and Roberto Maiolino and Piero Madau and Stefano Carniani and Giulia Rodighiero and Cristina Ramos Almeida and Lukas J. Furtak and Anthony J. Taylor and Steven L. Finkelstein and John Chisholm and Pablo G. Perez-Gonzalez and Stacey Alberts and Javier Alvarez-Marquez and Guillermo Barro and Karina I. Caputi and Saksham Chandna and Luis Colina and Alejandro Crespo Gomez and Ivan Delvecchio and Francesco D'Eugenio and Simona Gallerani and Kevin Hainline and Xihan Ji and Ignas Juodzbalis and Sarah Kendrew and Dale D. Kocevski and Mingyu Li and Federica Loiacono and Goran Ostlin and Fabio Pacucci and Roberta Tripodi and Cristian Vignali},
      year={2026},
      eprint={2612.05800},
      archivePrefix={arXiv},
      primaryClass={astro-ph.GA},
      url={https://arxiv.org/abs/2612.05800}, 
}

@ARTICLE{InayoshiHo26,
       author = {{Inayoshi}, Kohei and {Ho}, Luis C.},
        title = "{A critical evaluation of the physical nature of the little red dots}",
      journal = {Nature Astronomy},
         year = 2026,
        month = sep,
       volume = {10},
       number = {9},
        pages = {1261-1272},
          doi = {10.1038/s41550-026-02934-2},
archivePrefix = {arXiv},
       eprint = {2512.03130},
 primaryClass = {astro-ph.GA},
       adsurl = {https://scixplorer.org/abs/2026NatAs..10.1261I}
}

@ARTICLE{Maiolino25_Xray,
       author = {{Maiolino}, Roberto and {Risaliti}, Guido and {Signorini}, Matilde and {Trefoloni}, Bartolomeo and {Juod{\v{z}}balis}, Ignas and {Scholtz}, Jan and {{\"U}bler}, Hannah and {D'Eugenio}, Francesco and {Carniani}, Stefano and {Fabian}, Andy and et al.},
        title = "{JWST meets Chandra: a large population of Compton thick, feedback-free, and intrinsically X-ray weak AGN, with a sprinkle of SNe}",
      journal = {\mnras},
         year = 2025,
        month = apr,
       volume = {538},
       number = {3},
        pages = {1921-1943},
          doi = {10.1093/mnras/staf359},
archivePrefix = {arXiv},
       eprint = {2405.00504},
 primaryClass = {astro-ph.GA},
       adsurl = {https://scixplorer.org/abs/2025MNRAS.538.1921M}
}

@ARTICLE{Yanagisawa26_ATLASII,
       author = {{Yanagisawa}, Hiroto and {Ouchi}, Masami and {Kiyota}, Tomokazu and {Ando}, Makoto and {Harikane}, Yuichi and {Kageura}, Yuta and {Nakane}, Minami and {Ono}, Yoshiaki and {Takeda}, Yui},
        title = "{ATLAS. II. Extremely High Incidence of Balmer Line Absorption with Predominant Blueshifts in LRDs: Statistical Insights through Comparison with Type 1 AGNs}",
      journal = {arXiv e-prints},
         year = 2026,
        month = jul,
          eid = {arXiv:2607.26269},
        pages = {arXiv:2607.26269},
          doi = {10.48550/arXiv.2607.26269},
archivePrefix = {arXiv},
       eprint = {2607.26269},
 primaryClass = {astro-ph.GA},
       adsurl = {https://scixplorer.org/abs/2026arXiv260726269Y}
}

@ARTICLE{Baccus26,
       author = {{Baccus}, Caroline J. and {Xu}, Xinfeng},
        title = "{A Comprehensive JWST/NIRSpec Census of Broad-line Active Galactic Nuclei: Faint, Low-mass Accretors and a Population of Little Red Dots}",
      journal = {\apj},
         year = 2026,
        month = aug,
       volume = {1006},
       number = {2},
          eid = {165},
        pages = {165},
          doi = {10.3847/1538-4357/ae7de7},
archivePrefix = {arXiv},
       eprint = {2512.03281},
 primaryClass = {astro-ph.GA},
       adsurl = {https://scixplorer.org/abs/2026ApJ..1006..165B}
}

@ARTICLE{Matthee26,
       author = {{Matthee}, Jorryt and {Torralba}, Alberto and {Pezzulli}, Gabriele and {Naidu}, Rohan P. and {Chisholm}, John and {Mascia}, Sara and {Greene}, Jenny E. and {Ishikawa}, Yuzo and {Gronke}, Max and {Wuyts}, Stijn and et al.},
        title = "{The Engine and its Flows: Little Red Dot spectra are shaped by the column densities of their gas envelopes}",
      journal = {arXiv e-prints},
         year = 2026,
        month = mar,
          eid = {arXiv:2603.17667},
        pages = {arXiv:2603.17667},
          doi = {10.48550/arXiv.2603.17667},
archivePrefix = {arXiv},
       eprint = {2603.17667},
 primaryClass = {astro-ph.GA},
       adsurl = {https://scixplorer.org/abs/2026arXiv260317667M}
}

@ARTICLE{Davis26,
       author = {{Davis}, Kelcey and {Brooks}, Madisyn and {Simons}, Raymond C. and {Trump}, Jonathan R. and {Barro}, Guillermo and {Arrabal Haro}, Pablo and {Backhaus}, Bren E. and {Cleri}, Nikko J. and {de la Vega}, Alexander and {Finkelstein}, Steven L. and et al.},
        title = "{OCEANS of Absorption: High-resolution NIRSpec Spectroscopy Reveals Diverse Balmer-line Absorption in Little Red Dots}",
      journal = {arXiv e-prints},
         year = 2026,
        month = may,
          eid = {arXiv:2606.00258},
        pages = {arXiv:2606.00258},
          doi = {10.48550/arXiv.2606.00258},
archivePrefix = {arXiv},
       eprint = {2606.00258},
 primaryClass = {astro-ph.GA},
       adsurl = {https://scixplorer.org/abs/2026arXiv260600258D}
}

@ARTICLE{2020SciPy-NMeth,
  author  = {Virtanen, Pauli and Gommers, Ralf and Oliphant, Travis E. and
            Haberland, Matt and Reddy, Tyler and Cournapeau, David and
            Burovski, Evgeni and Peterson, Pearu and Weckesser, Warren and
            Bright, Jonathan and {van der Walt}, St{\'e}fan J. and
            Brett, Matthew and Wilson, Joshua and Millman, K. Jarrod and
            Mayorov, Nikolay and Nelson, Andrew R. J. and Jones, Eric and
            Kern, Robert and Larson, Eric and Carey, C J and
            Polat, {\.I}lhan and Feng, Yu and Moore, Eric W. and
            {VanderPlas}, Jake and Laxalde, Denis and Perktold, Josef and
            Cimrman, Robert and Henriksen, Ian and Quintero, E. A. and
            Harris, Charles R. and Archibald, Anne M. and
            Ribeiro, Ant{\^o}nio H. and Pedregosa, Fabian and
            {van Mulbregt}, Paul and {SciPy 1.0 Contributors}},
  title   = {{{SciPy} 1.0: Fundamental Algorithms for Scientific
            Computing in Python}},
  journal = {Nature Methods},
  year    = {2020},
  volume  = {17},
  pages   = {261--272},
  adsurl  = {https://rdcu.be/b08Wh},
  doi     = {10.1038/s41592-019-0686-2},
}
\bibliographystyle{aasjournal}

\end{document}